\documentclass[
  aps,
  prx,
  reprint,
  superscriptaddress,
]{revtex4-2}

\usepackage[british]{babel}

\usepackage[T1]{fontenc}
\usepackage{libertinus}
\usepackage{bm}
\usepackage{amsmath, amsthm, ascmac, amsfonts, mathrsfs, mathtools, physics, enumerate,bbm}
\usepackage{mathtools}
\usepackage{siunitx}
\usepackage{graphicx}
\usepackage{tikz}
\usepackage[dvipsnames]{xcolor}
\usepackage{multirow}
\usepackage{footmisc}
\usepackage{algorithm}
\usepackage{algpseudocode}

\allowdisplaybreaks

\usepackage[
  breaklinks=true,
  colorlinks=true,
  linkcolor=myblue,
  urlcolor=myblue,
  citecolor=myblue
]{hyperref}
\usepackage{orcidlink}
\usepackage{hyperref}

\theoremstyle{plain}
\newtheorem{thm}{Theorem}
\newtheorem{defn}[thm]{Definition}
\newtheorem{lemma}[thm]{Lemma}

\definecolor{myblue}{RGB}{34,31,150}
\definecolor{mygreen}{RGB}{34,150,31}
\definecolor{mybrown}{RGB}{233,116,81}
\graphicspath{{figures/}}

\newcommand{\mymat}[1]{\begin{pmatrix} #1 \end{pmatrix}}

\let\oldaddcontentsline\addcontentsline
\renewcommand{\addcontentsline}[3]{}

\begin{document}

\title{Quantum metrology with states adaptively driven out of equilibrium}

\author{Takanao Ishii\, \orcidlink{0009-0006-7298-7483}}
\email{ishii@cat.phys.s.u-tokyo.ac.jp}
\affiliation{Department of Physics, The University of Tokyo, 7-3-1 Hongo, Bunkyo-ku, Tokyo 113-8654, Japan}
\affiliation{Department of Physics and Astronomy, University of Exeter, Stocker Road, Exeter EX4 4QL, United Kingdom}

\author{Hari Kumar Yadalam\, \orcidlink{0000-0001-9340-7683}}
\affiliation{Department of Physics, King’s College London, Strand, London, WC2R 2LS, United Kingdom}

\author{Mark T. Mitchison~\orcidlink{0000-0003-3805-3880}}
\affiliation{Department of Physics, King’s College London, Strand, London, WC2R 2LS, United Kingdom}

\author{Masahito Ueda\, \orcidlink{0000-0002-5367-1436}}
\affiliation{Department of Physics, The University of Tokyo, 7-3-1 Hongo, Bunkyo-ku, Tokyo 113-8654, Japan}
\affiliation{Institute for Physics of Intelligence, The University of Tokyo, 7-3-1 Hongo, Bunkyo-ku, Tokyo 113-0033, Japan
}
\affiliation{Fundamental Quantum Science Program (FQSP), TRIP Headquarters,
and RIKEN Center for Emergent Matter Science (CEMS), RIKEN, Wako, Saitama 351-0198, Japan
}

\author{Janet Anders\, \orcidlink{0000-0002-9791-0363}}
\affiliation{Department of Physics and Astronomy, University of Exeter, Stocker Road, Exeter EX4 4QL, United Kingdom}
\affiliation{Institute of Physics and Astronomy, University of Potsdam, 14476 Potsdam, Germany}

\author{Jes\'us Rubio\,\orcidlink{0000-0002-8193-8273}}
\affiliation{Department of Physics and Astronomy, University of Exeter, Stocker Road, Exeter EX4 4QL, United Kingdom}
\date{\today}

\begin{abstract}

Thermal equilibrium metrology offers a robust quantum sensing strategy, yet its precision is fundamentally constrained by the equilibrium state at a given temperature. 
Here, we show that this limit can be substantially surpassed by adaptively driving the system out of equilibrium.
While such enhancements have been demonstrated in thermometry and other specific models, we establish a general result for Hamiltonian parameter estimation, namely the supremum of the quantum Fisher information for states driven out of equilibrium by unitary control, optimised over time-dependent control Hamiltonians. 
The optimal control protocol is an instantaneous kick followed by a quench to the initial thermal equilibrium state, obviating the need for complex time-dependent control.
To extend this advantage to broad prior distributions, we further develop an adaptive Bayesian protocol that integrates iterative prior updates with the kick-and-quench scheme.
Numerical simulations indicate that this adaptive protocol achieves Heisenberg scaling with respect to the total driving time.
These results pave the way for the experimental realisation of out-of-equilibrium quantum sensing with dramatically enhanced precision.
\end{abstract}

\maketitle

\section{Introduction}\label{sec1}

Quantum metrology and control aim to enhance measurement precision by exploiting the quantum properties of matter and light in fields ranging from optics \cite{10.1116/5.0007577} and biology \cite{TAYLOR20161, doi:10.1126/sciadv.adk1495, doi:10.1073/pnas.1922730117} to astrophysics \cite{NatureCommSchnabel2010, PhysRevLett.130.160801} and particle physics \cite{SciPostPhysRev.2, NatureRevPhysBass2024}.
At the heart of quantum metrology lies quantum estimation theory, which provides the mathematical framework for designing optimal measurements and inferring parameters encoded in quantum states \cite{helstrom1976quantum, BELAVKIN1976GENERALIZEDUNCERTAINTY, holevo2011probabilistic, demkowicz2020multiparameter, Albarelli2026measurement}.
This framework has proven highly successful across diverse applications, including interferometry \cite{PhysRevLett.96.010401, PhysRevA.80.013825}, imaging \cite{NatureCasacio2021, NaturePhotonTenne2019, doi:10.1126/sciadv.abd0264, NaturePhotonDefienne2024}, atomic clocks \cite{nphoton.2011.45}, electrometry \cite{NaturePhysDolde2011, PhysRevA.95.053417, NatureElectronicsBroadway2018}, magnetometry \cite{nphys566, nphys1075, PhysRevLett.104.133601, nature26147, PhysRevX.10.031003, PRXQuantum.3.040328}, accelerometry \cite{js43-kq48}, and thermometry \cite{PhysRevA.82.011611, Mehboudi:2018nda, NatureComm.7.12782.2016, PhysRevB.98.045101, NatureComm.9.2203.2018, Potts2019fundamentallimits, PRXQuantum.2.020322, PhysRevLett.128.130502}.
More recently, theoretical \cite{PhysRevA.83.061802, Rubio_2019, PhysRevA.101.032114, PhysRevLett.127.190402, PhysRevA.110.L030401, PhysRevResearch.6.023305, Boeyens_2025, André_2026} and experimental \cite{PhysRevA.81.012305, PhysRevLett.118.100503, PhysRevApplied.10.044033, PhysRevX.11.041045, PRXQuantum.3.020350, PRXQuantum.3.040330, PhysRevResearch.5.013138, PhysRevResearch.6.023201, doi:10.1126/sciadv.adt3938, rq95-zq9r} advances in Bayesian estimation theory have extended quantum metrology beyond the confines of ``local'' estimation, which assumes negligible prior uncertainty, to the finite-sample regime.

\begin{figure}[b]
    \centering
    \includegraphics[width=0.9\linewidth]{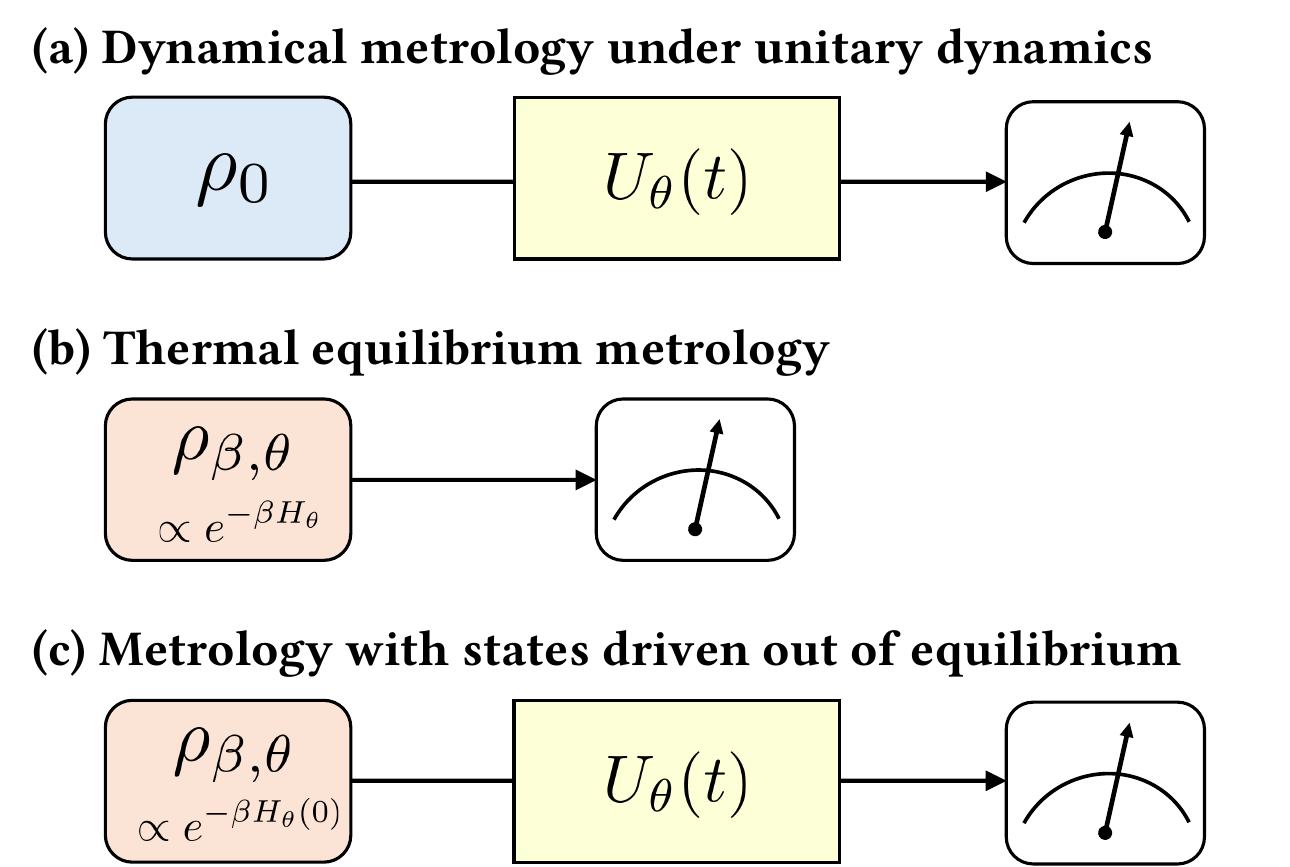}
    \caption{Schematic of different metrological protocols for Hamiltonian parameter estimation: \textbf{(a)} dynamical metrology under unitary dynamics  $U_{\theta}(t) = \mathcal{T}\mathrm{exp}[-i\int_{0}^{t}{\rm d}\tau\ H_{\theta}(\tau)]$, generated by $H_{\theta}(\tau) = H_{\theta}^{\rm P} + H^{\rm C}(\tau)$~\cite{PhysRevLett.98.090401, PhysRevA.90.022117, NatureCommPang2017}, \textbf{(b)} thermal equilibrium metrology \cite{PhysRevLett.134.010801}, and \textbf{(c)} metrology with states driven out of equilibrium.
    In all cases, measurements are subsequently performed on the prepared states to estimate the parameter $\theta$.
    In this paper, we explore \textbf{(c)}, where we combine initialising in the Gibbs state, which encodes $H_{\theta}(0)$, with subsequent unitary driving $U_{\theta}(t)$ out of equilibrium.
    By optimising the time-dependent control Hamiltonian $H^{\mathrm{C}}(\tau)$, we determine the ultimate precision limit and quantify the enhancement over thermal equilibrium metrology.
    }
    \label{fig2-1}
\end{figure}

Hamiltonian parameter estimation is a central topic in quantum metrology, encompassing a wide range of applications, including magnetometry \cite{nphys566, nphys1075, PhysRevLett.104.133601, nature26147, PhysRevX.10.031003, PRXQuantum.3.040328}, accelerometry \cite{js43-kq48}, and the estimation of coupling constants \cite{PhysRevA.78.042105, PhysRevLett.130.240803} and transition frequencies \cite{nphoton.2011.45}.
The objective is to infer an unknown parameter $\theta$ encoded in the Hamiltonian $H_{\theta}$ by performing measurements on a quantum state $\rho_{\theta}$ that depends on $\theta$ through $H_{\theta}$.
For a given $\rho_{\theta}$, quantum estimation theory determines the optimal positive operator-valued measure (POVM), which achieves the local precision limit given by the inverse of the quantum Fisher information (QFI) $\mathcal{F}_{Q}[\rho_{\theta}]$ \cite{HELSTROM1967101}.
A key challenge, therefore, is generating probe states $\rho_{\theta}$ with high parameter sensitivity through $H_{\theta}$.
Prominent protocols include evolving a $\theta$-independent initial state $\rho_0$ under unitary dynamics generated by $H_{\theta}$ (dynamical metrology with unitary dynamics) \cite{PhysRevLett.98.090401, PhysRevA.90.022117, NatureCommPang2017, NatureComm9.1351.2018, PRXQuantum.6.030309, zhang2025universalsensitivityboundthermal} and thermalising the system to the Gibbs state of $H_{\theta}$ at a known temperature (thermal equilibrium metrology) \cite{PhysRevLett.133.040802, PhysRevLett.134.010801, PhysRevA.113.052440}; see Fig.~\ref{fig2-1} (a, b).
In these settings, one typically assumes that a control Hamiltonian $H^{\rm C}$ (independent of $\theta$) can be added to the original $\theta$-dependent probe Hamiltonian $H^{\rm P}_\theta$, yielding the total Hamiltonian $H_\theta = H^{\rm P}_\theta + H^{\rm C}$.
The maximal QFI attainable through optimisation over $H^{\rm C}$ has been established for both dynamical and thermal-equilibrium metrology \cite{PhysRevLett.98.090401, PhysRevA.90.022117, NatureCommPang2017, PhysRevLett.134.010801}.

A substantial body of recent work has explored using nonequilibrium states and dynamics to enhance the precision of quantum metrology beyond thermal equilibrium limits~\cite{PhysRevA.90.062130, PhysRevLett.114.220405, PhysRevA.84.032105, PhysRevA.86.012125, PhysRevA.91.013611,PhysRevA.91.012331, PhysRevA.92.052112, PhysRevA.96.012316, Tamascelli_2020, PhysRevA.113.062208, winczewski2026nonequilibriumquantumthermometrybosonic, NatureCommPhys10.1038.2019, PhysRevApplied.5.014007, Sekatski2022optimal, Sabin2014a, PhysRevA.92.032112,PhysRevLett.125.080402, PhysRevA.93.053619, PhysRevA.101.032112, PhysRevLett.128.040502,PhysRevA.109.023309, yadin2025quantumphasesensingstates, RAZAVIAN2019825, ferro2025kickingquantumfisherinformation, NatureCommDechant2025}.
A natural approach in this regard is to drive the system out of equilibrium via a \textit{known} control Hamiltonian.
(Note that this setting excludes cases where the time-varying part of the Hamiltonian itself depends on unknown parameters, e.g., as studied in Ref.~\cite{NatureCommPang2017}.)
While such unitary drive has been shown to yield dramatic precision enhancements in low-temperature quantum thermometry~\cite{Glatthard2022bendingrulesoflow, z6rz-d9sq},  fundamental precision bounds for estimating general Hamiltonian parameters remain unknown.
Crucially, as we show below, the optimal driving and measurement protocol depends on the Hamiltonian parameter $\theta$ itself, which is inaccessible \emph{a priori}.
Overcoming this circularity generally requires an adaptive scheme, where the protocol is updated iteratively as more information about the unknown parameter is acquired.
Additionally, previous work in this direction has focused almost exclusively on local parameter estimation theory, which applies only when the prior uncertainty is negligibly small.
Quantifying the advantage gained by driving a quantum probe out of equilibrium requires a finite-sample analysis, which the Bayesian approach provides by accounting for the evolving prior distribution throughout the adaptive protocol.

Here, we bridge these gaps by establishing the ultimate precision limit and near-optimal protocols for estimating an unknown Hamiltonian parameter $\theta$, assuming that the system is initially in thermal equilibrium at a known inverse temperature $\beta$ and is subsequently driven by an arbitrary, known time-dependent control Hamiltonian (Fig.~\ref{fig2-1} (c)).
Analysing the QFI for thermal states driven out of equilibrium yields our first major result: the precision limit of equilibrium metrology can be surpassed simply by applying a single quench to the initial thermal state.
Furthermore, we find the supremum of the QFI by optimising over all time-dependent control Hamiltonians $H^{\rm C}(\tau)$.
We prove that this supremum is attained by a simple two-step protocol involving an instantaneous kick immediately followed by a quench.
The resulting nonequilibrium QFI enhancement scales quadratically with the evolution time prior to the final measurement.
However, we also show that fully exploiting this precision gain requires a vanishingly narrow prior distribution, necessitating an adaptive scheme.

As our second major contribution, we therefore propose an adaptive Bayesian protocol that dynamically tunes the driving duration $t$, the control Hamiltonian $H^{\rm C}(\tau)$, and the measurement basis based on the iteratively updated prior distribution.
While this adaptive scheme is not strictly optimal in the finite-sample Bayesian regime, it becomes increasingly effective in the asymptotic (large-data) limit.
Notably, our numerical results show an exponential decrease of the posterior variance with the number of measurements $n$, in stark contrast to the standard $1/n$ scaling of adaptive equilibrium metrology, and are consistent with Heisenberg scaling $1/T^2$ with respect to the total driving time $T$.

Alongside these results, we derive the asymptotic Bayesian error for $n$ independent and identically distributed (i.i.d.) measurements in terms of the classical Fisher information (CFI) under explicit regularity conditions, building on the asymptotic normality of the posterior distribution.
This derivation establishes a rigorous link between the Bayesian framework and the QFI-based approach underlying our finite-sample protocols.

Overall, our findings establish how nonequilibrium quantum control can be harnessed to achieve enhanced metrological precision beyond thermal equilibrium limits, even in the presence of substantial prior uncertainty.

\section{Metrological framework}\label{sec2}

We start by introducing the estimation-theoretic quantities used to assess metrological precision and the protocol for preparing states driven out of equilibrium.

\subsection{Estimation theory}\label{sec2-1}

A quantum measurement is formally described by a POVM $\{M_x\}$, where each element $M_x$ is positive semidefinite.
Together, they satisfy $\sum_x M_x = \hat{I}$, with the identity operator $\hat{I}$.
Given a state $\rho_{\theta}$, the probability of an outcome $x$ being observed is $p(x|\theta) = {\rm Tr}(\rho_{\theta}M_x)$.
The measurement outcome is then processed by an estimator $\tilde{\theta}(x)$ that maps the observed data to an estimate of the unknown parameter.

As the figure of merit for the resulting estimation strategy, we consider the mean square loss (MSL) $\mathcal{L}_{\rm MSL}$, defined as
\begin{align}\label{eq2-1}
    \mathcal{L}_{\rm MSL} \coloneq \int {\rm d}\theta\ p(\theta)\sum_{x}p(x|\theta)[\tilde{\theta}(x) - \theta]^2.
\end{align}
This single-shot quantifier depends on a prior distribution $p(\theta)$ that encodes \emph{a priori} knowledge about the parameter.
The prior may in principle have arbitrarily broad or narrow support, thereby accommodating both global and local regimes \cite{demkowicz2015quantum}---a key advantage of Bayesian quantum estimation theory. 

Under the MSL criterion, the optimal estimator is given by the posterior mean:
\begin{align}\label{eq2-2}
    \tilde{\vartheta}(x) \coloneq \hspace{-1.5mm}\int\hspace{-1mm}{\rm d}\theta\ p(\theta |x)\ \theta,
    \ \  p(\theta|x) = \frac{p(x|\theta)p(\theta)}{\int {\rm d}\theta^{\prime}\ p(x|\theta^{\prime})p(\theta^{\prime})},
\end{align}
where $p(\theta|x)$ is the posterior distribution calculated via Bayes' rule \cite{jaynes2003probability}.
For this estimator, the MSL reduces to the mean posterior variance (MPV)
\begin{align}\label{eq2-3}
    \mathcal{L}_{\rm MPV} \coloneq \sum_{x}p(x)\int{\rm d}\theta\ p(\theta|x)[\tilde{\vartheta}(x) - \theta]^2.
\end{align}
It is convenient to rewrite it as $\mathcal{L}_{\rm MPV} = \lambda - \mathcal{G}$, where $\lambda \coloneq \int {\rm d}\theta\ p(\theta)\theta^2$ is fully determined by the prior, and $\mathcal{G}$ is a \emph{pseudo-gain} quantifier defined as \cite{rq95-zq9r}
\begin{equation}
    \mathcal{G} \coloneq \sum_{x}p(x) \tilde{\vartheta}(x)^2.
    \label{eq:gain}
\end{equation}
The MPV can thus be interpreted as the difference between the prior second moment and the information gained through measurement.
For a discussion of the notion of pseudo-gain, see Ref.~\cite[App.~A]{Albarelli2026measurement}.

While the formalism thus far provides an optimal estimator, it leaves the choice of POVM unconstrained.
For a single shot, the optimal POVM corresponds to a projective measurement onto the eigenbasis of the symmetric posterior mean (SPM) operator $\mathcal{S}=\mathbb{J}_{{\rm B},\bar{\rho}}^{-1}(\rho')$ \cite{PERSONICK1054643, macieszczak2014bayesian, Rubio_2019}, where $\bar{\rho}\coloneq \int {\rm d}\theta\,p(\theta)\rho_{\theta}$, $\rho'\coloneq \int {\rm d}\theta\,p(\theta)\rho_{\theta}\theta$, and $\mathbb{J}_{{\rm B},\rho}$ denotes the Bures multiplication superoperator, defined via its action on an operator $A$ as
\begin{align}\label{eq2-6}
    \mathbb{J}_{{\rm B},\rho}(A)
    \coloneq
    \frac{1}{2}\{\rho,A\}.
\end{align}
Here, $\{\cdot,\cdot\}$ denotes the anticommutator, and the inverse of $\mathbb{J}_{{\rm B}, \rho}$ is understood as the Moore-Penrose pseudoinverse when $\rho$ is not full-rank \cite{PhysRevA.97.042322}.

This solution was found by Personick \cite{PERSONICK1054643}, with the sufficiency of projective measurements for optimality clarified by \citet{macieszczak2014bayesian}.
The approach was later extended to multishot protocols by iterating the optimal single-shot strategy \cite{Rubio_2019}.
However, because the probe states in this work are driven out of equilibrium, optimising the state via the SPM operator is computationally challenging due to the integral nature of the operators.
We therefore follow an alternative approach.

We first extend the MPV in Eq.~\eqref{eq2-3} to the multishot regime by replacing the single outcome $x$ with the sequence $\bm{x}_n=(x_1,\ldots,x_n)$, where $n$ denotes the number of shots.
The posterior distribution becomes
\begin{align}
    p(\theta|\bm{x}_n)
    \propto
    p(\theta)\prod_{j=1}^{n}p(x_j|\theta),
    \label{eq:multishot-posterior}
\end{align}
where $p(x_j|\theta)$ is the probability for the $j$-th outcome.
For i.i.d. shots, the MPV has the asymptotic limit
\begin{align}\label{eq2-4}
    \lim_{n\to\infty}n\mathcal{L}_{\rm MPV}
    =
    \int{\rm d}\theta\,\frac{p(\theta)}{\mathcal{F}_{C}(\theta)},
\end{align}
where $\mathcal{F}_{C}(\theta)$ is the CFI,
\begin{align}
    \mathcal{F}_{C}(\theta)
    \coloneq
    \sum_x p(x|\theta)
    \left[\partial_\theta\ln p(x|\theta)\right]^2.
\end{align}
Appendix~\ref{sec:asymptotic-limit} proves Eq.~\eqref{eq2-4} using the Bernstein--von Mises theorem; see Ref.~\cite[App.~B]{Rubio_2018} for an intuitive derivation.

Next, we note that the CFI satisfies the Braunstein--Caves inequality \cite{PhysRevLett.72.3439},
\begin{align}\label{eq2-7}
    \mathcal{F}_{C}(\theta)
    \leq
    \mathcal{F}_{Q}[\rho_\theta],
\end{align}
where the QFI is defined as $\mathcal{F}_{Q}[\rho_{\theta}] \coloneq {\rm Tr}(\rho_{\theta}L_{\theta}^2)$.
Here, $L_{\theta}=\mathbb{J}_{{\rm B},\rho_\theta}^{-1}(\partial_\theta\rho_\theta)$ is the symmetric logarithmic derivative (SLD).
For a given parameter value $\theta=\theta_0$, Eq.~\eqref{eq2-7} is saturated by a projective measurement onto the eigenbasis of $L_{\theta_0}$.
Locally, the SLD thus plays the same role as the SPM operator does in single-shot Bayesian estimation \cite{macieszczak2014bayesian, demkowicz2015quantum}; in fact, the two operators are related by an affine transformation in the narrow-prior regime \cite{Rubio_2019}.

By combining Eqs.~\eqref{eq2-4} and \eqref{eq2-7}, we obtain
\begin{align}
    \lim_{n\to\infty}n\mathcal{L}_{\rm MPV}
    \geq
    \int{\rm d}\theta\,
    \frac{p(\theta)}{\mathcal{F}_{Q}[\rho_\theta]}.
\end{align}
This motivates a \emph{hybrid} criterion in which the state is chosen by maximising the QFI, without the need to calculate the SPM operator, while prior knowledge is incorporated in two ways. 
First, the reference value $\theta_0$ is updated using estimates from previous shots, thereby approximating the integral; second, the outcomes of the QFI-optimised protocol undergo full Bayesian postprocessing via optimal estimators, as done in Ref.~\cite{Rubio_2018}.
In what follows, we apply this criterion to nonequilibrium quantum metrology, starting with a QFI analysis for a given $\theta_0$ (Secs.~\ref{sec3} and \ref{sec4}) and subsequently extending it to the regime of finite prior knowledge through a Bayesian adaptive strategy (Sec.~\ref{sec5}).

\subsection{Existing protocols}\label{sec2-2}

\begin{table*}[t]
\centering
\caption{\textbf{Main results.}
Previous studies established the supremum of the QFI over control Hamiltonians for dynamical metrology under unitary dynamics \cite{PhysRevLett.98.090401, PhysRevA.90.022117, NatureCommPang2017} and for thermal equilibrium metrology \cite{PhysRevLett.134.010801}.
In this work, we consider ``metrology with states driven out of equilibrium'' and identify the supremum of the QFI over all time-dependent control Hamiltonians $H^{\rm C}(\tau)$ in Eq.~\eqref{eq2-3-1}.
Here, $\Delta \lambda_{\theta}$ denotes the difference between the largest and smallest eigenvalues of $\partial_\theta H_\theta$.
While this supremum diverges in the low-temperature limit, imposing an energy gap of $E_{\Delta}$ between the ground state and the first excited state restores a finite supremum (Eq.~\eqref{eq4-3-1}).}
\label{table2-2}
\renewcommand{\arraystretch}{1.5}
\begin{tabular}{l|c|c|c}
 & Hamiltonian & State & Supremum of the QFI over $H^{\rm C}/H^{\rm C}(\tau)$\\[-0.2em]
 \hline
\multirow{3}{*}{\shortstack[l]{\textbf{(a)} Dynamical metrology\\ under unitary dynamics}} & $H_{\theta} = H_{\theta}^{\rm P} + H^{\rm C}$ & $e^{-iH_{\theta}t}\rho_{0}e^{iH_{\theta}t}$ & $t^2\Delta\lambda_{\theta}^2\quad$ \cite{PhysRevLett.98.090401, PhysRevA.90.022117} \\[0.3em]\cline{2-4}
& \multirow{2}{*}{$\displaystyle H_{\theta}(\tau) = H_{\theta}^{\rm P}(\tau) + H^{\rm C}(\tau)$} & $U_{\theta}(t)\rho_{0}U_{\theta}^{\dagger}(t)$ & \multirow{2}{*}{$\displaystyle \qty(\int_{0}^{t}{\rm d}\tau\ \Delta\lambda_{\theta}(\tau))^2\quad$ \cite{NatureCommPang2017}}\\
& & $U_{\theta}(t) \coloneq \mathcal{T}\exp\qty(-i\int_{0}^{t}{\rm d}\tau\ H_{\theta}(\tau))$ & \\[0.3em]
\hline
\noalign{\vspace{-0.5mm}}
\multirow{4}{*}{\shortstack[l]{\textbf{(b)} Thermal equilibrium\\ metrology}} & \multirow{4}{*}{$H_{\theta} = H_{\theta}^{\rm P} + H^{\rm C}$} & \multirow{4}{*}{$\displaystyle \rho_{\beta, \theta}\coloneq \frac{e^{-\beta H_{\theta}}}{{\rm Tr}[e^{-\beta H_{\theta}}]}$} & General case \\
 & & & $\displaystyle\frac{1}{4}\beta^2\Delta\lambda_{\theta}^2\quad$ \cite{PhysRevLett.134.010801} \\[0.4em]\cline{4-4}
 \noalign{\vspace{-0.5mm}}
 & & & Low-temperature limit\\
 & & & $\displaystyle \frac{1}{E_{\Delta}^2}\Delta\lambda_{\theta}^2\quad$ \cite{PhysRevLett.134.010801} \\[0.6em]
\hline 
\multirow{4}{*}{\shortstack[l]{\textbf{(c)} Metrology with states\\ driven out of equilibrium}} & \multirow{4}{*}{$H_{\theta}(\tau) = H_{\theta}^{\rm P} + H^{\rm C}(\tau)$} & \multirow{4}{*}{\renewcommand{\arraystretch}{2}\begin{tabular}[c]{@{}c@{}}$\displaystyle U_{\theta}(t)\rho_{\beta, \theta}U_{\theta}^{\dagger}(t)$\\ $\displaystyle\rho_{\beta, \theta} \coloneq \frac{e^{-\beta H_{\theta}(0)}}{{\rm Tr}[e^{-\beta H_{\theta}(0)}]}$\\ $U_{\theta}(t) \coloneq \mathcal{T}\exp\qty(-i\int_{0}^{t}{\rm d}\tau\ H_{\theta}(\tau))$
 \end{tabular}} & General case \\
 & & & $\displaystyle\underset{x\geq 1}{\rm max}\qty(\frac{x-1}{x+1})^2\qty(\frac{\beta}{\ln{x}} + t)^2\Delta \lambda_{\theta}^2\,\,$ (Eq.~\eqref{eq2-3-1})  \\[0.7em]\cline{4-4}
 & & & Low-temperature limit\\
 & & & $\displaystyle \qty(\frac{1}{E_{\Delta}} + t)^2 \Delta\lambda_\theta^2\quad$ (Eq.~\eqref{eq4-3-1})\\[0.7em]
\hline
\end{tabular}
\end{table*} 

We next review the local precision limits of Hamiltonian parameter estimation in dynamical metrology under unitary dynamics and for thermal equilibrium metrology (Fig.~\ref{fig2-1} (a, b), Table~\ref{table2-2}).
As discussed in Sec.~\ref{sec1}, we consider a total Hamiltonian that decomposes into a $\theta$-dependent term and a $\theta$-independent control term as
\begin{align}\label{eq2-0}
    H_{\theta} = H_{\theta}^{\rm P} + H^{\rm C}.
\end{align}

In dynamical metrology under unitary dynamics, one measures the evolved state $U_{\theta}(t)\rho_0 U_{\theta}^{\dagger}(t)$, where $\rho_0$ is a $\theta$-independent initial state and $U_{\theta}(t)$ is the time-evolution operator from time $0$ to $t$ generated by $H_{\theta}$ (Fig.~\ref{fig2-1} (a)).
For time-independent Hamiltonians, the supremum of the QFI of the evolved state over all initial preparations and static control Hamiltonians is given by \cite{PhysRevLett.98.090401, PhysRevA.90.022117}
\begin{align}\label{eq1-3}
    \underset{\rho_0, H^{\rm C}}{\rm sup}\mathcal{F}_{Q}[e^{-iH_{\theta}t}\rho_{0}e^{iH_{\theta}t}] = t^2\Delta\lambda_{\theta}^2.
\end{align}
Hereafter, $\Delta\lambda_{\theta}$ is the difference between the largest and smallest eigenvalues of $\partial_\theta H_\theta$, and we set $\hbar = 1$.
This result has been generalised to time-dependent Hamiltonians, where both $H_{\theta}^{\rm P}(\tau)$ and $H^{\rm C}(\tau)$ vary in time, yielding the following supremum \cite{NatureCommPang2017}:
\begin{align}\label{eq1-3-2}
    \underset{\rho_{0}, H^{\rm C}(\tau)}{\rm sup}\mathcal{F}_{Q}[U_{\theta}(t)\rho_{0}U_{\theta}^{\dagger}(t)] = \qty[\int_{0}^{t}{\rm d}\tau\ \Delta\lambda_{\theta}(\tau)]^2.
\end{align}
Hereafter, $\tau$ denotes the time variable.

In contrast to dynamical metrology, one measures the Gibbs state $\rho_{\beta, \theta} = e^{-\beta H_{\theta}}/{\rm Tr}[e^{-\beta H_{\theta}}]$ at a known inverse temperature $\beta = 1/(k_{\rm B}T)$ in thermal equilibrium metrology (Fig.~\ref{fig2-1} (b)).
To ensure that the Gibbs state is prepared via thermalisation, the Hamiltonian is assumed to be time-independent.
The supremum of the QFI of the Gibbs state over all static control Hamiltonians is given by \cite{PhysRevLett.134.010801}
\begin{align}\label{eq1-2}
    \underset{H^{\rm C}}{\rm sup}\mathcal{F}_{Q}[\rho_{\beta, \theta}] = \frac{1}{4}\beta^2 \Delta \lambda_{\theta}^2.
\end{align}
Multi-parameter extension to Eqs.~\eqref{eq1-3} and \eqref{eq1-2} has also been studied \cite{pedroni2026dynamicalthermalgroundstatemultiparameter}.

\subsection{Metrology with states driven out of equilibrium}
In contrast to the protocols introduced in the previous section, we investigate the effectiveness of a new protocol termed ``metrology with states driven out of equilibrium'' (Fig.~\ref{fig2-1} (c)).
Unlike conventional dynamical metrology, our protocol begins with a thermal Gibbs state of the initial Hamiltonian $H_{\theta}(0)$ at a known inverse temperature $\beta$ prepared via thermalisation.
The system is subsequently driven unitarily out of equilibrium by $H_\theta (\tau)$ until time $t$.
We then perform a measurement on the driven state at time $t$ and estimate $\theta$ from the outcome.
While $H^{\rm C}(\tau)$ in Eq.~\eqref{eq2-0} can be time-dependent, we restrict $H_{\theta}^{\rm P}$ to be time-independent so that the initial thermal Gibbs state can be prepared through thermalisation.

In the following sections, we quantify the precision enhancement gained over thermal equilibrium metrology, by evaluating the supremum of the QFI over arbitrary time-dependent control Hamiltonians.
We also derive the optimal $H^{\rm C}(\tau)$ that achieves this supremum.
Note that $H^{\rm C}(0)$ is not restricted to zero, allowing the initial Gibbs state itself to be tuned by adjusting $H^{\rm C}(0)$.
Furthermore, since the $\theta$-derivative of the Hamiltonian $\partial_\theta H_\theta (\tau) = \partial_\theta H_\theta^{\rm P}$ is time-independent, we denote it as $\partial_\theta H_\theta$.
The main results are summarised in Table \ref{table2-2}, with their derivations and discussions presented in the following sections.

\section{Enhancement of the QFI by out-of-equilibrium unitary driving}\label{sec3}

\subsection{QFI of the state driven out of equilibrium}\label{sec3-1}

In this section, we derive an expression for the QFI of a state driven out of equilibrium.
Detailed derivations of the results presented in this section are provided in App.~\ref{sec:AppB}.
Let us denote the state and the QFI at time $t$ as $\rho_{\beta, \theta}(t) \coloneq U_{\theta}(t)\rho_{\beta, \theta}U_{\theta}^{\dagger}(t)$ and $\mathcal{F}_{\beta, \theta}(t) \coloneq \mathcal{F}_{Q}[\rho_{\beta, \theta}(t)]$, respectively.
Here, $\rho_{\beta, \theta}\coloneq e^{-\beta H_{\theta}(0)}/{\rm Tr}[e^{-\beta H_\theta(0)}]$ is the Gibbs state of the initial Hamiltonian and $U_{\theta}(t) = \mathcal{T}\mathrm{exp}(-i\int_{0}^{t}{\rm d}\tau\ H_{\theta}(\tau))$ is the time-evolution operator from time $0$ to $t$, with $\mathcal{T}$ denoting a time-ordered product.
The QFI of the driven state is written as
\begin{subequations}
\begin{align}
    \mathcal{F}_{\beta, \theta}(t) &= {\rm Tr}[X\mathbb{J}_{{\rm B}, \rho}^{-1}(X)], \quad X \coloneq \partial_\theta \rho-i[h_{\theta}(t), \rho],\label{eq2-1-9}\\
    h_{\theta}(t) &\coloneq  iU_{\theta}^{\dagger}(t)\pdv{U_{\theta}(t)}{\theta} \hspace{-1mm}= \hspace{-1mm}\int_{0}^{t}{\rm d}\tau\hspace{0.5mm} U_{\theta}^{\dagger}(\tau)\partial_\theta H_\theta U_{\theta}(\tau),\label{eq2-1-4-2}
\end{align} 
\end{subequations}
where $\mathbb{J}_{\rm B}$ is the Bures superoperator defined in Eq.~\eqref{eq2-6} and $[A, B]\coloneq AB-BA$ denotes the commutator.
Here and henceforth, we use the abbreviated notation $\rho\coloneq \rho_{\beta, \theta}$ as needed.
The quantity $\langle A, B\rangle_{{\rm B}, \rho} \coloneq {\rm Tr}[A^{\dagger}\mathbb{J}_{{\rm B}, \rho}^{-1}(B)]$ defines a metric-adjusted inner product for operators $A$ and $B$, and its induced norm is given by $\|A\|_{{\rm B}, \rho} \coloneq \sqrt{{\rm Tr}[A^{\dagger}\mathbb{J}_{{\rm B}, \rho}^{-1}A]}$. In terms of this norm, the QFI of the initial Gibbs state $\mathcal{F}_{\beta, \theta}^{\rm eq} \coloneq \mathcal{F}_{Q}[\rho_{\beta, \theta}]$ and $\mathcal{F}_{\beta, \theta}(t)$ can be expressed as
\begin{subequations}
\begin{align}
    \mathcal{F}_{\beta, \theta}^{\rm eq} &= \|\partial_\theta \rho\|_{{\rm B}, \rho}^2,\label{eq2-1-5-1}\\
    \mathcal{F}_{\beta, \theta}(t) &= \|\partial_\theta \rho-i[h_{\theta}(t), \rho]\|_{{\rm B}, \rho}^2.\label{eq2-1-5-2}
\end{align}
\end{subequations}
The triangle inequality yields \footnote{
Although we assume throughout this paper that the initial state is a Gibbs state, the expressions for $\mathcal{F}_{\beta, \theta}(t)$ in Eqs.~\eqref{eq2-1-9} and \eqref{eq2-1-5-2} as well as the triangle inequality in Eq.~\eqref{eq2-1-10} remain valid for a general $\theta$-dependent initial state, upon replacing $\rho_{\beta, \theta}$ with $\rho_{\theta}(0)$ and $\mathcal{F}_{\beta, \theta}^{\rm eq}$ with $\mathcal{F}_{\beta, \theta}(0) \coloneq \mathcal{F}_{Q}[\rho_{\theta}(0)]$.
}
\begin{align}\label{eq2-1-10}
    &\left(\sqrt{\mathcal{F}_{\beta, \theta}^{\rm eq}} - \|i[h_{\theta}(t), \rho]\|_{{\rm B}, \rho}\right)^2 \leq \mathcal{F}_{\beta, \theta}(t)\notag \\
    &\hspace{28mm}\leq \left(\sqrt{\mathcal{F}_{\beta, \theta}^{\rm eq}} + \|i[h_{\theta}(t), \rho]\|_{{\rm B}, \rho}\right)^2.
\end{align}
The upper (lower) bound of $\mathcal{F}_{\beta, \theta}(t)$ is saturated when $-i[h_{\theta}(t), \rho] = c\,\partial_\theta \rho$ with $c \ge 0$ ($c \le 0$). Note that $\|i[h_{\theta}(t), \rho]\|_{{\rm B}, \rho}^2$ is the metric-adjusted skew information, which generalises the Wigner-Yanase skew information \cite{doi:10.1073/pnas.49.6.910, doi:10.1073/pnas.0803323105, RyujiTakagi_skew}. The lower bound in Eq.~\eqref{eq2-1-10} implies that $\|i[h_{\theta}(t), \rho]\|_{{\rm B}, \rho}^2 > 4\mathcal{F}_{\beta, \theta}^{\rm eq}$ is a sufficient condition for the QFI of the driven state to exceed that of the initial Gibbs state. The upper bound in Eq.~\eqref{eq2-1-10} is used to derive a weak upper bound of $\mathcal{F}_{\beta, \theta}(t)$ in Sec.~\ref{sec3-3}.

The derivative $\partial_\theta \rho$ can be expressed in terms of $\partial_\theta H_\theta$ as $\partial_\theta \rho = -\beta\mathbb{J}_{{\rm L}, \rho}(\partial_\theta H_\theta - \langle \partial_\theta H_\theta \rangle_{\rho})$, where $\mathbb{J}_{{\rm L}, \rho}(A) \coloneq \int_{0}^{1}{\rm d}s\ \rho^{s}A\rho^{1-s}$ is the logarithmic multiplication superoperator and $\langle \partial_\theta H_\theta \rangle_{\rho} = {\rm Tr}[\rho\partial_\theta H_\theta]$.
Substituting this relation into Eq.~\eqref{eq2-1-9} yields
\begin{align}\label{eq2-1-6}
    \mathcal{F}_{\beta, \theta}(t) &= \hspace{-0.5mm}\|\beta \mathbb{J}_{{\rm L}, \rho}(\partial_\theta H_\theta) + i[h_{\theta}(t), \rho]\|_{{\rm B}, \rho}^2 -  \beta^2\langle \partial_{\theta}H_{\theta}\rangle_{\rho}^2.
\end{align}
This expression demonstrates that $\mathcal{F}_{\beta, \theta}(t)$ is fully determined by the initial Gibbs state $\rho_{\beta, \theta}$, $\partial_\theta H_\theta$, and $h_{\theta}(t)$. Crucially, $h_{\theta}(t)$ encapsulates the influence of the time-dependent control on the parameter sensitivity.

In the following section, we investigate whether metrology with states driven out of equilibrium can surpass the ultimate precision limit of thermal equilibrium metrology by comparing $\mathcal{F}_{\beta, \theta}(t)$ with ${\rm sup}_{H^{\rm C}}\mathcal{F}_{\beta, \theta}^{\rm eq}$.

\subsection{A single quench can surpass the limit of thermal equilibrium metrology}\label{sec3-2}
We first prove that the QFI of a state driven out of equilibrium can be strictly larger than the supremum of the QFI for thermal equilibrium metrology:
\begin{align}\label{eq2-2-1}
    \underset{H^{\rm C}(\tau)}{\rm sup}\mathcal{F}_{\beta, \theta}(t) > \underset{H^{\rm C}}{\rm sup}\mathcal{F}_{\beta, \theta}^{\rm eq}\quad (t>0).
\end{align}
Notably, we can surpass the limit of thermal equilibrium metrology by applying a single quench to a Gibbs state.
We prove this by providing an explicit example of an initial Gibbs state and a single quench such that the QFI exceeds the QFI supremum in thermal equilibrium metrology.
Detailed derivations for this section are provided in App.~\ref{sec:AppC}.

The key idea is to exploit the two-level subspace spanned by $\ket{\lambda_{{\rm M},\theta}}$ and $\ket{\lambda_{{\rm m}, \theta}}$, which are the eigenvectors of $\partial_\theta H_\theta$ corresponding to its largest and smallest eigenvalues, $\lambda_{{\rm M}, \theta}$ and $\lambda_{{\rm m}, \theta}\ (\lambda_{{\rm M}, \theta}\neq \lambda_{{\rm m},\theta})$.
Note that both these eigenvalues and eigenvectors depend on $\theta$, since $\partial_\theta H_\theta$ has $\theta$-dependence in general.
We denote a projection and Pauli operators on a two-level subspace of ${\rm span}\{\ket{\lambda_{{\rm M},\theta}}, \ket{\lambda_{{\rm m},\theta}}\}$ as $\hat{\Pi}_{\theta}, \hat{\sigma}_{\theta}^x, \hat{\sigma}_{\theta}^y, \hat{\sigma}_{\theta}^z$:
\begin{subequations}\label{eq2}
\begin{align}
  \hat{\Pi}_{\theta}      & = \ketbra{\lambda_{{\rm M}, \theta}}{\lambda_{{\rm M}, \theta}} + \ketbra{\lambda_{{\rm m}, \theta}}{\lambda_{{\rm m}, \theta}},  \label{eq2-2-2-1}               \\
  \hat{\sigma}_{\theta}^{x} & = \ketbra{\lambda_{{\rm M}, \theta}}{\lambda_{{\rm m}, \theta}} + \ketbra{\lambda_{{\rm m}, \theta}}{\lambda_{{\rm M}, \theta}},   \label{eq2-2-2-2}              \\
  \hat{\sigma}_{\theta}^{y} & = -i\qty(\ketbra{\lambda_{{\rm M}, \theta}}{\lambda_{{\rm m}, \theta}} -\ketbra{\lambda_{{\rm m}, \theta}}{\lambda_{{\rm M}, \theta}}), \label{eq2-2-2-3} \\
  \hat{\sigma}_{\theta}^{z} & = \ketbra{\lambda_{{\rm M}, \theta}}{\lambda_{{\rm M}, \theta}} - \ketbra{\lambda_{{\rm m}, \theta}}{\lambda_{{\rm m}, \theta}}. \label{eq2-2-2-4}
\end{align}
\end{subequations}
The QFI $\mathcal{F}_{\beta, \theta}(t)$ is invariant under the transformation $\partial_\theta H_\theta \to \partial_\theta H_\theta + c_{\theta}\hat{I}$ and $h_{\theta}(t)\to h_{\theta}(t) +c_{\theta}t\hat{I}$, where $\hat{I}$ is the identity operator and $c_{\theta}$ is an arbitrary scalar function of $\theta$.
In what follows, we adopt $\partial_\theta H_\theta \to \partial_\theta H_\theta - (\lambda_{{\rm M}, \theta} + \lambda_{{\rm m}, \theta})\hat{I}/2$, so that the largest and the smallest eigenvalues of $\partial_\theta H_\theta$ are shifted to $\pm\Delta\lambda_{\theta}/2$.
Then, $\partial_\theta H_\theta$ reads
\begin{align}\label{eq2-2-3}
    \partial_\theta H_\theta = \frac{1}{2}\Delta\lambda_{\theta}\hat{\sigma}_{\theta}^{z} + \partial_\theta H_\theta^{\perp},
\end{align}
where $\partial_\theta H_\theta^{\perp}$ represents the projection of $\partial_\theta H_\theta$ onto the orthogonal complement of ${\rm span}\{\ket{\lambda_{{\rm M}, \theta}}, \ket{\lambda_{{\rm m}, \theta}}\}$. Using $\hat{\Pi}_{\theta}^{\perp} = 1 - \hat{\Pi}_{\theta}$, which is a projector onto ${\rm span}\{\ket{\lambda_{{\rm M}, \theta}}, \ket{\lambda_{{\rm m}, \theta}}\}^{\perp}$, we can write $\partial_\theta H_\theta^{\perp} = \hat{\Pi}_{\theta}^{\perp}\partial_\theta H_\theta \hat{\Pi}_{\theta}^{\perp}$.

An example of a single quench such that the QFI exceeds the QFI supremum for thermal equilibrium metrology locally at $\theta = \theta_0$ is given by the following control Hamiltonian:
\begin{align}\label{eq2-2-10}
\thickmuskip=0mu
\medmuskip=0mu
\thinmuskip=0mu
    H^{\rm C}(\tau)\hspace{-0.5mm} = \hspace{-0.5mm}\left\{\hspace{-0.5mm} 
    \begin{aligned}
    &E\hat{\Pi}_{\theta_0} - \frac{1}{2\beta}\ln\qty(\hspace{-0.5mm}\frac{1+\epsilon}{1-\epsilon}\hspace{-0.5mm})\hat{\sigma}_{\theta_0}^{x}  - H_{\theta_0}^{\rm P} + H_{\theta_0}(0)^{\perp} \hspace{-3mm} &(\tau = 0), \\
    & E\hat{\Pi}_{\theta_0} + b_{x} \hat{\sigma}_{\theta_0}^{x} - H_{\theta_0}^{\rm P} + H_{\theta_0}(\tau)^{\perp} &(\tau > 0),
    \end{aligned}
    \right.
\end{align}
where $0 \leq \epsilon < 1$, $b_{x}$ is a positive constant which satisfies $b_{x}\neq n\pi/t\ (n\in\mathbb{Z})$, and $H_{\theta_0}(\tau)^{\perp}$ is a term supported on ${\rm span}\{\ket{\lambda_{{\rm M}, \theta}}, \ket{\lambda_{{\rm m}, \theta}}\}^{\perp}$.
The total Hamiltonian $H_\theta(\tau) = H_\theta^{\rm P} + H^{\rm C}(\tau)$ at $\theta = \theta_0$ is given by
\begin{align}\label{eq2-2-12}
    \hspace{-2mm}H_{\theta_0}(\tau) \hspace{-0.5mm} = \hspace{-0.5mm}\left\{ 
    \begin{aligned}
    &E\hat{\Pi}_{\theta_0}\hspace{-1mm} -\hspace{-0.7mm}\frac{1}{2\beta}\ln\hspace{-0.7mm}\qty(\hspace{-0.5mm}\frac{1+\epsilon}{1-\epsilon}\hspace{-0.5mm})\hat{\sigma}_{\theta_0}^{x}\hspace{-0.5mm} + \hspace{-0.5mm}H_{\theta_0}(\tau)^{\perp}  \hspace{-2mm}&(\tau = 0), \\
    & E\hat{\Pi}_{\theta_0} + b_{x} \hat{\sigma}_{\theta_0}^{x} + H_{\theta_0}(\tau)^{\perp}&(\tau > 0).
    \end{aligned}
    \right.
\end{align}
For a two-level system, where $H_{\theta_0}(\tau)^{\perp}$ is absent, the initial Gibbs state at $\theta = \theta_0$ is given by
\begin{align}\label{eq2-2-4-1}
    \rho_{\beta,\theta_0}                & = \frac{1}{2}\qty(\hat{\Pi}_{\theta_0} + \epsilon\hat{\sigma}_{\theta_0}^{x}).
\end{align}
Even for systems with higher-dimensional Hilbert spaces, the initial Gibbs state can be made arbitrarily close to Eq.~\eqref{eq2-2-4-1} by choosing $E$ and $H_{\theta_0}(0)^{\perp}$ so that all eigenvalues $\eta^{\perp}_{j}$ of $H_{\theta_0}(0)^{\perp}$ satisfy $\beta(\eta^{\perp}_{j}-E)-\frac{1}{2}\ln\qty(\frac{1+\epsilon}{1-\epsilon}) \gg 1$.
Moreover, under the single quench described by Eq.~\eqref{eq2-2-10}, $h_{\theta}(t)$ at $\theta = \theta_0$ is given by
\begin{align}\label{eq2-2-11}
\thickmuskip=0mu
\medmuskip=0mu
\thinmuskip=0mu
    h_{\theta_0}(t)&=\frac{1}{2}\Delta\lambda_{\theta_0}\qty(c_{y}(t)\hat{\sigma}_{\theta_0}^{y} + c_{z}(t)\hat{\sigma}_{\theta_0}^{z}) + h_{\theta_0}(t)^{\perp},\\
    c_{y}(t) &\coloneq \frac{1-\cos\qty(2b_{x}t)}{2b_{x}} > 0,\quad c_{z}(t) \coloneq \frac{\sin{\qty(2b_{x}t)}}{2b_{x}}.
\end{align}
Here and henceforth, $A_{\theta_0}^{\perp} = \hat{\Pi}_{\theta_0}^{\perp}A_{\theta_0}\hat{\Pi}_{\theta_0}^{\perp}$ for an arbitrary operator $A_{\theta_0}$ defined at $\theta  =\theta_0$.
By substituting Eqs.~\eqref{eq2-2-3}, \eqref{eq2-2-4-1}, and \eqref{eq2-2-11} into the QFI formula in Eq.~\eqref{eq2-1-6}, we obtain
\begin{equation}\label{eq2-2-5}
\thickmuskip=0mu
\medmuskip=0.3mu
\thinmuskip=0.3mu
    \mathcal{F}_{\beta, \theta_0}(t) 
    = \qty(\frac{x-1}{x+1})^2\qty(\qty(\frac{\beta}{\ln{x}} + c_{y}(t))^2 + c_{z}(t)^2)\Delta \lambda_{\theta_0}^2,
\end{equation}
where we have introduced the change of variables $\epsilon = (x-1)/(x+1)$ which maps $x\geq 1$ onto $0\leq \epsilon < 1$.
Now, we define the function $g(a, b)$ as
\begin{align}\label{eq2-2-6}
    g(a, b) \coloneq \underset{x\geq 1}{\rm sup}\qty(\frac{x-1}{x+1})^2\qty(\frac{\sqrt{a}}{\ln{x}} + \sqrt{b})^2\quad (a, b\geq 0).
\end{align}
Using the inequality $(x-1)/((x + 1)\ln{x})\leq 1/2$, with equality holding at $x = 1$, we can rewrite the supremum of the QFI for thermal equilibrium metrology as
\begin{align}\label{eq2-2-7}
    \sup_{H^{\rm C}} \mathcal{F}_{\beta, \theta}^{\rm eq} = g(\beta^2, 0)\Delta\lambda_{\theta}^2.
\end{align}
Moreover, by choosing $x$ in Eq.~\eqref{eq2-2-5} to be
\begin{align}\label{eq2-2-8}
    x_{\rm M} \coloneq \underset{x\geq 1}{\rm argmax}\qty(\frac{x-1}{x+1})^2\qty(\frac{\beta}{\ln{x}} + c_y(t))^2,
\end{align}
we find
\begin{align}\label{eq2-2-9}
    \mathcal{F}_{\beta, \theta_0}(t) \geq g(\beta^2, c_{y}(t)^2)\Delta\lambda_{\theta_0}^2,
\end{align}
with equality attained if $c_{z}(t) = 0$.
Since $c_{y}(t) > 0$ and $g(a, b)$ is a strictly monotonically increasing function with respect to $b$ (see App.~\ref{sec:AppD-2}), we have $g(\beta^2, c_{y}(t)^2) > g(\beta^2, 0)$.
Therefore, $\mathcal{F}_{\beta, \theta_0}(t) >  \sup_{H^{\rm C}}\mathcal{F}_{\beta, \theta}^{\rm eq}$ under the single quench in Eq.~\eqref{eq2-2-10} with $\epsilon$ set to $\epsilon_{\rm M} \coloneq (x_{\rm M}-1)/(x_{\rm M}+1)$.

In this section, we have shown via a constructive example that driving a thermal Gibbs state out of equilibrium can enhance the QFI beyond the thermal equilibrium limit. We next establish the ultimate limit of QFI for metrology with states driven out of equilibrium.

\subsection{Supremum of the QFI for metrology with states driven out of equilibrium}\label{sec3-3}

Let us now discuss the supremum of the QFI for our setting.
We first establish a weak upper bound that cannot be saturated in general, but can be obtained directly from Eq.~\eqref{eq2-1-10} (see App.~\ref{sec:AppD-1} for detailed derivations).
The first and second terms on the r.h.s. of Eq.~\eqref{eq2-1-10} are upper-bounded as
\begin{subequations}
\begin{align}
    &\mathcal{F}_{\beta, \theta}^{\rm eq} \leq \beta^2 \|\partial_\theta H_\theta\|^2,\label{eq3-4-1}\\
    &{\rm Tr}\left[i[h_{\theta}(t), \rho]\mathbb{J}_{{\rm B}, \rho}^{-1}(i[h_{\theta}(t), \rho])\right] \leq 4\|h_{\theta}(t)\|^2,\label{eq3-4-2}
\end{align}
\end{subequations}
where $\|\cdot\|$ denotes the operator norm.
Recalling that $(\lambda_{{\rm M}, \theta} + \lambda_{{\rm m}, \theta})\hat{I}/2$ is subtracted from $\partial_\theta H_\theta$, the operator norms of $\partial_\theta H_\theta$ and $h_{\theta}(t)$ are constrained by
\begin{subequations}
\begin{align}
    \| \partial_\theta H_\theta \| &= \frac{1}{2}\Delta\lambda_{\theta},\label{eq2-3-6-1}\\
    \| h_{\theta}(t)\| &\leq \int_{0}^{t}{\rm d}\tau\ \| U_{\theta}^{\dagger}(\tau)\partial_\theta H_\theta U_{\theta}(\tau) \| = \frac{1}{2}\Delta\lambda_{\theta}t.\label{eq2-3-6-2}
\end{align}
\end{subequations}
Therefore, we obtain the following upper-bound of the QFI:
\begin{align}\label{eq2-3-20}
    \mathcal{F}_{\beta, \theta}(t) \leq \frac{1}{4}\qty(\beta + 2t)^2\Delta \lambda_{\theta}^2.
\end{align}
From an alternative perspective, this result emerges by interpreting the POVM performed on the driven state as a parameter-dependent POVM acting on the initial Gibbs state.
While the QFI bounds the CFI for arbitrary parameter-independent POVMs \cite{PhysRevLett.72.3439}, a distinct upper bound exists for parameter-dependent projective measurements \cite{PhysRevA.95.012111}.
Applying this result yields the upper bound in Eq.~\eqref{eq2-3-20} (see App.~\ref{sec:AppD-1}).

In general, however, the upper bound in Eq.~\eqref{eq2-3-20} is not tight, because the inequalities in Eqs.~\eqref{eq3-4-1} and \eqref{eq3-4-2} cannot be saturated simultaneously.
In fact, we find that the supremum of the QFI for metrology with states driven out of equilibrium is
\begin{align}\label{eq2-3-1}
    \sup_{H^{\rm C}(\tau)}\mathcal{F}_{\beta, \theta}(t) = \underset{x\geq 1}{\rm max}\qty(\frac{x-1}{x+1})^2\qty(\frac{\beta}{\ln{x}} + t)^2\Delta \lambda_{\theta}^2.
\end{align}
Although this supremum cannot be expressed as an elementary function of $t$ and $\beta$, this result reduces the maximisation over all time-dependent control Hamiltonians $H^{\rm C}(\tau)$ to the maximisation over a single variable $x$, which is readily tractable by numerical calculation.
The function to be maximised converges to $\beta^2\Delta\lambda_{\theta}^2/4$ in the limit of $x\to 1$ and to $t^2\Delta\lambda_{\theta}^2$ in the limit of $x \to \infty$. These limits coincide with the upper bounds of the first and second terms in Eq.~\eqref{eq2-1-10}, respectively.
Therefore, $x$ serves as a variational parameter that characterises the trade-off between the two terms, with the supremum of the QFI obtained by optimising over $x$.
Given that $(x-1)/((x+1)\ln{x})\leq 1/2$, with equality holding at $x = 1$, we recover the supremum of the QFI for thermal equilibrium metrology (Eq.~\eqref{eq1-2}) upon setting $t=0$.
In the long-time regime, by contrast, the supremum approaches  $t^2\Delta\lambda_{\theta}^2$, which coincides with the  QFI supremum for dynamical metrology under unitary driving (Eq.~\eqref{eq1-3}).
The ratio of the QFI supremum for metrology with states driven out of equilibrium (Eq.~\eqref{eq2-3-1}) to its thermal equilibrium counterpart (Eq.~\eqref{eq1-2}) is plotted against $t/\beta$ in Fig.~\ref{fig1} (red dash-dotted curve).

To prove Eq.~\eqref{eq2-3-1}, we first show that the QFI is upper-bounded by the r.h.s. of Eq.~\eqref{eq2-3-1}, and then construct a concrete example that saturates this bound (see App.~\ref{sec:AppD} for detailed derivations).
By expanding Eq.~\eqref{eq2-1-6} in the eigenbasis of the initial Gibbs state $\rho_{\beta, \theta} = \sum_{j}p_j \ketbra{j}{j}$, we can rewrite and bound the QFI of the driven state as
\begin{align}\label{eq2-1-8}
    \mathcal{F}_{\beta, \theta}(t) \hspace{-0.7mm}&= \hspace{-3mm}\sum_{\substack{j, k\\p_j + p_k \neq 0}}\hspace{-3mm}\frac{2(p_{j}-p_{k})^2}{p_{j} + p_{k}}\left|i\beta \frac{\mel{j}{\partial_\theta H_\theta}{k}}{\ln(p_{j}/p_{k})} + \mel{j}{h_{\theta}(t)}{k}\right|^2 \notag \\
    &\quad - \beta^2\langle\partial_\theta H_\theta \rangle_{\rho}^2 \notag \\
    &\leq 4\sum_{j, k}g\qty(\beta^2 p_j \left|\hspace{-0.5mm}\mel{j}{\partial_\theta H_\theta}{k}\right|^2, p_j\left|\hspace{-0.8mm}\mel{j}{h_{\theta}(t)}{k}\right|^2),
\end{align}
where $g(a, b)$ is the function defined in Eq.~\eqref{eq2-2-6}.
Owing to the homogeneity, namely $g(\lambda a, \lambda b) = \lambda g(a, b)$, and the concavity of $g(a, b)$ (see App.~\ref{sec:AppD-2}), we obtain
\begin{align}\label{eq2-3-5}
    \mathcal{F}_{\beta, \theta}(t) \leq 4g\qty(\beta^2 {\rm Tr}[\rho(\partial_\theta H_\theta)^2], {\rm Tr}[\rho(h_{\theta}(t))^2]).
\end{align}
Using ${\rm Tr}[\rho A^{\dagger}A]\leq \|A\|^2$, the monotonicity of $g(a, b)$, and Eqs.~\eqref{eq2-3-6-1} and \eqref{eq2-3-6-2}, we obtain the following upper bound:
\begin{align}\label{eq2-3-7}
    \mathcal{F}_{\beta, \theta}(t) \leq \underset{x\geq 1}{\rm max}\qty(\frac{x-1}{x+1})^2\qty(\frac{\beta}{\ln{x}} + t)^2\Delta \lambda_{\theta}^2.
\end{align}

In general, the upper bound cannot be saturated globally by a single control Hamiltonian.
Instead, for each value $\theta_0$, there exists a control Hamiltonian that saturates the upper bound locally at $\theta = \theta_0$.
One such example that saturates the upper bound at $\theta = \theta_0$ is a kick-and-quench scheme, described by the following control Hamiltonian:
\begin{align}\label{eq2-3-14}
\thickmuskip=0mu
\medmuskip=0mu
\thinmuskip=0mu
    H^{\rm C}(\tau) = \hspace{-0.8mm}\left\{ \hspace{-0.3mm}
    \begin{aligned}
    &E\hat{\Pi}_{\theta_0}- \frac{1}{2\beta}\ln\qty(\hspace{-0.5mm}\frac{1+\epsilon}{1-\epsilon}\hspace{-0.5mm})\hat{\sigma}_{\theta_0}^{x} - H_{\theta_0}^{\rm P} + H_{\theta_0}(\tau)^{\perp}  \hspace{-8.5mm}&(\tau = 0), \\
    & E\hat{\Pi}_{\theta_0} + \frac{\pi}{4t_{1}} \hat{\sigma}_{\theta_0}^{x} - H_{\theta_0}^{\rm P} + H_{\theta_0}(\tau)^{\perp} &(0 < \tau \leq t_1), \\
    & E\hat{\Pi}_{\theta_0} + b_{z}\hat{\sigma}_{\theta_0}^{z} - H_{\theta_0}^{\rm P} + H_{\theta_0}(\tau)^{\perp} & (t_{1} < \tau \leq t),
    \end{aligned}
\right.
\end{align}
where $b_{z}\in \mathbb{R}$ is an arbitrary constant and $\epsilon$ is a parameter satisfying $0 \le \epsilon < 1$, whose value will be specified later.
Taking the limit $t_{1} \to 0$, the second line of Eq.~\eqref{eq2-3-14} acts as an instantaneous kick to the system, followed by quench dynamics described in the final line.
The total Hamiltonian $H_{\theta}(\tau) = H_{\theta}^{\rm P} + H^{\rm C}(\tau)$ at $\theta = \theta_0$ is given by
\begin{align}\label{eq2-3-15}
\thickmuskip=0.5mu
\medmuskip=0.5mu
\thinmuskip=0.5mu
    H_{\theta_0}(\tau) = \hspace{-0.8mm}\left\{ 
    \begin{aligned}
    &E\hat{\Pi}_{\theta_0} - \frac{1}{2\beta}\ln\qty(\frac{1+\epsilon}{1-\epsilon})\hat{\sigma}_{\theta_0}^{x} + H_{\theta_0}(\tau)^{\perp} \hspace{-5.5mm}&(\tau = 0), \\
    & E\hat{\Pi}_{\theta_0} + \frac{\pi}{4t_{1}} \hat{\sigma}_{\theta_0}^{x} + H_{\theta_0}(\tau)^{\perp}  &(0 < \tau \leq t_1), \\
    & E\hat{\Pi}_{\theta_0} + b_{z}\hat{\sigma}_{\theta_0}^{z} + H_{\theta_0}(\tau)^{\perp} & (t_{1} < \tau \leq t).
    \end{aligned}
\right.
\end{align}
Since the Hamiltonian at $\tau = 0$ is identical to that in Eq.~\eqref{eq2-2-12}, the initial Gibbs state at $\theta = \theta_0$ is given by Eq.~\eqref{eq2-2-4-1}, under the aforementioned condition on $E$ and $H_{\theta_0}(\tau)^{\perp}$ for systems with Hilbert-space dimension larger than two.
Moreover, under the kick-and-quench Hamiltonian in Eq.~\eqref{eq2-3-15} with $t_1 \to 0$, $h_{\theta}(t)$ is given by
\begin{align}
    h_{\theta_0}(t) &= \frac{1}{2}\Delta\lambda_{\theta_0}t\hat{\sigma}_{\theta_0}^{y} + h_{\theta_0}(t)^{\perp}.\label{eq2-3-10-2}
\end{align}
With $\partial_\theta H_\theta, \rho_{\beta, \theta_0}$, and $h_{\theta_0}(t)$ in Eqs.~\eqref{eq2-2-3}, \eqref{eq2-2-4-1}, and \eqref{eq2-3-10-2}, the QFI of the driven state at $\theta = \theta_0$ is obtained by reusing Eq.~\eqref{eq2-2-5} as
\begin{align}\label{eq2-3-13}
    \mathcal{F}_{\beta, \theta_0}(t) 
    &= \qty(\frac{x-1}{x+1})^2\qty(\frac{\beta}{\ln{x}} + t)^2\Delta \lambda_{\theta_0}^2,
\end{align}
where the transformation $\epsilon = (x-1)/(x+1)$ is employed, such that $0 \leq \epsilon < 1$ maps to $x\geq 1$.
Consequently, the upper bound in Eq.~\eqref{eq2-3-7} is saturated upon optimising over $\epsilon$, which proves the QFI supremum in Eq.~\eqref{eq2-3-1}.

We emphasise that the QFI supremum in Eq.~\eqref{eq2-3-1} and the Braunstein-Caves inequality in Eq.~\eqref{eq2-7} are generally attainable only locally at a reference parameter value $\theta_0$.
Saturation is achieved by implementing the kick-and-quench scheme in Eq.~\eqref{eq2-3-14} and performing a projective measurement in the eigenbasis of $L_{\beta, \theta_0}(t)$, which denotes the SLD operator of the driven state $\rho_{\beta, \theta}(t)$ evaluated at $\theta = \theta_0$.
To fully exploit this attainable precision, the reference value $\theta_0$ must be chosen sufficiently close to the true parameter value, which is unknown \emph{a priori}. This naturally motivates the use of an adaptive Bayesian protocol, in which $\theta_0$ is iteratively updated as information about $\theta$ is acquired, thereby enabling the corresponding updates of both the control Hamiltonian and the measurement basis.
An adaptive Bayesian protocol is discussed in detail in Sec.~\ref{sec5}.

\begin{figure*}[t]
    \centering
    \includegraphics[width=\linewidth]{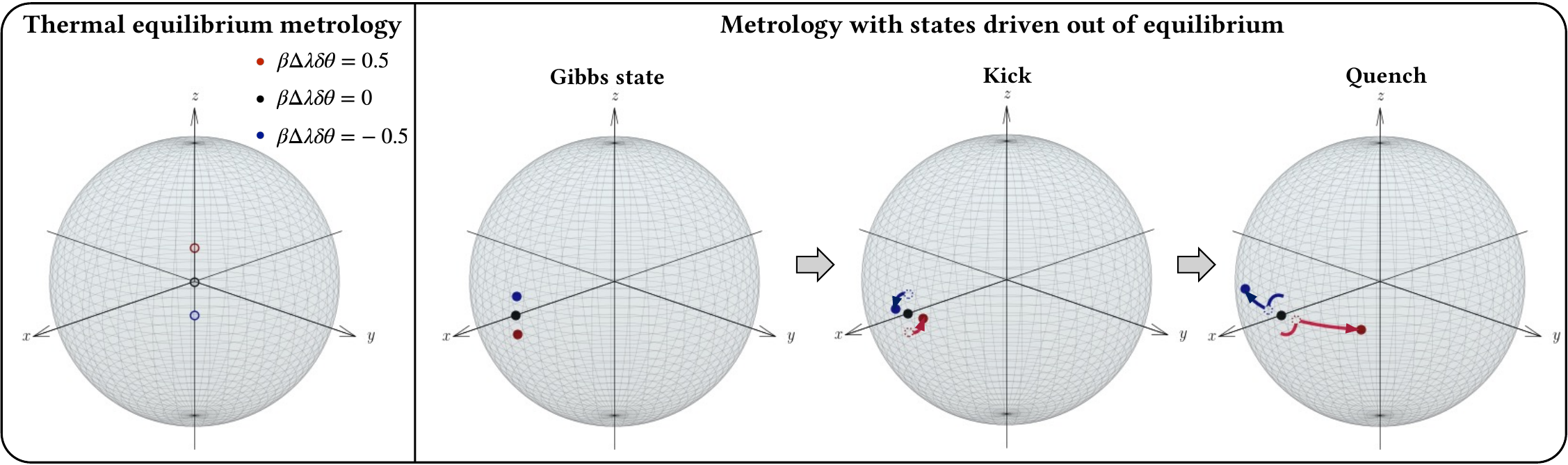}
    \caption{Comparison of the optimal control in thermal equilibrium metrology (leftmost Bloch sphere) and metrology with states driven out of equilibrium with a driving duration of $t/\beta = 1$ (the other three Bloch spheres).
    The optimal control for the latter is achieved via the kick-and-quench scheme described in Eq.~\eqref{eq2-3-14}.
    For simplicity, we here assume that the derivative $\partial_\theta H_\theta$ is independent of $\theta$.
    Since the optimal control confines the state to the two-level subspace ${\rm span}\{\ket{\lambda_{\rm M}}, \ket{\lambda_{\rm m}}\}$, the resulting states and trajectories can be visualised on Bloch spheres.
    Black dots correspond to $\theta = \theta_0$, where $\theta_0$ is a fixed reference value in the control Hamiltonian $H^{\rm C}(\tau)$.
    Red and blue dots and lines illustrate the case where $\theta$ is perturbed to $\beta\Delta\lambda(\theta - \theta_0) = \pm 0.5$.
    The arbitrary parameter $b_{z}$ in Eq.~\eqref{eq2-3-14} is set to $0$.
    }
    \label{fig3-4}
\end{figure*}

Finally let us examine the state transformations induced by the kick-and-quench scheme.
In the limit of $t_1 \to 0$, the induced unitary transformation corresponds to a $\pi/2$ rotation about the $x$-axis, i.e., $\lim_{t_1\to 0}U_{\theta}(t_1) =\exp\left(-i\frac{\pi}{4}\hat{\sigma}_{\theta_0}^{x}\right)\eqcolon R_{x}(\pi/2)$, which holds even when $\theta\neq \theta_0$.
Following the kick, the system evolves under the quenched Hamiltonian, resulting in a rotation with an angle that depends on $\theta$.
The trajectories of the state for $\theta = \theta_0$ and $\theta= \theta_0 \pm \delta \theta$ are shown in Fig.~\ref{fig3-4}, where they are contrasted with those under optimal control in thermal equilibrium metrology.
One might consider incorporating the $\pi/2$ rotation directly into the preparation of the initial Gibbs state.
However, this is prohibited, since the $\pi/2$ rotated Hamiltonian, $\tilde{H}_\theta(0)\coloneq R_{x}\qty(\frac{\pi}{2})H_{\theta}(0)R_{x}\qty(-\frac{\pi}{2})$, leads to $\partial_\theta \tilde{H}_{\theta}(0) = R_x(\frac{\pi}{2})\partial_\theta H_{\theta}^{\rm P}R_{x}(-\frac{\pi}{2})$,
which violates the requirement $\partial_\theta H_\theta = \partial_\theta H_{\theta}^{\rm P}$.
Consequently, the $\pi/2$ rotation must be implemented as a distinct dynamical step following the preparation of the Gibbs state.

\section{Examples and Properties of the QFI supremum}\label{sec4}

\subsection{Asymptotic behaviour of the supremum of the QFI}\label{sec4-2}

Let us analyse the asymptotic behaviour of the QFI supremum in Eq.~\eqref{eq2-3-1} (see App.~\ref{sec:AppE-1} for detailed derivations). In the short-time regime $t \ll \beta$, the Taylor expansion of the supremum yields
\begin{equation}\label{eq2-3-30}
    \underset{H^{\rm C}(\tau)}{\rm sup}\mathcal{F}_{\beta, \theta}(t) = \frac{1}{4}\beta^2\qty(1+ \frac{6t^2}{\beta^2} + \mathcal{O}\qty(\frac{t^4}{\beta^4}))\Delta\lambda_{\theta}^2.
\end{equation}
Therefore, the nonequilibrium QFI enhancement, defined as the increase over the QFI supremum for thermal equilibrium metrology in Eq.~\eqref{eq1-2}, exhibits $t^2$-scaling in the short-time regime (Fig.~\ref{fig1}).\\

Attaining the supremum of the QFI in Eq.~\eqref{eq2-3-1}, however, typically requires a control Hamiltonian with an unbounded operator norm.
For instance, the aforementioned kick-and-quench scheme relies on taking the limit $t_1 \to 0$ in Eq.~\eqref{eq2-3-14}, which corresponds to applying an instantaneous, pulse-like $\pi/2$ rotation.
Crucially, when the operator norm of the control Hamiltonian is physically bounded, the short-time scaling behaviour is fundamentally altered.
To analyse this realistic constraint, we consider a scenario where the norm of  $\Delta H^{\rm C}(\tau) \coloneq H^{\rm C}(\tau) - H^{\rm C}(0)$ is upper-bounded as $\|\Delta H^{\rm C}(\tau)\| \leq \xi$ for $0 \leq \tau \leq t$.
We introduce a unitary operator $U_{\theta, 0}(\tau) = e^{-iH_{\theta}(0)\tau}$ and define an auxiliary operator $\tilde{h}_{\theta}(t)$ as
\begin{align}\label{eq2-6-1}
    \tilde{h}_{\theta}(t) \coloneq \hspace{-1.2mm}\int_{0}^{t}\hspace{-1mm}{\rm d}\tau \qty(U_{\theta}^{\dagger}(\tau)\partial_\theta H_\theta U_{\theta}(\tau) - U_{\theta, 0}^{\dagger}(\tau)\partial_\theta H_\theta U_{\theta, 0}(\tau)),
\end{align}
which satisfies the following bound on the operator norm:
\begin{align}\label{eq2-6-2}
    \|\tilde{h}_{\theta}(t)\| \leq \xi t^2 \|\partial_\theta H_\theta\|.
\end{align}
Then, the QFI of the driven state at time $t$ can be rewritten as
\begin{align}\label{eq2-6-3}
    \mathcal{F}_{\beta, \theta}(t) &= \sum_{j, k}\frac{2(p_{j}-p_{k})^2}{p_{j} + p_{k}}\left| i\beta e^{i(E_{j}-E_{k})t}\frac{\mel{j}{\partial_\theta H_\theta}{k}}{\ln{p_j/p_k}} \right.\notag \\
    &\quad \quad \left.+ \mel{j}{\tilde{h}_{\theta}(t)}{k} \right|^2
    -\beta^2{\rm Tr}[\rho \partial_\theta H_\theta]^2.
\end{align}
By following the same procedure to derive Eq.~\eqref{eq2-3-7}, we arrive at the following upper-bound:
\begin{align}\label{eq2-6-4}
    \mathcal{F}_{\beta, \theta}(t) \leq \max_{x\geq 1}\qty(\frac{x-1}{x+1})^2\qty(\frac{\beta}{\ln{x}} + \xi t^2)^2 \Delta \lambda_{\theta}^2.
\end{align}
Due to the monotonicity of $g(a, b)$ defined in Eq.~\eqref{eq2-2-6}, it follows that the above upper-bound is tighter than the supremum in Eq.~\eqref{eq2-3-1} for $t < \xi^{-1}$.
Moreover, the Taylor expansion of the upper-bound in Eq.~\eqref{eq2-6-4} yields
\begin{align}\label{eq2-6-5}
    \mathcal{F}_{\beta, \theta}(t) \leq \frac{1}{4}\beta^2\qty(1 + \frac{6\xi^2t^4}{\beta^2} + \mathcal{O}\qty(\frac{\xi^4t^8}{\beta^4}))\Delta \lambda_{\theta}^2.
\end{align}
This implies that if $\|\Delta H^{\rm C}(\tau)\|$ is bounded, the nonequilibrium QFI enhancement scales at most as $t^4$ in the short-time regime, in contrast to the $t^2$-scaling in Eq.~\eqref{eq2-3-30}.

\subsection{Comparison of the QFI supremum in a two-level system}\label{sec4-1}

\begin{figure}[t]
    \centering
    \includegraphics[width=\linewidth]{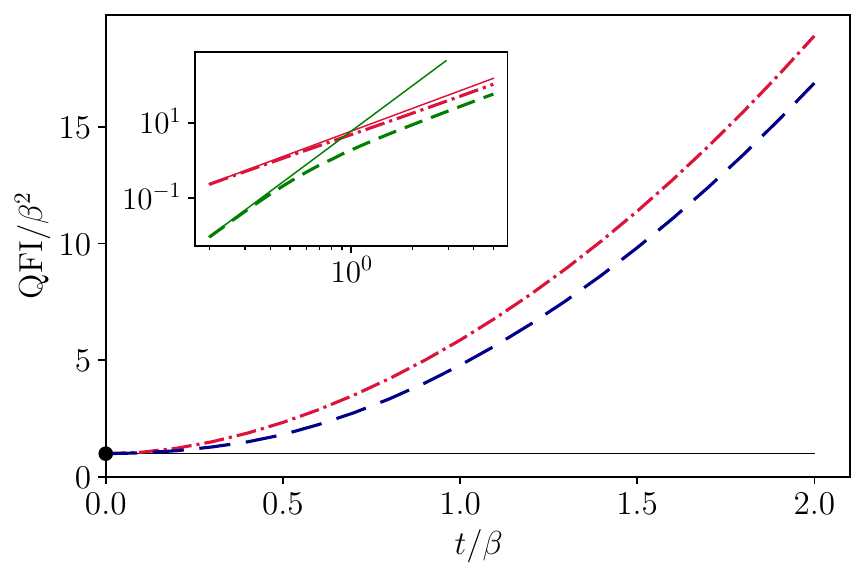}
    \caption{QFI supremum for thermal equilibrium metrology (Eq.~\eqref{eq1-2}, black dot) and for metrology with states driven out of equilibrium (Eq.~\eqref{eq2-3-1}, red dash-dotted line), together with the maximum QFI attainable by applying a single quench to an initial Gibbs state in a two-level system (blue dashed line), plotted as a function of $t/\beta$.
    The vertical offset from the black horizontal line quantifies the enhancement over the thermal equilibrium bound.
    The red dash-dotted curve is universal across general systems, representing the ratio of the QFI supremum for metrology with states driven out of equilibrium to that for thermal equilibrium metrology.
    \textbf{(Inset)} Log-log plot of the nonequilibrium QFI enhancement, $\sup_{H^{\rm C}(\tau)} \mathcal{F}_{\beta, \theta}(t) - \sup_{H^{\rm C}}\mathcal{F}_{\beta, \theta}^{\rm eq}$ (red dash-dotted line) and the maximum nonequilibrium QFI enhancement attainable via a single quench in a two-level system under the constraint $\|\Delta H^{\rm C}(\tau)\| \leq \beta^{-1}$ (green dashed line).
    In the short-time regime, these two curves exhibit asymptotic $t^2$-scaling (Eq.~\eqref{eq2-3-30}, red solid line) and $t^4$-scaling (Eq.~\eqref{eq2-6-5}, green solid line) respectively.}
    \label{fig1}
\end{figure}

As an example, we consider a two-level system with $H_{\theta}^{\rm P} = \theta \hat{\sigma}_{z}$.
From $\partial_\theta H_\theta = \hat{\sigma}_z$, we obtain $\Delta \lambda_{\theta} = 2$.
Substituting this value into Eqs.~\eqref{eq1-2} and \eqref{eq2-3-1} yields the supremum of the QFI in thermal equilibrium metrology and metrology with states driven out of equilibrium for the two-level system.
Next, we evaluate the supremum of the QFI for the two-level system undergoing a single quench to confirm that it suffices to surpass the thermal equilibrium bound, as established in Sec.~\ref{sec3-2} (see App.~\ref{sec:AppE-2} for detailed derivations).
Prior to the quench ($\tau<0$), the system is in thermal equilibrium with respect to the initial Hamiltonian $H_{\theta}^{\rm i}$ at inverse temperature $\beta$, described by the density matrix $\rho_{\beta, \theta} = e^{-\beta H_{\theta}^{\rm i}}/{\rm Tr}[e^{-\beta H_{\theta}^{\rm i}}]$.
At $\tau=0$, the system is quenched to $H_{\theta}^{\rm f}$ and we perform a measurement on the driven state at time $t$.
A general single quench dynamics can be expressed by the following $H_{\theta}^{\rm i}$ and $H_{\theta}^{\rm f}$:
\begin{subequations}
\begin{align}
    H_{\theta}^{\rm i}& = \theta \hat{\sigma}_{z} + \bm{B}\cdot \hat{\bm{\sigma}},  \label{eq4-1-1-1}                                                                                                  \\
  H_{\theta}^{\rm f}& = \theta \hat{\sigma}_{z} + \tilde{\bm{B}}\cdot \hat{\bm{\sigma}},\label{eq4-1-1-2}
\end{align}
\end{subequations}
where the control parameters are $\bm{B}$ and $\tilde{\bm{B}}$.
For each value of $t/\beta$, the QFI of the state driven by the single quench is calculated and numerically maximised over the control parameters, with the resulting values shown as the blue dashed line in Fig.~\ref{fig1}.
For comparison, this result is plotted alongside the supremum of the QFI for thermal equilibrium metrology (Eq.~\eqref{eq1-2}) and for metrology with states driven out of equilibrium (Eq.~\eqref{eq2-3-1}).
As demonstrated in Fig.~\ref{fig1}, applying a single quench is sufficient to surpass the QFI supremum for thermal equilibrium metrology.
Moreover, additional enhancement is attained by the kick-and-quench scheme, which saturates the QFI supremum for metrology with states driven out of equilibrium.
We also note that the red dash-dotted curve in Fig.~\ref{fig1} is universal among general systems, representing the ratio of the QFI supremum for metrology with states driven out of equilibrium to that for thermal equilibrium metrology.

Furthermore, we numerically maximise the QFI of the state driven by the single quench under the constraint $\|\Delta H^{\rm C}(\tau)\| = \|\tilde{\bm{B}} - \bm{B}\| \leq \beta^{-1}$.
The resulting enhancement of the QFI over the QFI supremum for thermal equilibrium metrology is plotted as the green dashed line in the inset of Fig.~\ref{fig1}.
As predicted in the previous section, this nonequilibrium QFI enhancement scales as $t^4$ in the short-time regime, due to the bound on $\|\Delta H^{\rm C}(\tau)\|$.

\subsection{Heisenberg scaling with respect to the system size}
The QFI suprema for dynamical and thermal equilibrium metrology are known to exhibit Heisenberg scaling with respect to the system size $N$ \cite{PhysRevLett.96.010401, PhysRevLett.134.010801}.
We show that the QFI supremum for metrology with states driven out of equilibrium likewise exhibits Heisenberg scaling in $N$.
Consider a parameter $\theta$ encoded locally and uniformly, such that $\partial_\theta H_\theta = \sum_{k=1}^{N} h_{\theta,k}$, where $h_{\theta,k}$ is a Hermitian operator acting on the $k$-th site, identical up to a spatial translation.
Since $\Delta\lambda(\partial_\theta H_\theta) = N\Delta\lambda(h_\theta)$, Eq.~\eqref{eq2-3-1} yields
\begin{align}
    \underset{H^{\rm C}(\tau)}{\rm sup}\mathcal{F}_{\beta,\theta}(t)
    = N^2\underset{x\geq 1}{\rm max}
    \qty(\frac{x-1}{x+1})^2
    \qty(\frac{\beta}{\ln{x}}+t)^2
    \qty(\Delta\lambda(h_\theta))^2,
\end{align}
where $\Delta\lambda(A)$ denotes the difference between the largest and smallest eigenvalues of $A$.
Thus, the QFI supremum scales quadratically with $N$.

Another crucial aspect is the scaling of the achievable precision with respect to the total time required for the protocol.
This is analysed for the adaptive Bayesian protocol in Sec.~\ref{sec5-2}.

\begin{figure*}[ht]
    \centering
    \includegraphics[width=\textwidth]{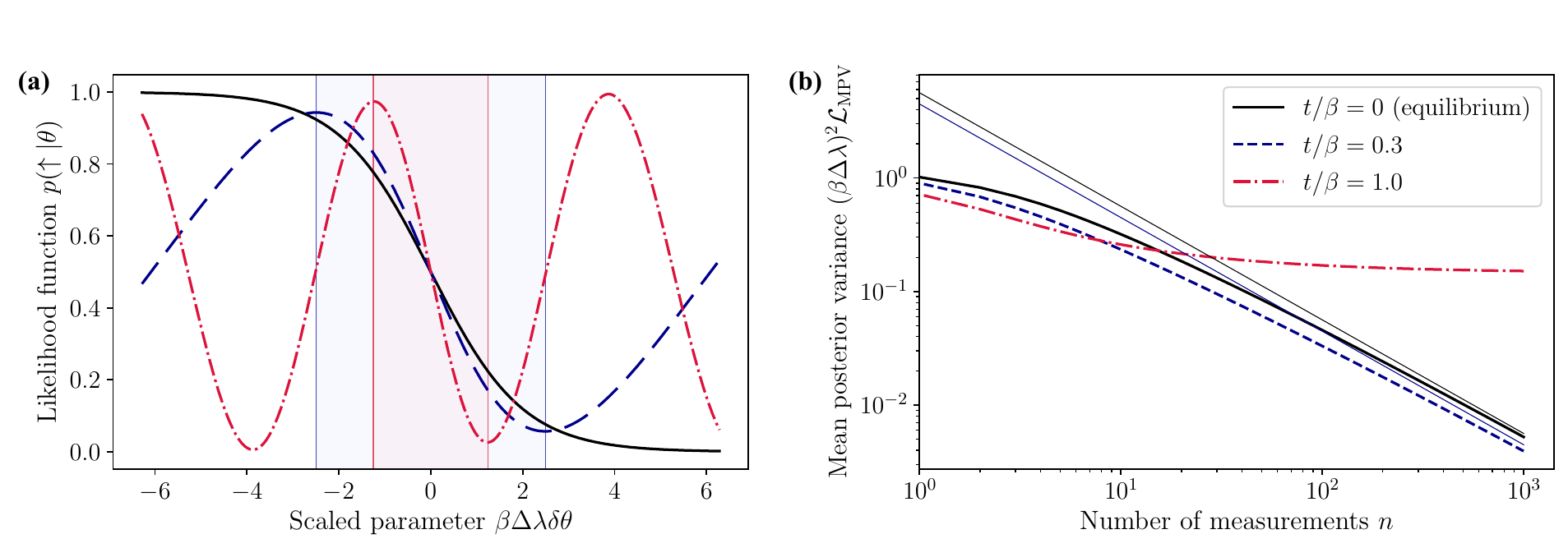}
    \caption{
    \textbf{(a)} Likelihood function versus the scaled parameter $\beta\Delta\lambda\delta\theta$ for nonequilibrium metrology via the kick-and-quench scheme.
    The black solid, blue dashed, and red dash-dotted lines correspond to $t/\beta=0$ (thermal equilibrium metrology), $0.3$, and $1.0$, respectively.
    In thermal equilibrium metrology, the likelihood function is monotonic over $-\infty<\beta\Delta\lambda\delta\theta<\infty$, imposing no restriction on the prior width from parameter ambiguities.
    In nonequilibrium metrology, the shaded regions indicate the intervals over which the likelihood remains monotonic, thereby restricting the prior width required for unique parameter identification (i.e., the intrinsic width).
    \textbf{(b)} Scaled MPV $(\beta\Delta\lambda)^2\mathcal{L}_{\rm MPV}$ versus the number of measurements $n$ for non-adaptive protocols, where the same procedure determined by the initial prior mean $\tilde{\vartheta}_p$ is repeated $n$ times.
    The prior is uniform over $-2\leq\beta\Delta\lambda\delta\theta\leq2$.
    The black solid, blue dashed, and red dash-dotted lines correspond to $t/\beta=0$ (thermal equilibrium metrology), $0.3$, and $1.0$, respectively.
    For thermal equilibrium metrology and $t/\beta=0.3$, the monotonic region covers the prior support $[-2,2]$, and $\mathcal{L}_{\rm MPV}$ exhibits the asymptotic $1/n$ scaling (thin black and blue lines) predicted by Eq.~\eqref{eq2-4}.
    In contrast, for $t/\beta=1.0$, the monotonic region is narrower than the prior support, causing $\mathcal{L}_{\rm MPV}$ to saturate at a non-zero value.
    }
    \label{fig5-1-1}
\end{figure*}

\subsection{Low-temperature limit}\label{sec4-3}
The supremum of the QFI for quantum metrology with states driven out of equilibrium in Eq.~\eqref{eq2-3-1} diverges to $+\infty$ in the low-temperature limit.
However, in some realistic systems, a finite energy gap $E_{\Delta}$ exists between the unique ground state and the first excited state, which constrains the QFI in the low-temperature regime.
We therefore impose a constraint on the control Hamiltonian such that the energy gap of the total Hamiltonian at $\tau = 0$ is at least $E_{\Delta}$.
Under this constraint, the low-temperature QFI is upper-bounded as follows (see App.~\ref{sec:AppE-3}):
\begin{align}\label{eq4-3-1}
    \mathcal{F}_{\beta, \theta}(t)\leq  \qty(\frac{1}{E_{\Delta}} + t)^2 \Delta\lambda_\theta^2 + \mathcal{O}(\beta^2 e^{-\beta E_{\Delta}}).
\end{align}
Under the kick-and-quench scheme, the leading-order term of the QFI saturates the corresponding leading-order term of the upper bound at $\theta = \theta_{0}$.
This saturation is achieved by the control Hamiltonian in Eq.~\eqref{eq2-3-14}, with the coefficient of $\hat{\sigma}_{\theta_0}^{x}$ in the initial Hamiltonian replaced by $-E_{\Delta}/2$.

\section{Adaptive Bayesian protocol}
\label{sec5}

So far, we have seen that the QFI supremum in Eq.~\eqref{eq2-3-1} grows unboundedly with driving time and is attained locally at a reference value $\theta_0$. 
Accordingly, both the optimal control Hamiltonian and the SLD measurement also depend on $\theta_0$.
Exploiting this enhanced sensitivity therefore requires an accurate initial estimate. 
Even with such an estimate, an arbitrarily large QFI does not necessarily translate into improved precision when prior information is finite \cite{tsang2012zivzakai,Pezze2013,Rubio_2018}.

To provide a practical roadmap for nonequilibrium metrology, we combine Eq.~\eqref{eq2-3-1} with the Bayesian framework introduced in Sec.~\ref{sec2}.
We first show how longer driving times can degrade the precision and identify the optimal finite time driving that minimises the MPV $\mathcal{L}_{\rm MPV}$, before developing an adaptive protocol for a finite number of measurements.

\subsection{Trade-off between local precision and prior information}\label{sec5-1}

Consider the kick-and-quench scheme in Eq.~\eqref{eq2-3-14}.
Given a prior $p(\theta)$, further set $\theta_0$ to the prior mean, denoted as $\tilde{\vartheta}_p$. 
This corresponds to the optimal Bayes estimator in Eq.~\eqref{eq2-2} for a trivial POVM consisting only of the identity operator, i.e., an estimate based solely on the prior.
With this choice, one is to perform a projective measurement onto the eigenbasis of the SLD operator at $\theta = \tilde{\vartheta}_p$, which reads
\begin{align}\label{eq5-1-1}
    L_{\beta, \tilde{\vartheta}_p}(t) = -\sqrt{\sup \mathcal{F}_{\beta, \tilde{\vartheta}_p}(t)}U_{\tilde{\vartheta}_p}(t)\hat{\sigma}_{\tilde{\vartheta}_p}^{z}U_{\tilde{\vartheta}_p}^{\dagger}(t),
\end{align}

Next, we assume for simplicity that $\partial_\theta H_\theta$ is independent of $\theta$.
Under this assumption, operators and quantities such as the Pauli matrices and $\sup \mathcal{F}_{\beta, \theta}(t)$ do not depend on $\theta$, and the subscript $\theta$ will be omitted where appropriate.
Moreover, under the same assumption, $U_{\theta}(t)$, and hence $L_{\beta, \theta}(t)$, depend on $\theta$ only through $\delta\theta = \theta - \tilde{\vartheta}_p$, implying that $L_{\beta, \tilde{\vartheta}_p}(t)$ is independent of $\tilde{\vartheta}_p$.
We emphasise that this simplification follows from the assumption that $\partial_\theta H_\theta$ is independent of $\theta$, and the measurement basis generally depends on $\tilde{\vartheta}_{p}$.
Furthermore, both the initial Gibbs state and the SLD operator in
Eq.~\eqref{eq5-1-1} are restricted to the subspace
${\rm span}\{\ket{\lambda_{\rm M}}, \ket{\lambda_{\rm m}}\}
\eqcolon {\rm span}\{\ket{\uparrow}, \ket{\downarrow}\}$,
where we have relabelled the basis states for notational convenience.
The likelihood function for observing $U_{\tilde{\vartheta}_p}(t)\ket{\uparrow}$ then reads
\begin{equation}
\label{eq5-1-2}
    p(\uparrow|\theta) = \frac{1}{2}\qty[1 + \tilde{\epsilon}\cos\qty(\varphi + \Delta\lambda\delta\theta t)],
\end{equation}
where
\begin{subequations}
\begin{align}\label{eq5-1-3}
    \tilde{\epsilon}&\coloneq \tanh\qty[\frac{1}{2}\sqrt{\qty(\ln{x_{\rm M}})^2 + (\beta\Delta\lambda\delta\theta)^2}],\\
    \varphi&\coloneq \arccos\qty[-\frac{\beta\Delta\lambda\delta\theta}{\sqrt{\qty(\ln{x_{\rm M}})^2 + (\beta\Delta\lambda\delta\theta)^2}}],\\
    x_{\rm M} &\coloneq \underset{x\geq 1}{\rm argmax}\ \frac{x-1}{x+1}\qty(\frac{1}{\ln{x}} + \frac{t}{\beta}).
\end{align}
\end{subequations}
Eq.~\eqref{eq5-1-2} is a function of $\beta\Delta\lambda\delta\theta$ and $t/\beta$.
Correspondingly, $p(\downarrow|\theta) = 1 - p(\uparrow|\theta)$.

Figure~\ref{fig5-1-1}(a) plots Eq.~\eqref{eq5-1-2} as a function of $\beta\Delta\lambda\delta\theta$, showing that the likelihood oscillates for $t/\beta>0$, so that different values of $\theta$ may yield identical measurement probabilities and thus become indistinguishable.
To ensure unique parameter identification, the prior support must be restricted to an interval around $\delta\theta=0$ over which the measurement probabilities are strictly monotonic~\cite{kolodynski2014thesis}.
Following Ref.~\cite{Rubio_2018}, we refer to the width of this interval as the \emph{intrinsic width} of the local protocol in Eq.~\eqref{eq2-3-14}.

Figure~\ref{fig5-1-1}(b) illustrates the consequences of choosing $t/\beta$ such that the prior range may exceed the intrinsic width.
Specifically, we consider a uniform prior on $-2 \le \beta\Delta\lambda\delta\theta \le 2$ across three protocols.
First, two protocols based on Eq.~\eqref{eq5-1-2} with driving times $t/\beta = 0.3$ (blue dashed line) and $1.0$ (red dash-dotted line).
Secondly, a protocol based on equilibrium metrology with likelihood
\begin{align}\label{eq5-1-4}
    p(\uparrow|\theta)_{\rm eq} = \frac{1}{2}\qty[1 - \tanh(\frac{1}{2}\beta\Delta\lambda\delta\theta)],
\end{align}
which is monotonic in the range under consideration---in fact, over the entire domain $-\infty < \beta\Delta\lambda\delta\theta < \infty$.
In all cases, the choice $\theta_0 = \tilde{\vartheta}_p$ is repeated $n$ times.
When the support of the prior exceeds the domain over which the likelihood remains monotonic ($t/\beta = 1.0$), the posterior can retain multiple peaks even in the large-data limit.
Consequently, $\mathcal{L}_{\rm MPV}$ converges to a non-zero constant as $n$ increases.
In contrast, when the prior support remains within the intrinsic width ($t/\beta = 0.3$ and equilibrium metrology), the asymptotic behaviour of $\mathcal{L}_{\rm MPV}$ is governed by Eq.~\eqref{eq2-4} and exhibits the expected $1/n$ scaling.
The failure of the estimation error to vanish in the presence of parameter ambiguities has been previously noted, e.g., in Ref.~\cite{rubio2020quantum}.

\begin{figure}[t]
    \centering
    \includegraphics[width=\linewidth]{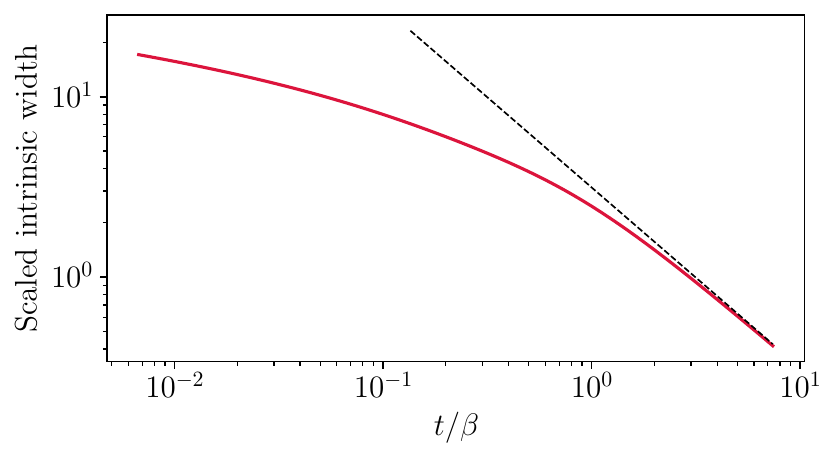}
    \caption{Scaled intrinsic width (intrinsic width non-dimension\-alised by multiplying by $\beta\Delta\lambda$) of the prior distribution required for the unique identification of the unknown parameter, plotted against $t/\beta$. 
    In the long-time regime $t/\beta \gg 1$, the scaled intrinsic width asymptotically approaches $\pi\beta/t$ (black dashed line).}
    \label{fig5-1-2}
\end{figure}

This raises the question of how long the system can be driven to enhance local precision while keeping the parameter identifiable.
Figure~\ref{fig5-1-2} shows that, at long times, the scaled intrinsic width (intrinsic width non-dimensionalised by multiplying by $\beta \Delta\lambda$) approaches $\pi\beta/t$, since $\tilde{\epsilon}$ and $\varphi$ can be treated as constants over a sufficiently narrow range of $\delta\theta$, allowing $p(\uparrow|\theta)$ to be approximated by a cosine.
Hence, while the MPV can scale as $\mathcal{O}(t^{-2})$, consistent with the inverse QFI supremum, the prior variance must also be restricted to $\mathcal{O}(t^{-2})$ to avoid ambiguities.
This suggests that, for broad initial priors, the protocol can start with equilibrium metrology and adaptively increase the driving time $t$ as the posterior narrows.
In the next section, we propose an algorithm to implement this adaptive strategy.

\subsection{Adaptive protocol}\label{sec5-2}

\begin{figure*}[htbp]
    \centering
    \includegraphics[width=\textwidth]{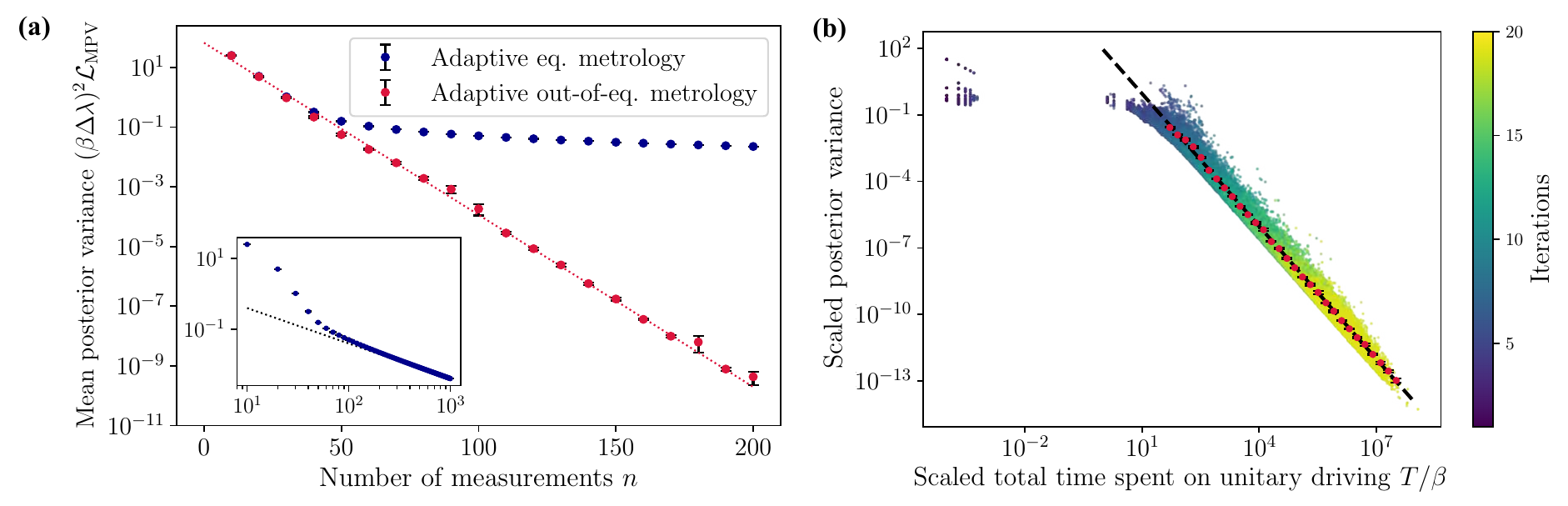}
    \caption{
    \textbf{(a)} Semilog plot of the scaled MPV $(\beta\Delta\lambda)^2\mathcal{L}_{\rm MPV}$ versus the number of measurements for adaptive equilibrium metrology (blue) and its out-of-equilibrium counterpart (red).
    Points represent posterior variances averaged over $100,000$ (blue) and $4,000$ (red) independent simulation runs, recorded after each iteration.
    The number of measurements per iteration is fixed at $n_{\rm meas}=10$.
    Both protocols start from the same Gaussian prior $\theta\sim\mathcal{N}(\mu,(10/\beta\Delta\lambda)^2)$, where $\mu$ is arbitrarily.
    \textbf{(Inset)} Log-log plot of the scaled MPV versus the number of measurements $n$ for adaptive equilibrium metrology.
    The dotted line represents $4/n$, confirming the asymptotic behaviour in Eq.~\eqref{eq5-2-1}.
    \textbf{(b)} Scaled posterior variance (posterior variance non-dimensionalised by multiplying by $(\beta\Delta \lambda)^2$) versus scaled total unitary driving time $T/\beta$ for adaptive out-of-equilibrium metrology.
    Scatter points represent individual runs recorded after each iteration across all $4,000$ simulations, coloured according to the iteration index.
    Red markers indicate the MPV within each time bin, with bins equally spaced on a logarithmic scale from $10^{1.6}$ to $10^{7.6}$ in steps of $10^{0.2}$.
    A linear fit to these binned values (black dashed line) yields a scaling exponent of $-1.993\pm 0.008$, consistent with Heisenberg scaling.
    }
    \label{fig5-2-1}
\end{figure*}

One way to account for the trade-off between local precision and prior information is to optimise the driving time in Eq.~\eqref{eq2-3-14} by minimising the Bayesian MPV $\mathcal{L}_{\rm MPV}$ in Eq.~\eqref{eq2-3}, as previously considered in dynamical metrology \cite{PhysRevA.84.052315,Ferrie2013}.
Since $\lambda$ depends only on the prior, this is equivalent to maximising the pseudo-gain $\mathcal{G}$ in Eq.~\eqref{eq:gain}, following Refs.~\cite{PRXQuantum.3.040330,rq95-zq9r}.

At each round, we implement the kick-and-quench scheme using the optimal driving time $t_{\rm opt}$ and the current prior mean $\tilde{\vartheta}_p$, followed by projective measurements in the SLD eigenbasis at $\theta = \tilde{\vartheta}_{p}$.
The measurement outcomes update the prior through Bayes' theorem, yielding the posterior that serves as the prior for the next round.
Because the optimisation considers only the next measurement round, the resulting protocol is a greedy adaptive strategy \cite{Andr__2026}, with classical feedforward determining the aforementioned optimal driving time, control Hamiltonian, and measurement basis.
The complete procedure is summarised in the pseudocode below.

\par\bigskip
\hrule
\nobreak\smallskip
\noindent\textbf{Adaptive out-of-equilibrium metrology}
\par\nobreak\smallskip
\hrule
\nobreak\smallskip

\begin{algorithmic}
\State \textbf{Inputs:}
Initial prior $p_0(\theta)$, number of iterations $n_{\rm iter}$, number of measurements per iteration $n_{\rm meas}$.

\For{$k = 0$ to $n_{\rm iter}-1$}
    \State \textbf{1. Prior mean:}
    Compute $\tilde{\vartheta}_p = \mathbb{E}_{p_k}[\theta]$.

    \State \textbf{2. Optimal driving time:}
    Find $t_{\rm opt} = \arg\max_t \mathcal{G}(t)$, where the pseudo-gain $\mathcal{G}(t)$ is evaluated for the kick-and-quench scheme in Eq.~\eqref{eq2-3-14}, with $\theta_0 = \tilde{\vartheta}_p$ and projective measurements in the eigenbasis of the SLD $L_{\beta,\tilde{\vartheta}_p}(t)$.

    \State \textbf{3. Kick-and-quench evolution and measurement:}
    Implement the kick-and-quench scheme with driving time $t_{\rm opt}$ and $\theta_0 = \tilde{\vartheta}_p$, followed by a projective measurement in the eigenbasis of $L_{\beta,\tilde{\vartheta}_p}(t_{\rm opt})$.
    Repeat this procedure $n_{\rm meas}$ times to collect the measurement outcomes $\bm{x}_k$.

    \State \textbf{4. Posterior update:}
    Compute $p_{k+1}(\theta) = p(\theta | \bm{x}_k)$ via Bayes' theorem using prior $p_k(\theta)$.
\EndFor

\State \textbf{Return:}
Final posterior distribution $p_{n_{\rm iter}}(\theta)$.
\end{algorithmic}

\par\nobreak\smallskip
\hrule
\bigskip

To evaluate the performance of this protocol, we compare it with adaptive equilibrium metrology.
In the latter, only the control Hamiltonian and measurement basis are updated according to the prior mean $\tilde{\vartheta}_p$, since the driving time $t$ is absent.
Figure~\ref{fig5-2-1}(a) shows numerical simulations of both protocols for systems in which $\partial_\theta H_\theta$ is independent of $\theta$, starting from the same Gaussian prior $\theta \sim \mathcal{N}(\mu,(10/\beta\Delta\lambda)^2)$, where $\mu$ can be chosen arbitrarily.
As can be observed, adaptive out-of-equilibrium metrology (red) reduces the MPV substantially faster than adaptive equilibrium metrology (blue).

To understand this difference, consider the asymptotic behaviour of adaptive equilibrium metrology.
As the number of measurements increases, the prior mean $\tilde{\vartheta}_p$ approaches the true parameter, so that the control Hamiltonian and, when parameter-dependent, the measurement basis converge to their locally optimal choices.
Consequently, the protocol can be considered as becoming asymptotically i.i.d., which heuristically motivates applying Eq.~\eqref{eq2-4}.
Furthermore, the CFI approaches the supremum of the QFI for thermal equilibrium metrology in Eq.~\eqref{eq1-2}.
Since $\partial_\theta H_\theta$ is assumed to be independent of $\theta$, this supremum is constant, and Eq.~\eqref{eq2-4} gives
\begin{align}\label{eq5-2-1}
    \lim_{n\to\infty}n\mathcal{L}_{\rm MPV}
    = \int{\rm d}\theta\,
    \frac{p(\theta)}
    {{\rm sup}_{H^{\rm C}} \mathcal{F}_Q[\rho_{\beta,\theta}]}
    = \frac{4}{(\beta\Delta\lambda)^2}.
\end{align}
Such a $1/n$ scaling is confirmed by the inset of Fig.~\ref{fig5-2-1}(a).

On the other hand, in out-of-equilibrium metrology, the driving time $t$ is adaptively increased as the posterior narrows.
Since the supremum of the QFI in Eq.~\eqref{eq2-3-1} scales quadratically with $t$ in the long-time regime, the sensitivity continues to increase throughout the protocol.
This differs fundamentally from the equilibrium case, where the sensitivity is restricted by the constant QFI supremum.
As a result, $\mathcal{L}_{\rm MPV}$ decreases exponentially with the number of measurements, as observed in Fig.~\ref{fig5-2-1}(a).
Such an exponential decrease has been observed in adaptive dynamical metrology  \cite{PhysRevA.84.052315,Ferrie2013}.

Since the number of measurements alone does not account for the time required by the adaptive protocol, we next consider the total time spent on unitary driving $T$ as the resource \footnote{
The overall protocol execution time is distinct from the total unitary driving time, as it also includes the time required for initial-state thermalisation.
Since the control Hamiltonian $H^{\mathrm{C}}(0)$ governing the Gibbs state changes adaptively across iterations, the initial states cannot be prepared in advance.
Consequently, the system must undergo thermalisation under the updated Hamiltonian at each step.
}.
Figure~\ref{fig5-2-1}(b) shows the posterior variance as a function of $T$ across 4,000 simulated runs.
The scattered points correspond to individual runs at each iteration, while the red markers represent the MPV within each time bin.
A linear fit to these means yields a scaling exponent of $-1.993\pm0.008$.

To assess the scaling of our adaptive protocol, we compare it with the known result for adaptive dynamical metrology under unitary dynamics, where the MPV is lower-bounded by $\pi^2/(T^2\Delta\lambda^2)$.
This bound is asymptotically tight, establishing the optimal $T^{-2}$ Heisenberg scaling \cite{PhysRevLett.124.030501}.
We expect the same scaling limit to hold in our setting, since the QFI supremum in Eq.~\eqref{eq2-3-1} approaches $t^2\Delta\lambda_\theta^2$ in the long-time regime.
Our numerical results are consistent with this expectation.
A rigorous proof that Heisenberg scaling is optimal in our setting and that our adaptive protocol attains it is left for future work.

Despite this precision enhancement, out-of-equilibrium metrology can occasionally become trapped near an incorrect parameter value, a behaviour not observed in the equilibrium simulations considered here.
In 5 out of 4,000 runs, the posterior mean deviated from the true parameter by $10\sigma$, where $\sigma$ denotes the posterior standard deviation, corresponding to a failure rate of order $10^{-3}$.
Such failures occur when successive low-probability measurement outcomes cause the posterior distribution to concentrate around an incorrect parameter value.
As the posterior narrows, the protocol selects longer driving times, making it difficult to recover the true parameter due to the non-monotonicity of the likelihood function discussed in Sec.~\ref{sec5-1}.

One way to reduce the failure rate is to choose a driving time $t$ shorter than the value obtained by minimising $\mathcal{L}_{\rm MPV}$.
Alternatively, the failure rate can be substantially reduced by extending the control Hamiltonian to a Hilbert space of dimension $d>2$, incorporating additional eigenstates of $\partial_\theta H_\theta$ beyond $\ket{\lambda_{\rm M/m}}$, at the cost of a reduced QFI.
Increasing the number of measurement outcomes to $x\in\{1,2,\ldots,d\}$ reduces the possibility that distinct parameter values yield identical outcome distributions, $p(x|\theta_1)=p(x|\theta_2)$ for all $x$, thereby suppressing parameter ambiguities.

\section{Conclusions and outlook}\label{sec6}

In this work, we have established the supremum of the QFI over time-dependent control Hamiltonians for estimating unknown system parameters using thermal states driven out of equilibrium (Eq.~\eqref{eq2-3-1}).
This result quantifies the precision enhancement available beyond thermal equilibrium metrology.
For short driving times, this enhancement scales quadratically with the driving duration $t$, whereas in the long-time regime the supremum approaches that of dynamical metrology under unitary evolution.

We have further shown that the supremum is attained, by a kick-and-quench protocol, without requiring continuous time-dependent control.
Moreover, while the unrestricted supremum in Eq.~\eqref{eq2-3-1} diverges in the low-temperature regime, imposing an energy gap $E_{\Delta}$ between the ground state and the first excited state yields a finite QFI supremum in this limit (Eq.~\eqref{eq4-3-1}).

To extend these results beyond the local regime, where the QFI formalism typically applies, we have also developed an adaptive Bayesian protocol based on the kick-and-quench scheme.
The control Hamiltonian and measurement basis are determined by the mean of an iteratively updated prior, while the driving time is selected by maximising the Bayesian precision gain $\mathcal{G}$ (Eq.~\eqref{eq:gain}).

Numerical simulations show a substantial improvement over adaptive thermal equilibrium metrology.
Whereas the latter exhibits the standard $1/n$ scaling of the MPV with the number of measurements $n$, the adaptive out-of-equilibrium protocol achieves an approximately exponential reduction over the range studied.
When expressed as a function of the total unitary driving time, the posterior variance follows a power law $T^{\alpha}$ with a fitted exponent of $\alpha$ close to the Heisenberg exponent of $-2$.
These findings highlight a route toward enhanced sensing in platforms where thermal Gibbs states can be prepared, coherent unitary control is accessible, and environmental dissipation is sufficiently suppressed.
Potential applications include quantum sensors such as magnetometers and accelerometers, as well as the estimation of coupling constants and transition frequencies.

Nonetheless, it is worth noting that our analysis assumes unitary dynamics, whereas environmental noise, including dissipative losses \cite{PhysRevA.80.013825} and dephasing \cite{PhysRevA.84.012103, PhysRevLett.109.233601, kaufmann2026entanglementenhancedsensingqubits}, can degrade the QFI.
Developing protocols that are robust against environmental noise and imperfections in control and measurement is a compelling direction for future research.
The role of locality constraints in many-body systems also warrants further investigation. 
Notably, the one-dimensional Ising-chain example of Ref.~\cite{PhysRevLett.134.010801} shows that the QFI supremum can be achieved using local nearest-neighbour controls.
Determining the general conditions under which such experimentally feasible controls suffice to attain the QFI supremum, and characterizing the attainable QFI more generally under locality constraints, remain important open questions.

Finally, our estimation framework could also be extended to account for uncertainty in the initial Gibbs-state temperature, including joint adaptive estimation of the target parameter and inverse temperature.
Beyond the locally QFI-optimised strategy considered here, a fully Bayesian approach could optimise the state and measurement globally by directly maximising the information gain ${\rm Tr}[\bar{\rho}_0 \mathcal{S}^2]$ (see Sec.~\ref{sec2-1}).
Further avenues include multiparameter estimation, e.g., in the context of Hamiltonian learning \cite{PhysRevLett.133.040802, PhysRevLett.130.200403, Dutkiewicz2024advantageofquantum, NaturePhys10.1038.2021, 9996607, 10.1145/3618260.3649619}, and exploring whether the metrological advantage demonstrated here for unitary driving of thermal states persists in more general nonequilibrium processes.\\

\section*{Acknowledgements}
All authors acknowledge funding by a Japan-UK collaborative grant on quantum technologies, supported by JST as part of Adopting Sustainable Partnerships for Innovative Research Ecosystem (ASPIRE), Grant No. JPMJAP25A1, and supported by UKRI, Grant No. UKRI3702, ``Quantum Control and Sensing (QCS)''.
T.I. acknowledges support by KAKENHI Grant No. JP25KJ0839 from the Japan Society for the Promotion of Science (JSPS) and the Forefront Physics and Mathematics Program to Drive Transformation (FoPM), a World-Leading Innovative Graduate Study (WINGS) Program, the University of Tokyo.
MU is supported by the RIKEN TRIP initiative.
MTM and HKY are supported by a Royal Society University Research Fellowship (URF-T-261001).
JA gratefully acknowledges funding from EPSRC (EP/R045577/1) and from UKRI (UKRI3778), and thanks the Royal Society for support.
The authors also acknowledge the use of ChatGPT (GPT-5.6 Luna, GPT-6 Luna) and Gemini (Gemini 3.1 Pro, Gemini 4 Neon) to cross-check calculations, develop and verify code, and improve the clarity of the manuscript.

\bibliography{refs}

\medskip
\onecolumngrid
\appendix
\cleardoublepage

\let\addcontentsline\oldaddcontentsline

\begin{center}
\textbf{\large Supplemental material}
\end{center}

\setcounter{equation}{0}
\setcounter{figure}{0}
\setcounter{table}{0}
\setcounter{section}{0}
\counterwithout{equation}{section}
\renewcommand{\theequation}{S\arabic{equation}}
\renewcommand{\thefigure}{S\arabic{figure}}
\setcounter{thm}{0}
\renewcommand{\thethm}{S\arabic{thm}}

\vspace{-0.5cm}
\tableofcontents

\section{Asymptotic limit of the mean posterior variance}
\label{sec:asymptotic-limit}

In this section, we derive the asymptotic behaviour of the mean posterior variance (MPV) given in Eq.~\eqref{eq2-4} in the main text.
The proof relies on the asymptotic normality of the posterior guaranteed by the Bernstein-von Mises theorem (Theorem \ref{Theorem-S12}).
After introducing preliminary definitions, we apply this theorem to complete the derivation in Theorem \ref{Theorem-S13}.
The presentation is based on Refs.~\cite{Vaart_1998, vandervaart2023weak}.

\begin{defn}[Probability space and random variable]\label{Definition-S1}
    A probability space is a measure space $(\Omega, \mathfrak{F}, P)$, where $\Omega$ is a sample space, $\mathfrak{F}$ is a $\sigma$-algebra of subsets of $\Omega$, and $P$ is a probability measure on $(\Omega, \mathfrak{F})$, a measure satisfying $P(\Omega) = 1$. 
    A real-valued random variable is a measurable function from $(\Omega, \mathfrak{F})$ to $(\mathbb{R}, \mathcal{B}(\mathbb{R}))$, where $\mathcal{B}(\mathbb{R})$ denotes the Borel $\sigma$-algebra on $\mathbb{R}$.
\end{defn}

\begin{defn}[Convergence in distribution / weak convergence]\label{Definition-S2}
    Let $\{X_n\}$ be a sequence of real-valued random variables and $X$ be a real-valued random variable, not necessarily defined on the same probability space. 
    Denote the probability space on which $X_n$ and $X$ are defined by $(\Omega_n, \mathfrak{F}_n, P_n)$ and $(\Omega, \mathfrak{F}, P)$, respectively. 
    We say that $\{X_n\}$ converges to $X$ in distribution if and only if for all points of continuity $x$ of the cumulative distribution function $x \mapsto P(X\leq x)$,
    \begin{align}
        P_{n}(X_{n}\leq x) \underset{n\to\infty}{\to} P(X\leq x).
    \end{align}
    We denote the convergence in distribution as $X_{n} \leadsto X$.
\end{defn}

\begin{defn}[Convergence in probability]\label{Definition-S3}
    Let $(\Omega, \mathfrak{F}, P)$ be a probability space, $\{X_n\}$ be a sequence of real-valued random variables defined on $(\Omega, \mathfrak{F}, P)$, and $X$ be a real-valued random variable defined on the same probability space. 
    We say that $\{X_n\}$ converges to $X$ in probability if and only if
    \begin{align}
        \forall \varepsilon > 0\quad P(|X_{n} - X|>\varepsilon) \underset{n\to \infty}{\to} 0,
    \end{align}
    where $P(\alpha)$ denotes the probability that $\alpha$ is true. 
    We denote the convergence in probability by placing the probability measure above the arrow as $X_{n} \overset{P}{\to} X$.
\end{defn}

\begin{defn}[Almost sure convergence]\label{Definition-S4}
    Let $(\Omega, \mathfrak{F}, P)$ be a probability space, $\{X_n\}$ be a sequence of real-valued random variables defined on $(\Omega, \mathfrak{F}, P)$, and $X$ be a real-valued random variable defined on the same probability space. We say that $\{X_n\}$ converges almost surely to $X$ if and only if
    \begin{align}
        P\left(\lim_{n \to \infty}|X_{n} - X| = 0\right) = 1.
    \end{align}
    We denote the almost sure convergence as $X_{n}\overset{\textrm{a.s.}}{\to}X$.
\end{defn}
Almost sure convergence is the strongest, convergence in probability is the next, and the convergence in distribution is the weakest.
\begin{align}
    X_{n} \overset{\rm a.s.}{\to} X \implies X_{n} \overset{P}{\to} X \implies X_n \leadsto X.
\end{align}

\begin{lemma}[Equivalent statement for convergence in probability]\label{Lemma-S5}
    Let $(\Omega, \mathfrak{F}, P)$ be a probability space, $\{X_n\}$ be a sequence of real-valued random variables defined on $(\Omega, \mathfrak{F}, P)$, and $X$ be a real-valued random variable defined on the same probability space. 
    The following two statements are equivalent:
    \begin{enumerate}[1.]
        \item $X_n \overset{P}{\to} X$.
        \item For any subsequence $\{X_{n_j}\}_{j = 1}^{\infty}$ of sequence of random variables $\{X_n\}$, there exists a further subsequence $\{X_{n_{j_k}}\}_{k = 1}^{\infty}$ that converges almost surely to $X$.
    \end{enumerate}
\end{lemma}

\begin{defn}[Asymptotic uniform integrability]\label{Definition-S6}
    Let $\{X_n\}$ be a sequence of real random variables defined on probability spaces $(\Omega_{n}, \mathfrak{F}_{n}, P_n)$. 
    A sequence of random variables $\{X_n\}$ is called asymptotically uniformly integrable if and only if
    \begin{align}
        \lim_{M\to\infty}\limsup_{n\to \infty}\mathbb{E}_{P_n}[|X_n|\mathbbm{1}_{|X_n|>M}] = 0,
    \end{align}
    where $M>0$ is an arbitrary threshold, $\mathbbm{1}_{|X_n|>M}$ is an indicator function, and $\mathbb{E}_{P_n}$ denotes expectation with respect to $P_n$.
\end{defn}

\begin{thm}[\cite{Vaart_1998}]\label{Theorem-S7}
    Suppose that $X_n \leadsto X$, where $X$ takes its value in $C\subset \mathbb{R}$.
    Let $f: \mathbb{R}\to \mathbb{R}$ be a measurable function which is continuous at every point in $C$. 
    If the sequence of random variables $\{f(X_n)\}$ is asymptotically uniformly integrable, $\mathbb{E}_{P_n}[f(X_n)]\to \mathbb{E}_{P}[f(X)]$.
\end{thm}

\begin{defn}[Convergence in total variation]\label{Definition-S9}
    Let $\{X_n\}$ be a sequence of real-valued random variables. We say that $\{X_n\}$ converges to a random variable $X$ in total variation if and only if
    \begin{align}
        \lim_{n\to \infty}\underset{B}{\rm sup}|P(X_{n}\in B) - P(X\in B)| = 0,
    \end{align}
    where the supremum is taken over all measurable sets $B \subset \mathbb{R}$.
\end{defn}
Convergence in total variation is stronger than convergence in distribution.

\begin{defn}[Total variation distance]\label{Definition-S10}
    Let $X$ and $Y$ be random variables defined on probability spaces $(\omega_{X}, \mathfrak{F}_{X}, P_{X})$ and $(\omega_{Y}, \mathfrak{F}_{Y}, P_{Y})$ respectively. Let us assume that two random variables both have probability density functions $p_{X}$ and $p_{Y}$ respectively. The total variation distance between $p_{X}$ and $p_{Y}$, which we denote as $\|p_{X} - p_{Y}\|_{\rm TV}$, is defined as
    \begin{align}
        \|p_{X} - p_{Y}\|_{\rm TV} \coloneq \sup_{B}|P_{X}(X \in B) - P_{Y}(Y \in B)| = \frac{1}{2} \int_{\mathbb{R}} |p_{X}(x) - p_{Y}(x)| \dd x.
    \end{align}
\end{defn}

Consider a family of probability measures $\{P_{\theta}\}_{\theta \in \Theta}$ parametrised by $\theta \in \Theta \subset \mathbb{R}$. 
When the distribution of a random variable $X$ admits a family of probability functions $p(x | \theta)$, we can define differentiability in quadratic mean, which is a key differentiability condition with respect to $\theta$.

\begin{defn}[Differentiability in quadratic mean]\label{Definition-S11}
    Let $\Theta$ be an open subset of $\mathbb{R}$ and $\{p(x|\theta)\}\ (\theta \in \Theta)$ a family of probability density functions. 
    We say $\{p(x|\theta)\}$ is differentiable in quadratic mean at $\theta$ if and only if there exists a measurable function $\dot{\ell}_{\theta}(x)$ such that
    \begin{align}
        \int \qty[\sqrt{p(x|\theta + h)} - \sqrt{p(x|\theta)} - \frac{1}{2}h\dot{\ell}_{\theta}(x)\sqrt{p(x|\theta)}]^2{\rm d}x = o(h^2), \quad h\to 0.
    \end{align}
\end{defn}
Typically, $\dot{\ell}_{\theta}(x) = \pdv{\theta}\log p(x|\theta)$.
Let us consider an independent and identically distributed (i.i.d.) sample of size $n$, defined on the product probability space $(\Omega^{n}, \mathfrak{F}^{n}, P_{\theta}^{n})$, and denote the vector of random variables as $\bm{X}_n = (X_1, \dots, X_n)$.
We denote by $P_\theta^\infty$ the corresponding infinite product probability measure.
In the Bayesian framework, given a prior density $p(\theta)$ and a parametrised probability function $p(x|\theta)$, the posterior distribution is given by $p(\theta | \bm{X}_n) = p(\theta) p(\bm{X}_{n}|\theta)/\int {\rm d}\theta^{\prime}\ p(\theta^{\prime}) p(\bm{X}_n|\theta^{\prime})$.
In the asymptotic limit $n \to \infty$, the posterior approaches a normal distribution; for i.i.d. random variables, this asymptotic normality is formally established by the Bernstein–von Mises theorem.

\begin{thm}[Bernstein-von Mises theorem \cite{Vaart_1998}]\label{Theorem-S12}
    Let $\Theta$ be an open subset of $\mathbb{R}$ and $\{p(x|\theta)\}\ (\theta \in \Theta)$ be a family of probability density functions. Assume that $\{p(x|\theta)\}$ is differentiable in quadratic mean at $\theta_{\rm T}$ with non-zero CFI $\mathcal{F}_{C}({\theta_{\rm T}})$ and that there exists a sequence of uniformly consistent tests $\{\phi_{n}(\bm{x}_n)\}$ for testing $H_{0} : \theta = \theta_{\rm T}$ and $H_{1}: |\theta - \theta_{\rm T}|\geq \varepsilon$ for every $\varepsilon > 0$, i.e.,
    \begin{align}
        \forall\varepsilon > 0,\ \exists \{\phi_n(\bm{x}_n)\}:
        \,
        \int \dd\bm{x}_n \phi_n(\bm{x}_n)
        \prod_{k=1}^{n}p(x_k|\theta_{\rm T})
        \underset{n\to\infty}{\to} 0,
        \,
        \underset{|\theta-\theta_{\rm T}|\geq\varepsilon}{\rm sup}
        \int \dd\bm{x}_n (1-\phi_n(\bm{x}_n))
        \prod_{k=1}^{n}p(x_k|\theta)
        \underset{n\to\infty}{\to} 0.
    \end{align}
    Moreover, let the prior distribution $p(\theta)$ be continuous in a neighbourhood of $\theta_{\rm T}$ and non-zero at $\theta_{\rm T}$. Let $\bm{X}_n$ be $n$ independent random variables where each of them follows the probability distribution $p(x|\theta)$. Then, the difference of the posterior distribution of the scaled parameter $\varphi = \sqrt{n}(\theta - \theta_{\rm T})$ and a Gaussian distribution $\mathcal{N}(\Delta_{n, \theta_{\rm T}}(\bm{X}_n), \mathcal{F}_{C}(\theta_{\rm T})^{-1})$ in the total variation norm converges to $0$ in probability of $P_{\theta_{\rm T}}^{n}$:
    \begin{align}\label{eqBvM}
        \|p_{\varphi}(\varphi | \bm{X}_{n}) - \mathcal{N}(\Delta_{n, \theta_{\rm T}}(\bm{X}_n), \mathcal{F}_{C}(\theta_{\rm T})^{-1})\|_{\rm TV}\overset{P_{\theta_{\rm T}}^{n}}{\to}0,
    \end{align}
    where $\mathcal{F}_{C}(\theta_{\rm T})$ is the CFI (FI) of $p(x|\theta)$ given at $\theta = \theta_{\rm T}$, and $\Delta_{n, \theta_{\rm T}}(\bm{x}_n)$ is a quantity that depends on the outcome $\bm{x}_n$ as follows:
    \begin{align}
        \Delta_{n, \theta_{\rm T}}(\bm{X}_n) \coloneq \frac{1}{\sqrt{n}\mathcal{F}_{C}(\theta_{\rm T})}\sum_{i= 1}^{n}\left.\pdv{\theta} \ln p(X_{i}|\theta)  \right|_{\theta = \theta_{\rm T}}.
    \end{align}
\end{thm}

Finally, we prove the asymptotic behaviour of the MPV introduced in Eq.~\eqref{eq2-4} in the main text, by applying the Bernstein-von Mises theorem.

\begin{thm}[Asymptotic behaviour of MPV]\label{Theorem-S13}
    Let $\Theta$ be an open subset of $\mathbb{R}$ and $\{p(x|\theta)\}\ (\theta \in \Theta)$ be a family of probability functions. 
    We initially have a prior $p(\theta)$ defined on $\Theta$, and then sample $n$ independent outcomes $\bm{x}_n$ to obtain the posterior $p(\theta|\bm{x}_n)$ according to Bayes' rule. 
    We define the MPV as follows:
    \begin{align}\label{eqS13-1}
        \mathcal{L}_{\rm MPV} = \int \dd\theta^{\prime}\ p(\theta^{\prime})\int \dd\bm{x}_n\ p(\bm{x}_n | \theta^{\prime}) \int \dd\theta\ p(\theta | \bm{x}_n) \qty(\theta - \langle \theta\rangle_{p(\theta | \bm{x}_n)})^2 ,
    \end{align}
    where $\langle \theta\rangle_{p(\theta | \bm{x}_n)}$ is the expectation value of $\theta$ under the posterior  $p(\theta | \bm{x}_n)$. 
    We define a scaled parameter $\varphi_{n} \coloneq \sqrt{n}(\theta - \theta^{\prime})$, where $\theta^{\prime}$ is a fixed value, and denote the posterior distribution of the scaled parameter as $p_{\Phi_{n}}(\varphi_{n} | \bm{X}_n)$. We assume the following:
    \begin{enumerate}[(i)]
    
        \item The assumptions used in the Bernstein-von Mises theorem. 
        Specifically,
              \begin{itemize}
                  \item $\{p(x | \theta)\}$ is differentiable in quadratic mean at every $\theta\in \Theta$.
                  \item $\forall \theta\in \Theta,\  \mathcal{F}_{C}(\theta) > 0$.
                  \item For every $\theta^{\prime}\in \Theta$ and every $\varepsilon > 0$, there exists a sequence of uniformly consistent tests $\{\phi_{n}(\bm{x}_n)\}$ for testing $H_{0}:\theta = \theta^{\prime}$ and $H_{1}: |\theta - \theta^{\prime}|\geq \varepsilon$.
                  \item The prior $p(\theta)$ is continuous and non-zero in $\Theta$.
              \end{itemize}
        
        \item Let $\psi_n \coloneq \varphi_n - \Delta_{n,\theta^{\prime}}(\bm{X}_n)$ be a shifted version of the scaled parameter, and let $\Psi_n$ denote the corresponding random variable with posterior density
        \begin{align}
            p_{\Psi_n}(\psi_n|\bm{X}_n)
            =
            p_{\Phi_n}(\psi_n+\Delta_{n,\theta^{\prime}}(\bm{X}_n)|\bm{X}_n).
        \end{align}
        We assume that, for all $\theta^{\prime}\in\Theta$, the sequence $\{\Psi_n^2\}$ is asymptotically uniformly integrable almost surely, i.e.,
        \begin{align}\label{eqS13-2}
            \forall \theta^{\prime}\in\Theta\quad
            P_{\theta^{\prime}}^{\infty}\qty(
            \lim_{M\to\infty}\limsup_{n\to\infty}
            \int_{|\psi_n|>M}{\rm d}\psi_n\,
            p_{\Psi_n}(\psi_n|\bm{X}_n)\psi_n^2
            =0
            )=1.
        \end{align}

        \item Let us denote the variance of $\Psi_{n}$ conditioned on $\bm{X}_n$ as ${\rm Var}[\Psi_{n}|\bm{X}_n]$. 
        We assume that the sequence of posterior variances $\{{\rm Var}[\Psi_{n}|\bm{X}_n]\}$ is asymptotically uniformly integrable, i.e.,
              \begin{align}\label{eqS13-3}
                  \lim_{M \to \infty}\limsup_{n \to \infty}\mathbb{E}_{P_{\theta^{\prime}}^n}\left[ {\rm Var}[\Psi_{n}|\bm{X}_n]\cdot \mathbbm{1}_{{\rm Var}[\Psi_{n}|\bm{X}_n] > M}\right] = 0.
              \end{align}
              
        \item The sequence of the averages of the posterior variance $\{\mathbb{E}_{P_{\theta^{\prime}}^n}[{\rm Var}[\Psi_{n}|\bm{X}_n]]\}$ is asymptotically uniformly integrable under the prior, i.e.,
        \begin{align}\label{eqS13-4}
            \lim_{M \to \infty} \limsup_{n \to \infty} \int_{\left\{\theta^{\prime} \in \Theta | \mathbb{E}_{P_{\theta^{\prime}}^n}[{\rm Var}[\Psi_{n}|\bm{X}_n]] > M\right\}}
            \dd \theta^{\prime} p(\theta^{\prime})
            \mathbb{E}_{P_{\theta^{\prime}}^n}[{\rm Var}[\Psi_{n}|\bm{X}_n]] = 0.
        \end{align}              
    \end{enumerate}
    Then, we have
    \begin{align}\label{eqS13-5}
        \lim_{n \to \infty} n\mathcal{L}_{\rm MPV} = \int{\rm d}\theta\ \frac{p(\theta)}{\mathcal{F}_{C}(\theta)}.
    \end{align}
\end{thm}

\noindent \textbf{Proof of Theorem \ref{Theorem-S13}}: 
By the Bernstein-von Mises theorem, we have Eq.~\eqref{eqBvM}. Since the total variation distance is invariant under the shift of a variable, we have
\begin{align}\label{eqS13-6}
    \|p_{\Psi_n}(\psi_n | \bm{X}_{n}) - \mathcal{N}(0, \mathcal{F}_{C}(\theta^{\prime})^{-1})\|_{\rm TV} \overset{P_{\theta^{\prime}}^{n}}{\to} 0.
\end{align}
From the equivalent statement for convergence in probability, for any subsequence $\{\bm{X}_{n_j}\}_{j = 1}^{\infty}$, there exists a further subsequence $\{\bm{X}_{n_{j_k}}\}_{k = 1}^{\infty}$ such that the total variation distance converges to $0$ almost surely under $P_{\theta^{\prime}}^{\infty}$, i.e.,
\begin{align}\label{eqS13-7}
    P_{\theta^{\prime}}^{\infty}\qty(\lim_{k \to \infty}\|p_{\Psi_{n_{j_k}}}(\psi_{n_{j_k}} | \bm{X}_{n_{j_k}}) - \mathcal{N}\qty(0, \mathcal{F}_{C}(\theta^{\prime})^{-1})\|_{\rm TV} = 0) = 1.
\end{align}
Let $\Gamma$ be a random variable distributed according to $\mathcal{N}(0, \mathcal{F}_{C}(\theta^{\prime})^{-1})$.
Then, Eq.~\eqref{eqS13-7} implies that $\{\Psi_{n_{j_{k}}}\}$ converges to $\Gamma$ in total variation almost surely.
Since convergence in total variation implies convergence in distribution, $\Psi_{n_{j_k}} \leadsto \Gamma$.
By assumption (ii), $\{\Psi_{n}^2\}$ is asymptotically uniformly integrable almost surely. 
Because any subsequence of $\{\Psi_{n}^2\}$ inherits this property, Theorem \ref{Theorem-S7} implies that $\lim_{k \to \infty} \mathbb{E}[\Psi_{n_{j_k}}^2] = \mathbb{E}[\Gamma^2]$ holds almost surely. 
Written explicitly, this reads
\begin{align}
    \lim_{k \to \infty}\int {\rm d}\psi_{n_{j_k}}\ p_{\Psi_{n_{j_k}}}(\psi_{n_{j_k}}|\bm{X}_{n_{j_k}})\psi_{n_{j_k}}^2 & = \mathbb{E}[\Gamma^2] = \mathcal{F}_{C}(\theta^{\prime})^{-1}.
\end{align}
The asymptotic uniform integrability of $\{\Psi_{n}^2\}$ implies the asymptotic uniform integrability of $\{\Psi_{n}\}$. 
This can be shown by taking $\limsup_{n\to \infty}$ and $\lim_{M \to \infty}$ of the following inequality:
\begin{align}
    M \mathbb{E}[|\Psi_n| \cdot\mathbbm{1}_{\{|\Psi_n| > M\}}] \le \mathbb{E}[\Psi_n^2\cdot \mathbbm{1}_{\{|\Psi_n| > M\}}].
\end{align}
Therefore, $\lim_{k \to \infty}\mathbb{E}[\Psi_{n_{j_k}}] = \mathbb{E}[\Gamma]$ also holds almost surely from Theorem \ref{Theorem-S7}. 
Written explicitly once more, we have
\begin{align}
    \lim_{k \to \infty}\int {\rm d}\psi_{n_{j_k}}\ p_{\Psi_{n_{j_k}}}(\psi_{n_{j_k}}|\bm{X}_{n_{j_k}})\psi_{n_{j_k}} & = \mathbb{E}[\Gamma] = 0.
\end{align}
This convergence leads to the satisfaction of the following equality almost surely:
\begin{align}
    \lim_{k \to \infty}{\rm Var}[\Psi_{n_{j_k}}|\bm{X}_{n_{j_k}}] & = \lim_{k \to \infty}\mathbb{E}[\Psi_{n_{j_k}}^2] - \qty(\lim_{k \to \infty}\mathbb{E}[\Psi_{n_{j_k}}])^2 = \frac{1}{\mathcal{F}_{C}(\theta^{\prime})}.
\end{align}
Therefore, the variance of the scaled posterior distribution $p_{\Psi_{n_{j_k}}}(\psi_{n_{j_k}} | \bm{X}_{n_{j_k}})$ converges almost surely to $1/\mathcal{F}_{C}(\theta^{\prime})$ as $k \to \infty$. 
Since for any subsequence $\{\bm{X}_{n_j}\}$ there exists a further subsequence $\{\bm{X}_{n_{j_k}}\}$ along which ${\rm Var}[\Psi_{n_{j_k}}|\bm{X}_{n_{j_k}}]$ converges almost surely to $1/\mathcal{F}_{C}(\theta^{\prime})$ almost surely, Lemma \ref{Lemma-S5} implies that
\begin{align}
    {\rm Var}[\Psi_{n}|\bm{X}_n] \overset{P_{\theta^{\prime}}^{n}}{\to} \frac{1}{\mathcal{F}_{C}(\theta^{\prime})}.
\end{align}
Recalling that the convergence in probability implies convergence in distribution, it follows from assumption (iii) and Theorem \ref{Theorem-S7} that
\begin{align}
    \lim_{n \to \infty} \mathbb{E}_{P_{\theta^{\prime}}^n}\left[{\rm Var}[\Psi_{n} | \bm{X}_n]\right] = \frac{1}{\mathcal{F}_{C}(\theta^{\prime})}.
\end{align}
By scaling the parameter, the MPV can be rewritten as follows:
\begin{align}
    n\mathcal{L}_{\rm MPV} & = \int {\rm d}\theta^{\prime}\ p(\theta^{\prime}) \int{\rm d}\bm{x}_n\ p(\bm{x}_n| \theta^{\prime})\int {\rm d}\psi_n \ p_{\Psi_n}(\psi_n | \bm{x}_n)\qty(\psi_n - \langle  \psi_n \rangle_{p_{\Psi_n}(\psi_n | \bm{x}_n)})^2 \notag \\
                           & = \int {\rm d}\theta^{\prime}\ p(\theta^{\prime})  \mathbb{E}_{P_{\theta^{\prime}}^n}\left[{\rm Var}[\Psi_{n}|\bm{X}_n]\right].
\end{align}
Finally, by assumption (iv) and Theorem~\ref{Theorem-S7}, we can interchange the limit and the integral, which yields
\begin{align}
    \lim_{n \to \infty}n\mathcal{L}_{\rm MPV} = \int {\rm d}\theta^{\prime}\ \frac{p(\theta^{\prime})}{\mathcal{F}_{C}(\theta^{\prime})}.
\end{align}
\qed

\section{Analytical calculations of the QFI}\label{sec:AppB}

\subsection{Introduction to Bures and logarithmic multiplication superoperators and the QFI}\label{sec:AppB-1}

In this section, we derive the analytical expression of the QFI introduced in the main text. 
We first define the Bures and logarithmic multiplication superoperators, $\mathbb{J}_{{\rm B}, \rho}$ and $\mathbb{J}_{{\rm L}, \rho}$, respectively, and establish their key properties. 
The definitions are given by
\begin{subequations}
\begin{align}
    \mathbb{J}_{{\rm B}, \rho}(A) &\coloneq \frac{\rho A + A\rho}{2},\label{eqA-1-1}\\
    \mathbb{J}_{{\rm L}, \rho}(A) &\coloneq \int_{0}^{1}{\rm d}s\ \rho^{s}A\rho^{1-s},\label{eqA-1-2}
\end{align}
\end{subequations}
where $A$ is an operator.
These superoperators represent particular cases of the general Petz-Fisher multiplication superoperators \cite{Scandi_2025}. 
Their inverses are given by
\begin{subequations}
\begin{align}
    \mathbb{J}_{{\rm B}, \rho}^{-1}(A) &= 2\int_{0}^{\infty}{\rm d}s\ e^{-\rho s}A e^{-\rho s},\label{eqA-2-1}\\
    \mathbb{J}_{{\rm L}, \rho}^{-1}(A) &= \int_{0}^{\infty}{\rm d}s\ \frac{1}{\rho + s}A\frac{1}{\rho + s}. \label{eqA-2-2}
\end{align}
\end{subequations}
When $\rho$ is not full-rank, conventional inverses do not exist.
We therefore interpret $\mathbb{J}_{{\rm B}, \rho}^{-1}$ and $\mathbb{J}_{{\rm L}, \rho}^{-1}$ as the Moore-Penrose pseudoinverses of $\mathbb{J}_{{\rm B}, \rho}$ and $\mathbb{J}_{{\rm L}, \rho}$, respectively \cite{PhysRevA.97.042322}.
The superoperators in Eqs.~(\ref{eqA-1-1}--\ref{eqA-2-2}) are self-adjoint with respect to the Hilbert-Schmidt inner product, satisfying ${\rm Tr}[A^{\dagger}\mathbb{J}(B)] = {\rm Tr}[(\mathbb{J}(A))^{\dagger}B]$ for any operators $A$ and $B$.
Since they also satisfy $(\mathbb{J}(A))^{\dagger} = \mathbb{J}(A^{\dagger})$, they preserve Hermiticity.

Let $\{\ket{j}\}$ be an eigenbasis of $\rho$, such that $\rho = \sum_{j} p_j\ketbra{j}{j}$. 
Then, Eqs.~\eqref{eqA-1-1} and \eqref{eqA-1-2} are diagonalised by $\{\ketbra{j}{k}\}$, as shown by the following equations:
\begin{subequations}
\begin{align}
    \mathbb{J}_{{\rm B}, \rho}(\ketbra{j}{k}) &= \frac{p_j + p_k}{2}\ketbra{j}{k},\label{eqA-3-1}\\
    \mathbb{J}_{{\rm L}, \rho}(\ketbra{j}{k}) &= \frac{p_j - p_k}{\ln{p_j}- \ln{p_k}}\ketbra{j}{k}.\label{eqA-3-2}
\end{align}
\end{subequations}
For $j=k$ or degenerate eigenvalues $p_j = p_k\ (j\neq k)$, the action of $\mathbb{J}_{{\rm L}, \rho}$ reduces to $\mathbb{J}_{{\rm L}, \rho}(\ketbra{j}{k}) = p_j\ketbra{j}{k}$, which corresponds to taking the limit of $p_k \to p_j$ in Eq.~\eqref{eqA-3-2}.
Furthermore, if $p_{j} = 0$ or $p_{k} = 0$, $\mathbb{J}_{{\rm L}, \rho}(\ketbra{j}{k}) = 0$, which follows directly from Eq.~\eqref{eqA-1-2}.
Similarly the (pseudo)inverse of the Bures multiplication superoperator is expressed in terms of this eigenbasis of $\rho$ as
\begin{align}\label{eqA-3-3}
    \mathbb{J}_{{\rm B}, \rho}^{-1}(A) = \sum_{\substack{j, k\\p_j + p_k\neq  0}}\frac{2}{p_j + p_k}\mel{j}{A}{k} \ketbra{j}{k}.
\end{align}
Since these superoperators are diagonalised by $\{\ketbra{j}{k}\}$, they commute with each other.
Moreover, from definitions, $\mathbb{J}_{{\rm B}, \rho}^{-1}$ and $\mathbb{J}_{{\rm L}, \rho}$ satisfy the following properties:
\begin{align}\label{eqA-4}
    \mathbb{J}_{{\rm B}, \rho}^{-1}(\rho) = 1,\quad {\rm Tr}[\rho\mathbb{J}_{{\rm B}, \rho}^{-1}(A)] = {\rm Tr}[A],\quad {\rm Tr}[\mathbb{J}_{{\rm L}, \rho}(A)] = {\rm Tr}[\rho A].
\end{align}
The following property is also important in subsequent calculations:
\begin{align}\label{eqA-4-2}
    {\rm Tr}\left[\rho \qty(\mathbb{J}_{{\rm B}, \rho}^{-1}(A))^2\right] &= {\rm Tr}\left[\frac{1}{2}\qty(\rho \mathbb{J}_{{\rm B}, \rho}^{-1}(A) + \mathbb{J}_{{\rm B}, \rho}^{-1}(A)\rho)\mathbb{J}_{{\rm B}, \rho}^{-1}(A)\right] = {\rm Tr}[A\mathbb{J}_{{\rm B}, \rho}^{-1}(A)].
\end{align}

Using the inverse of the Bures multiplication superoperator, the symmetric logarithmic derivative (SLD) is defined as $L_{\rho_\theta}=\mathbb{J}_{{\rm B}, \rho}^{-1}(\partial_\theta \rho_\theta)$, whereby the quantum Fisher information (QFI) is defined as
\begin{align}\label{eqA-5}
    \mathcal{F}_{Q}[\rho_\theta]\coloneq {\rm Tr}\left[\rho_\theta \qty(\mathbb{J}_{{\rm B}, \rho}^{-1}(\partial_\theta \rho_\theta))^2\right] = {\rm Tr}\left[\partial_\theta \rho_\theta \mathbb{J}_{{\rm B}, \rho}^{-1}(\partial_\theta \rho_\theta)\right].
\end{align}

\subsection{Analytical expressions of the QFI of the driven state}\label{sec:AppB-2}
Now, let us calculate the QFI of the driven state at time $t$, whose density matrix is expressed as $\rho_{\beta, \theta}(t) \coloneq U_{\theta}(t)\rho_{\beta, \theta}U_{\theta}^{\dagger}(t)$. 
The SLD of the driven state at time $t$, denoted by $L_{\beta, \theta}(t)\coloneq \mathbb{J}_{{\rm B}, \rho_{\beta, \theta}(t)}^{-1}(\partial_\theta \rho_{\beta, \theta}(t))$, is an operator that satisfies
\begin{align}\label{eqA-6}
    \pdv{\theta}\qty(U_{\theta}(t)\rho_{\beta, \theta}U_{\theta}^{\dagger}(t)) = \frac{1}{2}\qty(U_{\theta}(t)\rho_{\beta, \theta}U_{\theta}^{\dagger}(t)L_{\beta, \theta}(t) + L_{\beta, \theta}(t)U_{\theta}(t)\rho_{\beta, \theta}U_{\theta}^{\dagger}(t)).
\end{align}
This equation can be rewritten as
\begin{align}\label{eqA-7}
     \pdv{\rho_{\beta, \theta}}{\theta} + U_{\theta}^{\dagger}(t)\pdv{U_\theta(t)}{\theta}\rho_{\beta, \theta} + \rho_{\beta, \theta}\pdv{U_{\theta}^{\dagger}(t)}{\theta}U_{\theta}(t) = \frac{1}{2}\qty(\rho_{\beta, \theta}U_{\theta}^{\dagger}(t)L_{\beta, \theta}(t)U_{\theta}(t) + U_{\theta}^{\dagger}(t)L_{\beta, \theta}(t)U_{\theta}(t)\rho_{\beta, \theta}).
\end{align}
Therefore, using the inverse of the Bures multiplication superoperator, we obtain
\begin{align}\label{eqA-8}
    U_{\theta}^{\dagger}(t)L_{\beta, \theta}(t)U_{\theta}(t) = \mathbb{J}_{{\rm B}, \rho_{\beta, \theta}}^{-1}\qty(\pdv{\rho_{\beta, \theta}}{\theta} + U_{\theta}^{\dagger}(t)\pdv{U_\theta(t)}{\theta}\rho_{\beta, \theta} + \rho_{\beta, \theta}\pdv{U_{\theta}^{\dagger}(t)}{\theta}U_{\theta}(t)).
\end{align}
By taking the $\theta$-derivative of $U_{\theta}^{\dagger}(t)U_{\theta}(t) = \hat{I}$, where $\hat{I}$ is an identity operator, we have $\partial_\theta\qty(U_{\theta}^{\dagger}(t))U_{\theta}(t) = -U_{\theta}^{\dagger}(t)\partial_\theta U_{\theta}(t)$. 
From the $\theta$-derivative of the Schr\"{o}dinger equation $i\partial_tU_{\theta}(t) = H_{\theta}(t)U_{\theta}(t)$, we find that
\begin{align}\label{eqA-9}
    \dv{\tau}\qty(iU_{\theta}^{\dagger}(\tau)\pdv{U_{\theta}(\tau)}{\theta}) = U_{\theta}^{\dagger}(\tau)\partial_\theta H_\theta U_{\theta}(\tau).
\end{align}
Integrating the above equation from $0$ to $t$, we obtain
\begin{align}\label{eqA-10}
    iU_{\theta}^{\dagger}(t)\pdv{U_{\theta}(t)}{\theta} = \int_{0}^{t}{\rm d}\tau\ U_{\theta}^{\dagger}(\tau)\partial_\theta H_\theta U_{\theta}(\tau)\eqcolon h_{\theta}(t).
\end{align}
Recalling that $L_{\beta, \theta}^{\rm eq} \coloneq \mathbb{J}_{{\rm B}, \rho_{\beta, \theta}}^{-1}(\partial_\theta \rho_{\beta, \theta})$ is the SLD of the initial Gibbs state, $L_{\beta, \theta}(t)$ is expressed as
\begin{align}\label{eqA-11}
    L_{\beta, \theta}(t) = U_{\theta}(t)\mathbb{J}_{{\rm B}, \rho}^{-1}\qty(\partial_\theta \rho - i[h_{\theta}(t), \rho])U_{\theta}^{\dagger}(t) = U_{\theta}(t)\qty(L_{\beta, \theta}^{\rm eq} - \mathbb{J}_{{\rm B}, \rho}^{-1}\qty(i[h_{\theta}(t), \rho]))U_{\theta}^{\dagger}(t).
\end{align}
In the above equation and what follows, we use the abbreviated notation $\rho\coloneq \rho_{\beta, \theta}$ when appropriate. The QFI of the driven state at time $t$ is computed as
\begin{align}\label{eqA-12}
    \mathcal{F}_{\beta, \theta}(t) &= {\rm Tr}\left[U_{\theta}(t)\rho_{\beta, \theta}U_{\theta}^{\dagger}(t)L_{\beta, \theta}(t)^2\right]\notag\\
    &= {\rm Tr}\left[\rho\qty(\mathbb{J}_{{\rm B}, \rho}^{-1}\qty(\partial_\theta \rho - i[h_{\theta}(t), \rho]))^2\right]\notag \\
    &= {\rm Tr}\left[ \qty(\partial_\theta \rho -i[h_{\theta}(t), \rho])\mathbb{J}_{{\rm B}, \rho}^{-1}\qty(\partial_\theta \rho - i[h_{\theta}(t), \rho]) \right].
\end{align}
The quantity $\langle A, B\rangle_{{\rm B}, \rho} \coloneq {\rm Tr}[A^{\dagger}\mathbb{J}_{{\rm B}, \rho}^{-1}(B)]$ defines a metric-adjusted inner product for operators $A$ and $B$, with the induced norm given by $\|A\|_{{\rm B}, \rho} \coloneq \sqrt{{\rm Tr}[A^{\dagger}\mathbb{J}_{{\rm B}, \rho}^{-1}(A)]}$. 
Strictly speaking, the positive-definiteness condition $\|A\|_{{\rm B}, \rho} = 0 \Leftrightarrow A = 0$ fails when the density matrix $\rho$ is not full-rank, in which case $\|\cdot\|_{{\rm B}, \rho}$ defines only a seminorm.
In terms of this norm, the QFI of the initial Gibbs state $\mathcal{F}_{\beta, \theta}^{\rm eq} \coloneq \mathcal{F}_{Q}[\rho_{\beta, \theta}]$ and $\mathcal{F}_{\beta, \theta}(t)$ can be expressed as
\begin{subequations}
\begin{align}
    \mathcal{F}_{\beta, \theta}^{\rm eq} &= \|\partial_\theta \rho\|_{{\rm B}, \rho}^2,\label{eqA-13-1}\\
    \mathcal{F}_{\beta, \theta}(t) &= \|\partial_\theta \rho-i[h_{\theta}(t), \rho]\|_{{\rm B}, \rho}^2.\label{eqA-13-2}
\end{align}
\end{subequations}
Using the triangle inequality of the metric-adjusted norm, which can be written as
\begin{align}\label{eqA-14}
    \left| \|A\|_{{\rm B}, \rho} - \|B\|_{{\rm B}, \rho} \right| \leq \|A + B\|_{{\rm}, \rho} \leq \|A\|_{{\rm B}, \rho} + \|B\|_{{\rm B}, \rho},
\end{align}
Eq.~\eqref{eqA-13-2} can be bounded as
\begin{align}\label{eqA-18-3}
    \qty(\sqrt{\mathcal{F}_{\beta, \theta}^{\rm eq}} - \|i[h_{\theta}(t), \rho]\|_{{\rm B}, \rho})^2 \leq \mathcal{F}_{\beta, \theta}(t) \leq \qty(\sqrt{\mathcal{F}_{\beta, \theta}^{\rm eq}} + \|i[h_{\theta}(t), \rho]\|_{{\rm B}, \rho})^2.
\end{align}
The upper (lower) bound in Eq.~\eqref{eqA-18-3} is saturated when $-i[h_{\theta}(t), \rho] = c\partial_\theta \rho$, where $c \ge 0$ ($c \le 0$).

Let us now further evaluate the $\theta$-derivative of the initial Gibbs state $\partial_\theta \rho$.
The derivative of the exponential of a matrix is calculated by the following formula:
\begin{align}
    \pdv{\theta}e^{A(\theta)} = \int_{0}^{1}\dd s\ e^{sA(\theta)}\pdv{A(\theta)}{\theta}e^{(1-s)A(\theta)}.
\end{align}
Applying this formula to the Gibbs state, $\partial_\theta \rho$ can be expressed in terms of $\partial_\theta H_\theta$ using $\mathbb{J}_{{\rm L}, \rho}$ as
\begin{align}\label{eqA-170}
    \partial_\theta \rho = \beta\qty(-\mathbb{J}_{{\rm L},\rho}(\partial_\theta H_\theta) + \rho{\rm Tr}[\rho\partial_\theta H_\theta]) = -\beta \mathbb{J}_{{\rm L}, \rho}(\partial_\theta H_\theta - \langle \partial_\theta H_\theta \rangle_{\rho}),
\end{align}
where $\langle \partial_\theta H_\theta \rangle_{\rho} = {\rm Tr}[\rho \partial_\theta H_\theta]$.
Substituting this into Eq.~\eqref{eqA-12} and exploiting the self-adjointness and commutativity of the superoperators alongside the properties in Eq.~\eqref{eqA-4}, the QFI of the driven state is rewritten as
\begin{align}\label{eqA-18}
    \mathcal{F}_{\beta, \theta}(t) &= \|\beta\mathbb{J}_{{\rm L}, \rho}(\partial_\theta H_\theta - \langle \partial_\theta H_\theta\rangle_{\rho}) + i[h_{\theta}(t), \rho]\|^2_{{\rm B}, \rho} \notag \\
    &= \|\beta\mathbb{J}_{{\rm L}, \rho}(\partial_\theta H_\theta) + i[h_{\theta}(t), \rho]\|_{{\rm B}, \rho}^2 -2\langle \beta\mathbb{J}_{{\rm L}, \rho}(\langle \partial_\theta H_\theta\rangle_{\rho}), \beta\mathbb{J}_{{\rm L}, \rho}(\partial_\theta H_\theta) + i[h_{\theta}(t), \rho] \rangle_{{\rm B}, \rho} + \|\beta\mathbb{J}_{{\rm L}, \rho}(\langle \partial_\theta H_\theta\rangle_{\rho})\|_{{\rm B}, \rho}^2 \notag \\
    &= \|\beta\mathbb{J}_{{\rm L}, \rho}(\partial_\theta H_\theta) + i[h_{\theta}(t), \rho]\|_{{\rm B}, \rho}^2 -2\beta\langle \partial_\theta H_{\theta}\rangle_{\rho} {\rm Tr}\left[\mathbb{J}_{{\rm L},\rho}\circ \mathbb{J}_{{\rm B}, \rho}^{-1}\qty(\beta\mathbb{J}_{{\rm L}, \rho}(\partial_\theta H_\theta) + i[h_{\theta}(t), \rho])\right]\notag \\
    &\quad + \beta^2\langle \partial_\theta H_\theta \rangle_{\rho}^2{\rm Tr}\left[\mathbb{J}_{{\rm L},\rho}\circ \mathbb{J}_{{\rm B}, \rho}^{-1} \circ \mathbb{J}_{{\rm L},\rho} (I)\right] \notag \\
    &= \|\beta\mathbb{J}_{{\rm L}, \rho}(\partial_\theta H_\theta) + i[h_{\theta}(t), \rho]\|_{{\rm B}, \rho}^2 - 2\beta^2\langle\partial_\theta H_\theta \rangle_{\rho}^2 + \beta^2\langle\partial_\theta H_\theta \rangle_{\rho}^2 \notag \\
    &= \|\beta\mathbb{J}_{{\rm L}, \rho}(\partial_\theta H_\theta) + i[h_{\theta}(t), \rho]\|_{{\rm B}, \rho}^2 - \beta^2\langle\partial_\theta H_\theta \rangle_{\rho}^2,
\end{align}
where $\circ$ denotes the composition of superoperators.
As shown in Eq.~\eqref{eqA-18} , the QFI of the driven state at time $t$ depends on three quantities: the initial Gibbs state $\rho_{\beta, \theta}$, the partial derivative of the Hamiltonian $\partial_\theta H_\theta$, and $h_\theta(t)$.
Crucially, all information regarding the influence of the time-dependent control on parameter sensitivity is entirely encoded within $h_{\theta}(t)$.

For explicit calculations of the QFI, it is convenient to expand Eq.~\eqref{eqA-18} in the eigenbasis of $\rho_{\beta, \theta} = \sum_{j}p_j \ketbra{j}{j}$ using Eqs.~\eqref{eqA-3-2} and \eqref{eqA-3-3}, which yields
\begin{align}\label{eqA-19}
    \mathcal{F}_{\beta, \theta}(t)
    &= \sum_{\substack{j, k\\p_j + p_k \neq 0}}\frac{2(p_{j}-p_{k})^2}{p_{j} + p_{k}}\left|i\beta \frac{\mel{j}{\partial_\theta H_\theta}{k}}{\ln(p_{j}/p_{k})} + \mel{j}{h_{\theta}(t)}{k}\right|^2 -\beta^2\langle\partial_\theta H_\theta \rangle_{\rho}^2.
\end{align}
If $p_{j/k} = 0$ or $p_{j} = p_{k}$ (including $j = k$), the terms inside the summation are evaluated by taking the limit of $p_{j/k}\to 0$ or $p_{j}\to p_{k}$.

\section{Supplement to the proof that a single quench can surpass the limit of thermal equilibrium metrology}\label{sec:AppC}
\subsection{Invariance of the QFI under the shifting of $H_\theta(\tau)$ by a scalar function}\label{sec:AppC-1}
Consider shifting the total Hamiltonian by a scalar function of $\theta$, namely $H_{\theta}(\tau) \to H_{\theta}(\tau) + \tilde{c}_{\theta}\hat{I}$, where $\hat{I}$ denotes the identity operator.
Under this transformation, the time-evolution operator transforms as $U_{\theta}(\tau) \to \exp\qty(-i\tilde{c}_{\theta}\tau)U_{\theta}(\tau)$.
Consequently, the density matrix of the state at time $\tau$, $\rho_{\beta, \theta}(\tau)$ is invariant under this transformation, including the initial Gibbs state.
As a result, the QFI of the driven state is unaffected by adding a scalar function of $\theta$ to the total Hamiltonian.

Under the above transformation, $\partial_\theta H_\theta$ and $h_{\theta}(t)$ are transformed as $\partial_\theta H_\theta \to \partial_\theta H_\theta + c_\theta \hat{I}$ and $h_{\theta}(t) \to h_{\theta}(t) + c_{\theta}t\hat{I}$, respectively, where $c_{\theta} = \partial \tilde{c}_{\theta}/\partial \theta$.
The first line in Eq.~\eqref{eqA-18} therefore implies that $\mathcal{F}_{\beta, \theta}(t)$ is invariant under these transformations of $\partial_\theta H_\theta$ and $h_{\theta}(t)$.
Denoting the largest and smallest eigenvalues of $\partial_\theta H_\theta$ as $\lambda_{{\rm M}, \theta}$ and $\lambda_{{\rm m}, \theta}$, we choose $c_{\theta}$ as $-(\lambda_{{\rm M}, \theta} + \lambda_{{\rm m}, \theta})/2$.
Then, the largest and the smallest eigenvalues of the transformed $\partial_\theta H_\theta$ are given by $\pm \Delta\lambda_{\theta}/2$. Accordingly, the operator norms of $\partial_\theta H_\theta$ and $h_{\theta}(t)$ after the transformation satisfy the following constraints:
\begin{subequations}
\begin{align}
    \|\partial_\theta H_\theta\| &= \frac{1}{2}\Delta\lambda_{\theta}, \label{eqB-1-1-1}\\
    \|h_{\theta}(t)\| &\leq \int_{0}^{t}\dd \tau\ \|U_{\theta}^{\dagger}(\tau)\partial_\theta H_\theta U_{\theta}(\tau)\| = \int_{0}^{t}\dd \tau\ \|\partial_\theta H_\theta\| = \frac{1}{2}\Delta\lambda_{\theta}t,\label{eqB-1-1-2}
\end{align}
\end{subequations}

\subsection{Calculation of the QFI}\label{sec:AppC-2}
We now calculate the QFI when $\partial_\theta H _\theta, \rho_{\beta, \theta}$, and $h_{\theta}(t)$ are given by
\begin{subequations}
\begin{align}
    \partial_\theta H_\theta &= \frac{1}{2}\Delta\lambda_{\theta}\hat{\sigma}_{\theta}^{z} + \partial_\theta H_\theta^{\perp},\\
    \rho_{\beta,\theta}                & = \frac{1}{2}\qty(\hat{\Pi}_{\theta} + \epsilon\hat{\sigma}_{\theta}^{x}),                                                   \\
  h_{\theta}(t) & = \frac{1}{2}\Delta\lambda_{\theta}\qty(c_{x}\hat{\sigma}_{\theta}^{x} + c_{y}\hat{\sigma}_{\theta}^{y} + c_{z}\hat{\sigma}_{\theta}^{z}) + h_{\theta}(t)^{\perp},
\end{align}
\end{subequations}
where $\hat{\Pi}_{\theta}, \hat{\sigma}_{\theta}^{x}, \hat{\sigma}_{\theta}^{y}, \hat{\sigma}_{\theta}^{z}$ are the projection and Pauli operators defined on the two-level subspace of ${\rm span}\{\ket{\lambda_{{\rm M}, \theta}}, \ket{\lambda_{{\rm m}, \theta}}\}$. 
Moreover, $0 \leq \epsilon < 1$; $c_x, c_y, c_z$ are real variables and $\partial_\theta H_\theta^{\perp}$ represents the projection of $\partial_\theta H_\theta$ onto ${\rm span}\{\ket{\lambda_{{\rm M}, \theta}}, \ket{\lambda_{{\rm m}, \theta}}\}^{\perp}$.
The QFI can be evaluated by substituting the above equations in Eq.~\eqref{eqA-19}.
Let $\ket{\pm}$ be the eigenvectors of $\rho_{\beta, \theta}$, with corresponding eigenvalues $p_{\pm} = (1\pm \epsilon)/2$.
Then, Eq.~\eqref{eqA-19} can be computed as
\begin{align}\label{eqB-1-11}
    \mathcal{F}_{\beta, \theta}(t) &= \frac{4(p_{+} - p_{-})^2}{p_{+}+p_{-}}\left|\mel{+}{h_{\theta}(t)}{-}\right|^2 + 8\beta\frac{(p_{+}-p_{-})^2}{(p_{+}+p_{-})\ln\qty(p_{+}/p_{-})}{\rm Im}[\mel{+}{h_{\theta}(t)}{-}\mel{-}{\partial_\theta H_\theta}{+}] \notag \\
    &\quad +\beta^2\qty(p_{+}\left|\mel{+}{\partial_\theta H_\theta}{+}\right|^2 + p_{-}\left|\mel{-}{\partial_\theta H_\theta}{-}\right|^2 + 4\frac{(p_{+}-p_{-})^2}{(p_{+}+p_{-})\qty(\ln(p_{+}/p_{-}))^2}\left|\mel{+}{\partial_\theta H_\theta}{-}\right|^2-{\rm Tr}[\rho \partial_\theta H_\theta]^2)\notag \\
    &= \epsilon^2\left[\left(\frac{\beta}{\ln(\frac{1 + \epsilon}{1 - \epsilon})}+ c_y\right)^2 + c_z^2\right]\Delta\lambda_{\theta}^2\notag\\
    &= \qty(\frac{x-1}{x+1})^2\left[\qty(\frac{\beta}{\ln{x}} + c_y)^2 + c_{z}^2\right]\Delta\lambda_{\theta}^2,
\end{align}
where we have introduced the transformation $\epsilon = (x-1)/(x+1)$, where $0 \leq \epsilon < 1$ is mapped to $x\geq 1$. Since $\mathcal{F}_{\beta,\theta}(t)$ depends on $h_\theta(t)$ only through the commutator $[h_\theta(t), \rho_{\beta,\theta}]$, as established in Eq.~\eqref{eqA-12}, the QFI is independent of $c_x$.

\section{Supplement to the supremum of the QFI for metrology with states driven out of equilibrium}\label{sec:AppD}
\subsection{Derivations of the weak upper bound}\label{sec:AppD-1}
In this section, we provide two independent derivations for the following upper bound on the QFI of the driven state:
\begin{align}\label{eqC-0-1}
    \mathcal{F}_{\beta, \theta}(t)\leq \frac{1}{4}\qty(\beta + 2t)^2\Delta\lambda_{\theta}^2.
\end{align}
Since this inequality is generally not tight, we shall refer to it as a weak upper bound.
\subsubsection{Supplement to the derivation in the main text}
The weak upper bound is obtained by using the second inequality in Eq.~\eqref{eqA-18-3}.
The first term on the r.h.s. of Eq.~\eqref{eqA-18-3} can be expressed in the eigenbasis of the initial Gibbs state $\rho_{\beta, \theta} = \sum_{j}p_{j}\ketbra{j}{j}$ (substitute $h_{\theta}(t) = 0$ in Eq.~\eqref{eqA-19} to find the expression of $\mathcal{F}_{\beta, \theta}^{\rm eq}$) and subsequently upper-bounded as follows:
\begin{align}\label{eqC-1-1}
    \mathcal{F}_{\beta, \theta}^{\rm eq} &= 2\beta^2\sum_{\substack{j, k\\p_j + p_k\neq 0}}\frac{(p_j - p_k)^2}{(p_j + p_k)(\ln(p_j/p_k))^2}\left|\mel{j}{\partial_\theta H_\theta}{k}\right|^2 - \beta^2\langle\partial_\theta H_\theta \rangle_{\rho}^2 \notag \\
    &= 4\beta^2\sum_{\substack{j, k\\p_j + p_k\neq 0}}p_j\qty(\frac{p_j - p_k}{(p_j + p_k)\ln(p_j/p_k)})^2\left|\mel{j}{\partial_\theta H_\theta}{k}\right|^2 - \beta^2\langle\partial_\theta H_\theta \rangle_{\rho}^2 \notag \\
    &\leq \beta^2 \sum_{j, k}p_j\left|\mel{j}{\partial_\theta H_\theta}{k}\right|^2 \notag \\
    &= \beta^2{\rm Tr}[\rho (\partial_\theta H_\theta)^2]\notag \\
    &\leq \beta^2\|\partial_\theta H_\theta\|^2.
\end{align}
The second line is equal to the first line due to the invariance under the exchange of indices $j$ and $k$.
The third line is obtained by neglecting the non-positive term $-\beta^2\langle\partial_\theta H_\theta \rangle_{\rho}^2$ and applying the inequality $(x-1)/((x + 1)\ln{x})\leq 1/2$.
The constraint $p_j + p_k\neq 0$ of the sigma is omitted since terms satisfying $p_j + p_k = 0$ do not contribute to the sum.
The final inequality follows from ${\rm Tr}[\rho A^{\dagger}A]\leq \|A\|^2$ for an arbitrary matrix $A$, since $\rho$ is a positive semidefinite matrix with unit trace.
Similarly, using $(x-1)/(x+1)\leq 1$ for $x\geq 1$, the second term on the r.h.s. of Eq.~\eqref{eqA-18-3} is upper-bounded as 
\begin{align}\label{eqC-1-2}
    {\rm Tr}\left[i[h_{\theta}(t), \rho]\mathbb{J}_{{\rm B}, \rho}^{-1}(i[h_{\theta}(t), \rho])\right] &= 2\sum_{\substack{j, k\\p_j + p_k\neq 0}}\frac{(p_j - p_k)^2}{p_j + p_k}\left| \mel{j}{h_{\theta}(t)}{k} \right|^2 \notag \\
    &= 4\sum_{\substack{j, k\\p_j + p_k\neq 0}}p_j \qty(\frac{p_j - p_k}{p_j + p_k})^2\left| \mel{j}{h_{\theta}(t)}{k} \right|^2\notag \\
    &\leq 4\sum_{j, k}p_j \left| \mel{j}{h_{\theta}(t)}{k} \right|^2 \notag \\
    &= 4{\rm Tr}[\rho (h_{\theta}(t))^2]\notag \\
    &\leq 4\|h_{\theta}(t)\|^2.
\end{align}
Inserting Eqs.~\eqref{eqC-1-1} and \eqref{eqC-1-2} into Eq.~\eqref{eqA-18-3}, we obtain
\begin{align}\label{eqC-1-3}
    \mathcal{F}_{\beta, \theta}(t)\leq \qty(\beta \|\partial_\theta H_\theta\| + 2\|h_{\theta}(t)\|)^2.
\end{align}
Finally, due to the constraint on the operator norms of $\partial_\theta H_\theta$ and $h_{\theta}(t)$ in Eqs.~\eqref{eqB-1-1-1} and \eqref{eqB-1-1-2} we obtain Eq.\eqref{eqC-0-1}.
The weak upper bound in Eq.~\eqref{eqC-0-1} is not tight, since the inequalities $(x-1)/(x+1)\leq 1$ and $(x-1)/((x+1)\ln{x})\leq 1/2$ are saturated only in the limits $x\to \infty$ and $x\to 1$ respectively, which are mutually exclusive.

\subsubsection{Alternative derivation by the upper bound of the CFI of parametrised projective measurement}
A POVM performed on the driven state $U_{\theta}(t)\rho_{\beta, \theta}U_{\theta}^{\dagger}(t)$ can be equivalently viewed as a parametrised POVM acting on the initial Gibbs state, as both representations yield identical probability distributions.
This equivalence enables an alternative derivation of the weak upper bound in Eq.~\eqref{eqC-0-1}.

Specifically, the probability distribution resulting from a measurement described by POVM $\{M_x\}$ on the driven state is given by
\begin{align}\label{eqC-2-0-1}
    p(x|\theta) = {\rm Tr}[M_{x}U_{\theta}(t)\rho_{\beta, \theta}U_{\theta}^{\dagger}(t)].
\end{align}
By defining a $\theta$-dependent POVM $\{\tilde{M}_{x, \theta}\}$ as $\tilde{M}_{x, \theta}\coloneq U_{\theta}^{\dagger}(t)M_{x}U_{\theta}(t)$, the probability distribution can be rewritten as
\begin{align}
    p(x|\theta) = {\rm Tr}[\tilde{M}_{x, \theta}\rho_{\beta, \theta}].
\end{align}
This equivalence demonstrates that a fixed measurement on the driven state is statistically indistinguishable from a parametrised measurement on the initial Gibbs state.
Since the QFI of the driven state is defined as the supremum of the CFI $\mathcal{F}_{C}[p(x|\theta)]$ over all possible POVMs, we can evaluate it by maximising the CFI within this dual representation.
To this end, we invoke a known upper bound for the CFI for parametrised projective measurements \cite{PhysRevA.95.012111}.\\

\begin{thm}[Upper bound of the CFI for parametrised projective measurements \cite{PhysRevA.95.012111}]\label{Theorem-S14}
    Consider measuring a parametrised state $\rho_\theta$ by a projective measurement $\{\Pi_{x, \theta}\}$ that depends on the unknown parameter $\theta$.
The CFI computed from the probability distribution obtained from this measurement is expressed as
\begin{align}\label{eqC-2-1}
  \mathcal{F}_{C, \Pi_\theta}[\rho_\theta] & \coloneq \sum_{x}p(x | \theta)\qty(\pdv{\ln{p(x|\theta)}}{\theta})^2,    \quad \quad p(x | \theta) \coloneq {\rm Tr}[\Pi_{x, \theta}\rho_\theta] = \mel{x;\theta}{\rho_\theta}{x;\theta}, 
\end{align}
where $\Pi_{x, \theta} = \ketbra{x;\theta}{x;\theta}$. 
The CFI is upper-bounded as
\begin{align}\label{eqC-2-2}
  \mathcal{F}_{C, \Pi_\theta}[\rho_\theta] & \leq \qty(\sqrt{\mathcal{F}_{Q}[\rho_\theta]} + \sqrt{\mathcal{K}_{\Pi_\theta}[\rho_\theta]})^2,\quad \quad
  \mathcal{K}_{\Pi_\theta}[\rho_\theta]    \coloneq 4\sum_{x} \qty(\partial_\theta \hspace{-0.7mm}\bra{x;\theta})\rho_\theta \qty(\partial_\theta \hspace{-0.7mm}\ket{x;\theta}),
\end{align}
where $\mathcal{F}_{Q}[\rho_\theta]$ is the QFI of $\rho_\theta$.
\end{thm}

\noindent \textbf{Proof of Theorem \ref{Theorem-S14}}:
The CFI defined in Eq.~\eqref{eqC-2-1} can be rewritten as
\begin{align}\label{eqC-2-3}
  F_{C, \Pi_\theta}[\rho_\theta] & = \sum_{x}\frac{1}{p(x|\theta)}\qty({\rm Tr}[\Pi_{x, \theta}\partial_\theta \rho_\theta]^2 + 2{\rm Tr}[\qty(\partial_\theta \Pi_{x, \theta})\rho_\theta]{\rm Tr}[\Pi_{x, \theta}\partial_\theta \rho_\theta] + {\rm Tr}[\qty(\partial_\theta \Pi_{x, \theta})\rho_\theta]^2).
\end{align}
Let us derive the upper bound of each term in the above equation individually.
The first term can be upper-bounded in the same manner as the derivation of the Braunstein–Caves inequality \cite{PhysRevLett.72.3439}.
Specifically, the first term can be rewritten using the SLD $L_\theta \coloneq \mathbb{J}_{{\rm B}, \rho_\theta}^{-1}\qty(\partial_\theta \rho_\theta)$ as
\begin{align}\label{eqC-2-4}
  \sum_{x}\frac{{\rm Tr}[\Pi_{x, \theta}\partial_\theta \rho_\theta]^2}{p(x|\theta)} & = \sum_{x}\frac{{\rm Re}\left[{\rm Tr}[\Pi_{x, \theta}L_\theta \rho_\theta]\right]^2}{{\rm Tr}[\Pi_{x, \theta}\rho_\theta]}.
\end{align}
Since $(A_{x}^{\dagger} - tB_{x}^{\dagger})\qty(A_{x} - tB_{x})$ is positive semidefinite for any $t\in \mathbb{R}$, the following Cauchy-Schwarz inequality holds:
\begin{align}\label{eqC-2-5}
  {\rm Re}\left[{\rm Tr}[A_x^\dagger B_x]\right] \leq \sqrt{{\rm Tr}[A_x^\dagger A_x] {\rm Tr}[B_x^\dagger B_x]}.
\end{align}
By substituting $A_x = \sqrt{\Pi_{x, \theta}}\sqrt{\rho_\theta}/\sqrt{{\rm Tr}[\Pi_{x, \theta}\rho_\theta]}$ and $B_x = \sqrt{\Pi_{x, \theta}}L_\theta\sqrt{\rho_\theta}$ into the Cauchy-Schwarz inequality, we obtain
\begin{align}\label{eqC-2-6}
  \sum_{x}\frac{{\rm Tr}[\Pi_{x, \theta}\partial_\theta \rho_\theta]^2}{p(x|\theta)}
   & \leq \sum_{x}{\rm Tr}\left[L_\theta\Pi_{x, \theta}L_\theta\rho_\theta\right] = {\rm Tr}[\rho_\theta L_\theta^2] = \mathcal{F}_{Q}[\rho_\theta].
\end{align}
Next, let us bound the third term in Eq.~\eqref{eqC-2-3}.
The condition $\bra{\psi_t} \rho_\theta \ket{\psi_t} \geq 0$ holds for all $t \in \mathbb{R}$ with $\ket{\psi_t} \coloneq \partial_\theta\hspace{-0.7mm}\ket{x;\theta} - t\ket{x;\theta}$, as a consequence of the positive semidefiniteness of $\rho_\theta$.
Therefore, the following inequality holds:
\begin{align}\label{eqC-2-7}
  \frac{{\rm Re}[\bra{x;\theta}{\rho_\theta}(\partial_\theta\hspace{-0.7mm}\ket{x;\theta})]^2}{\mel{x;\theta}{\rho_\theta}{x;\theta}} \leq \qty(\partial_\theta \hspace{-0.7mm}\bra{x;\theta})\rho_\theta \qty(\partial_\theta\hspace{-0.7mm}\ket{x;\theta}).
\end{align}
With the above inequality, the third term in Eq.~\eqref{eqC-2-3} is evaluated as
\begin{align}\label{eqC-2-8}
  \sum_{x}\frac{{\rm Tr}[\partial_\theta \Pi_{x, \theta}\rho_\theta]^2}{p(x|\theta)} & = 4\sum_{x}\frac{{\rm Re}[\bra{x;\theta}\rho_\theta (\partial_\theta\hspace{-0.7mm} \ket{x;\theta})]^2}{\mel{x;\theta}{\rho_\theta}{x;\theta}} \leq 4\sum_{x}(\partial_\theta \hspace{-0.7mm}\bra{x;\theta})\rho_\theta(\partial_\theta \hspace{-0.7mm}\ket{x;\theta} = \mathcal{K}_{\Pi_\theta}[\rho_\theta].
\end{align}
Lastly, the second term in Eq.~\eqref{eqC-2-3} can be evaluated using Cauchy-Schwarz inequality as
\begin{align}\label{eqC-2-9}
  2\sum_{x}\frac{{\rm Tr}[\qty(\partial_\theta \Pi_{x, \theta})\rho_\theta]{\rm Tr}[\Pi_{x, \theta}\partial_\theta \rho_\theta]}{p(x|\theta)} & \leq 2\sqrt{\sum_{x}\frac{{\rm Tr}[\Pi_{x, \theta}\partial_\theta\rho_\theta]^2}{p(x|\theta)}}\sqrt{\sum_{x}\frac{{\rm Tr}[\qty(\partial_\theta \Pi_{x, \theta})\rho_\theta]^2}{p(x|\theta)}} \leq 2\sqrt{\mathcal{F}_{Q}[\rho_\theta]}\cdot \sqrt{\mathcal{K}_{\Pi_\theta}[\rho_\theta]}.
\end{align}
By combining Eqs.~\eqref{eqC-2-6}, \eqref{eqC-2-8}, and \eqref{eqC-2-9}, we obtain Eq.~\eqref{eqC-2-2}.\qed\\

Note that the bound in Eq.~\eqref{eqC-2-2} is generally loose.
If $\rho_\theta$ is positive definite, saturating the inequality in Eq.~\eqref{eqC-2-7} requires the existence of a real scalar $t$ such that $\forall x\ \partial_\theta \hspace{-0.7mm}\ket{x;\theta} = t\ket{x;\theta}$.
However, since $\ket{x;\theta}$ is normalised, ${\rm Re}[(\partial_\theta \hspace{-0.7mm}\bra{x;\theta})\ket{x;\theta}] = 0$.
Therefore, we must have $t = 0$ and thus $\forall x\ \partial_\theta\hspace{-0.7mm}\ket{x;\theta} = 0$, which reduces to a parameter independent projective measurement.

Now, let us apply the theorem to find the upper bound of the QFI of the driven state.
Given that the CFI is maximised by a projective measurement in the eigenbasis of the symmetric logarithmic derivative (SLD) for the single parameter case \cite{PhysRevLett.72.3439}, the QFI can be equivalently expressed as the maximum of the CFI over all projective measurements, rather than over the set of all POVMs:
\begin{align}\label{eqC-2-10}
\mathcal{F}_{Q}[\rho_\theta] = \max_{\Pi} \mathcal{F}_{C, \Pi}[\rho_\theta],
\end{align}
where $\mathcal{F}_{C, \Pi}[\rho_\theta]$ denotes the CFI associated with the probability distribution generated by the projective measurement $\Pi = \{\Pi_x\}$ on the state $\rho_\theta$.
Thus, we can evaluate the upper bound of the QFI of the driven state as
\begin{align}\label{eqC-2-11}
  \mathcal{F}_{\beta, \theta}(t) & = \underset{\Pi}{\rm max} \mathcal{F}_{C, \Pi}[U_\theta(t)\rho_{\beta, \theta}U_\theta^{\dagger}(t)] = \max_{\Pi} \mathcal{F}_{C, U_\theta^{\dagger}(t)\Pi U_\theta(t)}[\rho_{\beta, \theta}] \leq \qty(\sqrt{\mathcal{F}_{Q}[\rho_{\beta, \theta}]} + \sqrt{\max_{\Pi}\mathcal{K}_{U_{\theta}^{\dagger}(t)\Pi U_{\theta}(t)}[\rho_{\beta, \theta}]})^2.
\end{align}
Since we know that $\mathcal{F}_{Q}[\rho_{\beta, \theta}]$ is upper-bounded by $\beta^2 \Delta \lambda_{\theta}^2/4$ \cite{PhysRevLett.134.010801}, we focus on evaluating $\max_{\Pi} \mathcal{K}_{U_\theta^{\dagger}(t)\Pi U_\theta(t)}[\rho_{\beta, \theta}]$.
Denoting $\Pi_{x}$ as $\ketbra{x}{x}$, $U_\theta^{\dagger}(t)\Pi_{x}U_\theta(t)$ can be written as $\ketbra{x;\theta}{x;\theta}$ with $\ket{x;\theta} \coloneq U_\theta^{\dagger}(t)\ket{x}$.
Therefore, we have
\begin{align}\label{eq3-0-6}
  \mathcal{K}_{U_\theta^{\dagger}(t)\Pi U_\theta(t)}[\rho_{\beta, \theta}] & = 4\sum_{x}\mel{x}{\qty(\partial_\theta U_\theta(t))\rho_{\beta, \theta}\qty(\partial_\theta U_{\theta}^{\dagger}(t))}{x}\notag\\
  &= 4{\rm Tr}\left[ \qty(\partial_\theta U_\theta(t))\rho_{\beta, \theta}\qty(\partial_\theta U_{\theta}^{\dagger}(t)) \right] \notag \\
  &=4{\rm Tr}\left[\rho_{\beta, \theta}\qty(\partial_\theta U_{\theta}^{\dagger}(t)U_{\theta}(t)U_{\theta}^{\dagger}(t)\partial_\theta U_\theta(t))\right]\notag \\
  &= 4{\rm Tr}\left[ \rho_{\beta, \theta}\qty(h_{\theta}(t))^2 \right] \notag \\
  & \leq 4 \left\| h_{\theta}(t)\right\|^2 \notag\\
  &\leq 
  t^2\qty(\Delta \lambda\qty(\partial_\theta H_\theta))^2,
\end{align}
where we applied the upper bound for $\|h_{\theta}(t)\|$ as established in Eq.~\eqref{eq2-3-6-2} of the main text.
This completes the alternative derivation of the weak upper bound expressed in Eq.~\eqref{eqC-0-1}.

\subsection{Supplement to the proof of the supremum of the QFI}\label{sec:AppD-2}
\subsubsection{Properties of $g(a, b)$ in Eq.~\eqref{eq2-2-6}}
The strict monotonicity and concavity of $g(a, b)$ defined in the following are used in the main text:
\begin{align}\label{eqB-1}
    g(a, b) \coloneq \underset{x\geq 1}{\rm sup}\qty(\frac{x-1}{x+1})^2\qty(\frac{\sqrt{a}}{\ln{x}} + \sqrt{b})^2\quad (a, b\geq 0).
\end{align}
At $x = 1$, the expression within the supremum is implicitly evaluated via its limit $x \to 1^+$.
Here, strict monotonicity means that for $0\leq a_1 \leq a_2$ and $0\leq b_1 \leq b_2$, $g(a_1, b_1)\leq g(a_2, b_2)$, with equality holding if and only if $(a_1, b_1) = (a_2, b_2)$.

We begin by establishing the strict monotonicity of the function $g(a, b)$ defined in Eq.~\eqref{eqB-1}.
Let $x_{\rm M}$ denote the value of $x$ that maximises the objective function within the supremum of Eq.~\eqref{eqB-1}.
We first show that for $a, b> 0$, $x_{\rm M}$ satisfies $1 < x_{\rm M} < \infty$.
Due to the homogeneity of $g(a, b)$, i.e., $g(\lambda a, \lambda b) = \lambda g(a, b)$, $x_{\rm M}$ coincides with the value of $x$ that maximises $\phi(z) \coloneq g(1, z)$, where $z = b/a$.
Under the change of the variable $x = e^{\omega}$, $\phi(z)$ can be expressed as
\begin{align}\label{eqB-4}
    \phi(z) = \underset{x\geq 1}{\rm max}\qty(\frac{x-1}{x+1})^2\qty(\frac{1}{\ln{x}} + \sqrt{z})^2 = \underset{\omega \geq 0}{\rm max}\tanh^2\qty(\frac{\omega}{2})\qty(\frac{1}{\omega} + \sqrt{z})^2.
\end{align}
Notice that ${\rm sup}$ is replaced by ${\rm max}$ because there exists a maximum for the objective function if $a > 0$.
Let $\omega_{\rm M} = \ln x_{\rm M}$ be the maximisation argument.
The relation between $z$ and $\omega_{\rm M}$ is given by
\begin{align}\label{eqB-5}
    \left.\dv{\omega}\tanh^2\qty(\frac{\omega}{2})\qty(\frac{1}{\omega} + \sqrt{z})^2\right|_{\omega = \omega_{\rm M}} = 0,
\end{align}
which yields
\begin{align}\label{eqB-6}
    z = \qty(\frac{\sinh(\omega_{\rm M})-\omega_{\rm M}}{\omega_{\rm M}^2})^2.
\end{align}
Since we have
\begin{align}\label{eqB-7}
    \dv{z}{\omega_{\rm M}} = 8\omega_{\rm M}^{-5}\cosh^2\qty(\frac{\omega_{\rm M}}{2})\qty(\sinh{\omega_{\rm M}} - \omega_{\rm M})\qty(\frac{\omega_{\rm M}}{2} - \tanh\qty(\frac{\omega_{\rm M}}{2})) > 0\quad (\omega_{\rm M}>0),
\end{align}
$\omega_{\rm M}$ increases monotonically from $0$ to $+\infty$ as $z$ varies from $0$ to $+\infty$.
Therefore, $x_{\rm M}$ increases monotonically from $1$ to $+\infty$ over the same range of $z$.
Consequently, if $a, b>0$, we have $z = b/a > 0$ and thus $1 < x_{\rm M} < \infty$. Let $a_1 \leq a_2$, $b_1 \leq b_2$, and $x_{1{\rm M}}$ denote the value of $x$ that maximises the objective function within the supremum for $g(a_1, b_1)$.
Then, we obtain
\begin{align}
    g(a_1, b_1) &= \qty(\frac{x_{1{\rm M}}-1}{x_{1{\rm M}}+1})^2\qty(\frac{\sqrt{a_1}}{\ln{x_{1{\rm M}}}} + \sqrt{b_1})^2 \notag \\
    &\leq \qty(\frac{x_{1{\rm M}}-1}{x_{1{\rm M}}+1})^2\qty(\frac{\sqrt{a_2}}{\ln{x_{1{\rm M}}}} + \sqrt{b_2})^2 \notag \\
    &\leq \max_{x\geq 1}\qty(\frac{x-1}{x+1})^2\qty(\frac{\sqrt{a_2}}{\ln{x}} + \sqrt{b_2})^2\notag \\
    &= g(a_2, b_2).
\end{align}
Recalling that $1 < x_{1{\rm M}} < \infty$, the first inequality holds strictly unless $(a_1, b_1) = (a_2, b_2)$.
Finally, we examine the boundary cases.
For $b=0$, we find $g(a, 0) = a/4$, noting that the inequality $(x-1)/((x+1)\ln{x})\leq 1/2$ holds for all $x \geq 1$ with equality holding at $x = 1$.
For $a=0$, we readily obtain $g(0, b)= b$.
Both boundary functions are strictly monotonically increasing with respect to their respective arguments.
Combining the strict monotonicity of $g(a, b)$ for $a, b>0$, $g(a, 0)$, and $g(0, b)$, with the continuity of $g(a, b)$ on $a, b\geq 0$, we conclude that $g(a, b)$ is strictly monotonically increasing for all $a, b\geq 0$.\\

Next, to establish the concavity of $g(a, b)$, we first prove the following lemma.

\begin{lemma}\label{Lemma-S15}
Let $g(a, b)$ be a continuous, positively homogeneous function of degree 1 on a domain $a, b\geq 0$ such that $g(\lambda a, \lambda b) = \lambda g(a, b)$ for all $\lambda \geq 0$.
The concavity of $g(a, b)$ in $a, b \geq 0$ is equivalent to the concavity of $\phi(z) \coloneq g(1, z)$ on $z\geq 0$.
This equivalence is expressed as follows:
\begin{align}\label{eqB-2}
    & \forall \mu \in[0, 1]\quad \forall a_1, b_1, a_2, b_2\geq 0\quad \mu g(a_1, b_1) + (1-\mu)g(a_2, b_2) \leq g(\mu a_1 + (1-\mu)a_2, \mu b_1 + (1-\mu)b_2)\notag \\
    \Leftrightarrow\quad  &\forall \mu \in[0, 1]\quad \forall z_1, z_2 \geq 0\quad \mu\phi(z_1) + (1-\mu)\phi(z_2) \leq \phi(\mu z_1 + (1-\mu)z_2).
\end{align}
\end{lemma}

\noindent \textbf{Proof of Lemma \ref{Lemma-S15}}:
\begin{enumerate}[(i)]
    \item Concavity of $g(a, b)$ $\Rightarrow$ concavity of $\phi(z)$.\\
    This follows directly by setting $a_1 = a_2 = 1$ in Eq.~\eqref{eqB-2}.
    \item Concavity of $\phi(z)$ $\Rightarrow$ concavity of $g(a, b)$.\\
    Suppose $a_1, a_2>0$.
    By substituting $z_1 = b_1/a_1,\ z_2 = b_2/a_2$, and $\mu = \mu^{\prime}a_1/(\mu^{\prime}a_1 + (1-\mu^{\prime})a_2)$ into Eq.~\eqref{eqB-2} and using homogeneity of $g(a, b)$, we find
    \begin{align}\label{eqB-3}
        \mu^{\prime}g(a_1, b_1) + (1-\mu^{\prime})g(a_2, b_2)\leq g(\mu^{\prime}a_1 + (1-\mu^{\prime})a_2, \mu^{\prime}b_1 + (1-\mu^{\prime})b_2).
    \end{align}
    Since $g(a, b)$ is continuous at $a = 0$, Eq.~\eqref{eqB-3} also holds for $a_1 = 0$ or $a_2 = 0$. \qed
\end{enumerate}

Using the above lemma, it suffices to show the concavity of $\phi(z)$, which can be established by verifying that its second derivative is non-positive.
First, using Eq.~\eqref{eqB-6}, $\phi(z)$ can be expressed in terms of $\omega_{\rm M}$ as
\begin{align}\label{eqB-8}
    \phi(z) = \tanh^2\qty(\frac{\omega_{\rm M}}{2})\qty(\frac{1}{\omega_{\rm M}} + \sqrt{z})^2 = 4\qty(\frac{\sinh(\omega_{\rm M}/2)}{\omega_{\rm M}})^4.
\end{align}
Therefore, the first derivative of $\phi(z)$ is given by
\begin{align}\label{eqB-13}
    \phi^{\prime}(z) = \frac{2\sinh^2(\omega_{\rm M}/2)\tanh(\omega_{\rm M}/2)}{\sinh{\omega_{\rm M}}-\omega_{\rm M}},\quad \lim_{z\to 0}\phi^{\prime}(z) = \frac{3}{2}.
\end{align}
Therefore, $\phi^{\prime}(z) > 0$ for $z\geq 0$.
The second derivative of $\phi(z)$ is given by
\begin{align}\label{eqB-9}
    \phi^{\prime \prime}(z) = \frac{\tanh^2(\omega_{\rm M}/2)\qty(3\sinh{\omega_{\rm M}} - \omega_{\rm M}\qty(2 + \cosh{\omega_{\rm M}}))}{\qty(\sinh{\omega_{\rm M}}-\omega_{\rm M})^2}\dv{\omega_{\rm M}}{z}.
\end{align}
Given that $\dd \omega_{\rm M}/\dd z$ is positive (Eq.~\eqref{eqB-7}), we evaluate the sign of the following function:
\begin{align}\label{eqB-10}
    h(\omega) \coloneq 3\sinh{\omega} - \omega\qty(2 + \cosh{\omega}).
\end{align}
The first and the second derivatives are computed as
\begin{subequations}
\begin{align}\label{eqB-11}
    h^{\prime}(\omega) &= 2(\cosh{\omega} - 1) - \omega\sinh{\omega},\\
    h^{\prime\prime}(\omega) &= \cosh{\omega}\qty(\tanh{\omega}-\omega) .
\end{align}
\end{subequations}
For $\omega>0$, we observe that $h^{\prime \prime}(\omega) < 0$.
Since $h^{\prime}(0) = 0$, it follows that $h^{\prime}(\omega) < 0$ for $\omega > 0$.
Given that $h(0) = 0$, we conclude that $h(\omega) < 0$ for $\omega > 0$.
Finally, the value of $\phi^{\prime\prime}(0)$ can be evaluated as
\begin{align}\label{eqB-12}
    \lim_{z\to 0}\phi^{\prime\prime}(z) = \lim_{\omega_{\rm M}\to 0}\frac{\omega_{\rm M}^5 \tanh^2(\omega_{\rm M}/2)\qty(3\sinh\omega_{\rm M} - \omega_{\rm M}(2 + \cosh\omega_{\rm M}))}{8\cosh^2(\omega_{\rm M}/2)\qty(\sinh\omega_{\rm M} - \omega_{\rm M})^3\qty(\omega_{\rm M}/2 - \tanh(\omega_{\rm M}/2))} = -\frac{27}{10}
\end{align}
Consequently, $\phi^{\prime\prime}(z) < 0$ for $z\geq 0$, and thus the concavity of $g(a, b)$ is proven for $a, b\geq 0$.

\subsubsection{Supplement to the derivation of the upper bound in Eq.~\eqref{eq2-3-7}}
We here provide a detailed derivation of the upper bound of the QFI for metrology with states driven out of equilibrium in Eq.~\eqref{eq2-3-7}.
From Eq.~\eqref{eqA-19}, the QFI of the driven state is upper-bounded by
\begin{align}\label{eqD-2-20}
    \mathcal{F}_{\beta, \theta}(t) &\leq 2\sum_{\substack{j, k\\p_j + p_k \neq 0}}\frac{2(p_{j}-p_{k})^2}{p_{j} + p_{k}}\left(\beta \frac{\left|\mel{j}{\partial_\theta H_\theta}{k}\right|}{\left|\ln(p_{j}/p_{k})\right|}+ \left|\mel{j}{h_{\theta}(t)}{k}\right|\right)^2\notag \\
    &= 4\sum_{\substack{j, k\\p_j + p_k \neq 0}}p_{j}\qty(\frac{p_{j}-p_{k}}{p_{j} + p_{k}})^2\left(\beta \frac{\left|\mel{j}{\partial_\theta H_\theta}{k}\right|}{\left|\ln(p_{j}/p_{k})\right|}+ \left|\mel{j}{h_{\theta}(t)}{k}\right|\right)^2\notag\\
    &= 4\sum_{\substack{j, k\\p_j + p_k \neq 0}}p_{j}\qty(\frac{x_{jk}-1}{x_{jk} + 1})^2\qty(\beta \frac{\left|\hspace{-0.5mm}\mel{j}{\partial_\theta H_\theta}{k}\right|}{\ln{x_{jk}}} + \left|\hspace{-0.8mm}\mel{j}{h_{\theta}(t)}{k}\right|)^2.
\end{align}
The first line is obtained by applying the triangular inequality to the first term and dropping the non-positive second term in Eq.~\eqref{eqA-19}. The second line follows from the invariance of the summand under the exchange of indices $j$ and $k$.
The third line follows by rewriting the second line with $x_{jk} = {\rm max}(p_j, p_k)/{\rm min}(p_j, p_k)$. Replacing the function of $x_{jk}$ with its supremum, Eq.~\eqref{eqD-2-20} is further upper-bounded by
\begin{align}\label{eqD-2-21}
    \mathcal{F}_{\beta, \theta}(t) &\leq 4\sum_{j, k}p_{j}\ \underset{x\geq 1}{\rm sup}\qty(\frac{x-1}{x+1})^2\qty(\beta \frac{\left|\hspace{-0.5mm}\mel{j}{\partial_\theta H_\theta}{k}\right|}{\ln{x}} + \left|\hspace{-0.8mm}\mel{j}{h_{\theta}(t)}{k}\right|)^2 \notag \\
    &= 4\sum_{j, k}g\qty(\beta^2 p_j \left|\hspace{-0.5mm}\mel{j}{\partial_\theta H_\theta}{k}\right|^2, p_j\left|\hspace{-0.8mm}\mel{j}{h_{\theta}(t)}{k}\right|^2).
\end{align}
The constraint $p_j + p_k \neq 0$ in the summation is omitted since terms satisfying $p_j + p_k = 0$ do not contribute to the sum.
Owing to the homogeneity of $g(a, b)$, namely $g(\lambda a, \lambda b) = \lambda g(a, b)$, and its concavity, the following inequality holds for arbitrary $a_{1}, b_{1}, a_{2}, b_{2}\geq 0$ (substitute $\mu = 1/2$ into Jensen's inequality in Eq.~\eqref{eqB-2}):
\begin{align}\label{eqD-2-22}
    g(a_{1}, b_{1}) + g(a_{2}, b_{2}) \leq g(a_{1} + a_{2}, b_{1} + b_{2}),
\end{align}
where equality holds if $(a_1, b_1) \propto (a_2, b_2)$.
Applying this inequality, Eq.~\eqref{eqD-2-21} is upper-bounded by 
\begin{align}
    \mathcal{F}_{\beta, \theta}(t) &\leq 4 g\qty(\beta^2 \sum_{j, k}p_{j}\left|\hspace{-0.5mm}\mel{j}{\partial_\theta H_\theta}{k}\right|^2, \sum_{j, k}p_j\left|\hspace{-0.8mm}\mel{j}{h_{\theta}(t)}{k}\right|^2) \notag \\
    &= 4g\qty(\beta^2 {\rm Tr}[\rho(\partial_\theta H_\theta)^2], {\rm Tr}[\rho(h_{\theta}(t))^2]).
\end{align}
Using ${\rm Tr}[\rho A^{\dagger}A]\leq \|A\|^2$, the monotonicity of $g(a, b)$, and Eqs.~\eqref{eqB-1-1-1} and \eqref{eqB-1-1-2}, we obtain the following upper bound:
\begin{align}
    \mathcal{F}_{\beta, \theta}(t) \leq g(\beta^2, t^2)\Delta\lambda_{\theta}^2 = \underset{x\geq 1}{\rm max}\qty(\frac{x-1}{x+1})^2\qty(\frac{\beta}{\ln{x}} + t)^2\Delta \lambda_{\theta}^2.
\end{align}
While $g(a, b)$ is originally defined using a supremum, the rightmost side of the above equation uses a maximum, since the condition $\beta>0$ ensures the existence of the maximum of the objective function.

\section{Supplement to Sec.~\ref{sec4}}\label{sec:AppE}

\subsection{Behaviour of the supremum of the QFI in the short-time regime}\label{sec:AppE-1}
In this section, we supplement Sec.~\ref{sec4-2} of the main text by deriving the asymptotic behaviour of the supremum of $\mathcal{F}_{\beta, \theta}(t)$, in the short-time regime where $t \ll \beta$.
The supremum can be expressed with $g(a, b)$ defined in Eq.~\eqref{eqB-1} and further with $\phi(z) = g(1, z)$ as
\begin{align}\label{eqD-2-1}
    \underset{H^{\rm C}(\tau)}{\rm sup}\mathcal{F}_{\beta, \theta}(t) &= g(\beta^2, t^2)\Delta \lambda_{\theta}^2 = \beta^2 \phi(\qty(t/\beta)^2)\Delta \lambda_{\theta}^2.
\end{align}
By considering the Taylor expansion of $\phi(z)$ around $z=0$, we obtain the following expansion:
\begin{align}\label{eqD-2-2}
     \underset{H^{\rm C}(\tau)}{\rm sup}\mathcal{F}_{\beta, \theta}(t) & = \frac{1}{4}\beta^2\qty(1+ 6\qty(\frac{t}{\beta})^2 - \frac{27}{5}\qty(\frac{t}{\beta})^4 + \mathcal{O}\qty(\frac{t}{\beta})^6)\Delta \lambda_{\theta}^2,
\end{align}
where $\phi(0) = 1/4$, Eq.~\eqref{eqB-13}, and Eq.~\eqref{eqB-12} are used.
Since the supremum of the QFI in thermal equilibrium metrology is given by $\beta^2 \Delta\lambda_{\theta}^2/4$, the enhancement of the QFI exhibits the $t^2$-scaling in the short-time regime.\\

Next, let us evaluate an upper bound of the QFI under the realistic constraint that the operator norm of $\Delta H^{\rm C}(t)\coloneq H^{\rm C}(\tau) - H^{\rm C}(0)$ is upper-bounded as $\|\Delta H^{\rm C}(\tau)\| \leq \xi$ for $0 \leq \tau \leq t$.
By introducing a unitary operator $U_{\theta, 0}(\tau) = e^{-iH_{\theta}(0)\tau}$ where $H_{\theta}(0) = H_{\theta}^{\rm P} + H^{\rm C}(0)$ is the total Hamiltonian at initial time, the QFI of the driven state in Eq.~\eqref{eqA-19} can be rewritten as
\begin{align}
  \mathcal{F}_{\beta, \theta}(t) & = \sum_{\substack{j, k\\p_j + p_k\neq 0}}\frac{2(p_{j}-p_{k})^2}{p_{j} + p_{k}}\left| i\beta e^{i(E_j - E_k)t}\frac{\mel{j}{\partial_\theta H_\theta}{k}}{\ln\qty(p_j/p_k)} + \mel{j}{\tilde{h}_{\theta}(t)}{k}\right|^2 -\beta^2\langle\partial_\theta H_\theta \rangle_{\rho}^2, \label{eqD-2-3-1}    \\
  \tilde{h}_{\theta}(t)                  & \coloneq \int_{0}^{t}\dd \tau\ \qty(U_{\theta}^{\dagger}(\tau)\partial_\theta H_\theta U_{\theta}(\tau) - U_{\theta, 0}^{\dagger}(\tau)\partial_\theta H_\theta U_{\theta, 0}(\tau)). \label{eqD-2-3-2}
\end{align}
Let us evaluate the operator norm of $\tilde{h}_{\theta}(t)$.
Using the interaction picture of the time-evolution operator defined as
\begin{subequations}
\begin{align}\label{eqD-2-4}
  U_{\theta, {\rm I}}(\tau)         & \coloneq U_{\theta, 0}^{\dagger}(\tau)U_{\theta}(\tau),            \\
  i\pdv{t}U_{\theta, {\rm I}}(\tau) & = \Delta H_{\rm I}^{\rm C}(\tau)U_{\theta, {\rm I}}(\tau),                \\
  \Delta H_{\rm I}^{\rm C}(\tau)           & \coloneq U_{\theta, 0}^{\dagger}(\tau)\Delta H^{\rm C}(\tau)U_{\theta, 0}(\tau),
\end{align}
\end{subequations}
the integrand of $\tilde{h}_{\theta}(t)$ can be expressed as
\begin{align}\label{eqD-2-5}
  U_{\theta}^{\dagger}(\tau)\partial_\theta H_\theta U_{\theta}(\tau) - U_{\theta, 0}^{\dagger}(\tau)\partial_\theta H_\theta U_{\theta, 0}(\tau) & = \int_{0}^{\tau}{\rm d}s\ \dv{s}\qty(U_{\theta, {\rm I}}^{\dagger}(s)U_{\theta, 0}^{\dagger}(\tau)\partial_\theta H_\theta U_{\theta, 0}(\tau)U_{\theta, {\rm I}}(s)) \notag            \\
  & = i\int_{0}^{\tau}{\rm d}s\ U_{\theta, {\rm I}}^{\dagger}(s)\qty[\Delta H_{\rm I}^{\rm C}(s), U_{\theta, 0}^{\dagger}(\tau)\partial_\theta H_\theta U_{\theta, 0}(\tau)]U_{\theta, {\rm I}}(s).
\end{align}
Therefore, we have
\begin{align}\label{eqD-2-6}
  \|\tilde{h}_{\theta}(t)\| \leq \int_{0}^{t}{\rm d}\tau \int_{0}^{\tau}{\rm d}s\ 2\|\Delta H_{\rm I}^{\rm C}(s)\| \|\partial_\theta H_\theta\| \leq \xi t^2 \|\partial_\theta H_\theta\|.
\end{align}
The QFI in Eq.~\eqref{eqD-2-3-1} can be upper-bounded in a similar manner to the derivation of the supremum as follows:
\begin{align}\label{eqD-2-7}
  \mathcal{F}_{\beta, \theta}(t) &= 4\sum_{\substack{j, k\\p_j + p_k\neq 0}}p_{j}\qty(\frac{p_{j}-p_{k}}{p_{j} + p_{k}})^2 \left| i\beta e^{i(E_j - E_k)t}\frac{\mel{j}{\partial_\theta H_\theta}{k}}{\ln\qty(p_j/p_k)} + \mel{j}{\tilde{h}_{\theta}(t)}{k}\right|^2 -\beta^2\langle\partial_\theta H_\theta \rangle_{\rho}^2\notag \\
  & \leq 4\sum_{\substack{j, k\\p_j + p_k\neq 0}}p_{j}\qty(\frac{p_{j}-p_{k}}{p_{j} + p_{k}})^2\qty(\beta \frac{\left|\mel{j}{\partial_\theta H_\theta}{k}\right|}{\left|\ln(p_{j}/p_{k})\right|} + \left|\mel{j}{\tilde{h}_{\theta}(t)}{k}\right|)^2\notag          \\
                                 & \leq 4\sum_{j, k}p_{j}\sup_{x\geq 1}\ \qty(\frac{x-1}{x+1})^2\qty(\frac{\beta}{\ln{x}}\left|\mel{j}{\partial_\theta H_\theta}{k}\right| + \left|\mel{j}{\tilde{h}_{\theta}(t)}{k}\right| )^2 \notag                                   \\
                                 & \leq 4\sup_{x\geq 1}\ \qty(\frac{x-1}{x+1})^2\qty(\frac{\beta}{\ln{x}}\sqrt{\sum_{j, k}p_j\left|\mel{j}{\partial_\theta H_\theta}{k}\right|^2} + \sqrt{\sum_{ j, k}p_j\left|\mel{j}{\tilde{h}_{\theta}(t)}{k}\right|^2} )^2 \notag \\
                                 & = 4\sup_{x\geq 1}\ \qty(\frac{x-1}{x+1})^2\qty(\frac{\beta}{\ln{x}}\sqrt{{\rm Tr}[\rho (\partial_\theta H_\theta)^2]} + \sqrt{{\rm Tr}[\rho(\tilde{h}_{\theta}(t))^2]})^2\notag \\
                                 & \leq 4\sup_{x\geq 1}\ \qty(\frac{x-1}{x+1})^2\qty(\frac{\beta}{\ln{x}}\|\partial_\theta H_\theta\| + \|\tilde{h}_{\theta}(t)\|)^2\notag \\
                                 & \leq \max_{x\geq 1}\qty(\frac{x-1}{x+1})^2\qty(\frac{\beta}{\ln{x}} + \xi t^2)^2 \Delta \lambda_{\theta}^2.
\end{align}
The first line follows from Eq.~\eqref{eqD-2-3-1} by exploiting the invariance of the summand under the exchange of indices $j$ and $k$.
Next, applying the triangle inequality to the first term and dropping the second term yields the second line.
Rewriting the equation with $x_{jk} = \max{p_j, p_k}/\min{p_j, p_k}$ and replacing the function of $x_{jk}$ with its supremum, the equation is further upper-bounded by the third line.
Here, the summation constraint $p_j + p_k\neq 0$ is omitted since the terms satisfying $p_j + p_k = 0$ do not contribute to the sum.
To obtain the fourth line, we leverage the superadditivity inequality $g(a_1, b_1) + g(a_2, b_2) \leq g(a_1 + a_2, b_1 + b_2)$, which stems from the homogeneity and concavity of the function $g(a, b)$ defined in Eq.~\eqref{eqB-1}.
Subsequently, utilising the inequality ${\rm Tr}[\rho A^{\dagger}A] \leq \|A\|^2$ gives the fifth line.
Finally, the last line is obtained by substituting the operator norm bound of $\tilde{h}_{\theta}(t)$ from Eq.~\eqref{eqD-2-6} and the value of $\|\partial_\theta H_\theta\|$ from Eq.~\eqref{eqB-1-1-1}.
The supremum is replaced with the maximum because $\beta > 0$ ensures its existence.
Due to the monotonicity of $g(a, b)$, Eq.~\eqref{eqD-2-7} provides a tighter bound than the general control Hamiltonian supremum in Eq.~\eqref{eq2-3-1} for short times ($t < \xi^{-1}$).
Lastly, we examine the asymptotic behaviour of this upper bound in the short-time regime $t \ll \beta$.
Eq.~\eqref{eqD-2-7} can be expressed with $\phi(z) = g(1, z)$ as
\begin{align}\label{eqD-2-8}
    \mathcal{F}_{\beta, \theta}(t) \leq \beta^2 \phi(\xi^2t^4/\beta^2)\Delta \lambda_{\theta}^2.
\end{align}
By considering the Taylor expansion of $\phi(z)$ around $z=0$, we obtain the following expansion:
\begin{align}\label{eqD-2-9}
     \mathcal{F}_{\beta, \theta}(t) & \leq \frac{1}{4}\beta^2\qty(1+ 6\qty(\frac{\xi t^2}{\beta})^2 - \frac{27}{5}\qty(\frac{\xi t^2}{\beta})^4 + \mathcal{O}\qty(\frac{\xi t^2}{\beta})^6)\Delta \lambda_{\theta}^2,
\end{align}
where $\phi(0) = 1/4$, Eq.~\eqref{eqB-13}, and Eq.~\eqref{eqB-12} are used.
Therefore, contrary to the behaviour in Eq.~\eqref{eqD-2-2}, the QFI enhancement over the thermal equilibrium metrology scales at most as $t^4$ in the short-time regime when the operator norm of the control Hamiltonian is constrained.

\subsection{Calculation of the QFI of a two-level system under the single-quench dynamics}\label{sec:AppE-2}
In this section, we supplement Sec.~\ref{sec4-1} of the main text.
We calculate the maximum QFI attainable under a single quench, where the Hamiltonian is suddenly changed from $H_{\theta}^{\rm i}$ to $H_{\theta}^{\rm f}$ at $\tau = 0$, with
\begin{subequations}
\begin{align}
    H_{\theta}^{\rm i}& = \theta \hat{\sigma}_{z} + \bm{B}\cdot \hat{\bm{\sigma}}, \\
  H_{\theta}^{\rm f}& = \theta \hat{\sigma}_{z} + \tilde{\bm{B}}\cdot \hat{\bm{\sigma}}.
\end{align}
\end{subequations}
Here $\bm{B}$ and $\tilde{\bm{B}}$ are the control parameters.
Remarkably, the maximum QFI over the control parameters, $\max_{\bm{B}, \tilde{\bm{B}}}\mathcal{F}_{\beta, \theta}(t)$, is independent of the parameter value $\theta$.
This follows from the fact that, for any \(\theta\) and \(\theta'\),
\begin{align}
    \mathcal{F}_{\beta,\theta}(t;\bm{B},\tilde{\bm{B}})
=
\mathcal{F}_{\beta,\theta'}\!\left(t;\bm{B}+(\theta-\theta')\bm{e}_z,\,
\tilde{\bm{B}}+(\theta-\theta')\bm{e}_z\right),
\end{align}
where $\bm{e}_z$ denotes the unit vector along the $z$-axis.
Therefore, any shift in $\theta$ can be absorbed into the control parameters, leaving the maximised QFI unchanged.
Consequently, it suffices to evaluate the QFI of the driven state at $\theta = 0$.
To compute the QFI using Eq.~\eqref{eqA-19}, we require the initial Gibbs state $\rho_{\beta, \theta}$, the partial derivative of the Hamiltonian $\partial_\theta H_\theta$, and $h_{\theta}(t)$, all evaluated at $\theta = 0$.
The derivative of the Hamiltonian is simply $\partial_\theta H_\theta = \hat{\sigma}_{z}$.
Without loss of generality, $\bm{B}$ and $\tilde{\bm{B}}$ can be parametrised as follows:
\begin{align}
    \bm{B} &= B \mymat{\sin{\alpha}\\ 0 \\ \cos{\alpha}},\quad \tilde{\bm{B}} = \tilde{B}\mymat{\sin{\tilde{\alpha}}\cos{\tilde{\phi}} \\ \sin{\tilde{\alpha}}\sin{\tilde{\phi}} \\ \cos{\tilde{\alpha}}}.
\end{align}
With this reparametrisation, the initial Gibbs state $\rho_{\beta, \theta} = e^{-\beta H_{\theta}^{\rm i}}/{\rm Tr}[e^{-\beta H_{\theta}^{\rm i}}]$ at $\theta = 0$ is given by
\begin{align}\label{eqD-1-1}
    \rho_{\beta, 0} = \frac{1}{2}\left[1 - \tanh(\beta B)\qty(\sin{\alpha}\hat{\sigma}^{x} + \cos{\alpha}\hat{\sigma}^{z})\right].
\end{align}
The eigenstates of the above Gibbs state are $\ket{+} = \cos(\alpha/2)\ket{\uparrow}+ \sin(\alpha/2)\ket{\downarrow}$ and $\ket{-} = \sin(\alpha/2)\ket{\uparrow} - \cos(\alpha/2)\ket{\downarrow}$, where $\ket{\uparrow}$ and $\ket{\downarrow}$ are eigenstates of $\hat{\sigma}^z$ with the eigenvalues $+1$ and $-1$, respectively.
The corresponding eigenvalues are $p_{\pm} = e^{\mp\beta B}/(2\cosh(\beta B))$.
To compute $h_{\theta}(t)$ defined in Eq.~\eqref{eqA-10}, it is convenient to rewrite the initial and final Hamiltonians as
\begin{subequations}
\begin{align}
    H_{\theta}^{\rm i} & = E_{\theta}\qty(\sin{\varphi_{\theta}}\hat{\sigma}_{x} + \cos{\varphi_{\theta}}\hat{\sigma}_{z}), \label{eq4-1-2-1}\\
    H_{\theta}^{\rm f} &= \tilde{E}_{\theta}\qty(\sin{\tilde{\varphi}_{\theta}}\cos{\tilde{\phi}}\hat{\sigma}_{x} + \sin{\tilde{\varphi}_{\theta}}\sin{\tilde{\phi}}\hat{\sigma}_{y} + \cos{\tilde{\varphi}_{\theta}}\hat{\sigma}_{z}),\label{eq4-1-2-2}\\
    E_{\theta} & \coloneq\sqrt{\theta^2 + 2\theta B \cos{\alpha} + B^2},\label{eq4-1-2-3}\\
    \mymat{\cos{\varphi_{\theta}} \\ \sin{\varphi_{\theta}}} &\coloneq \frac{1}{E_{\theta}}\mymat{\theta + B\cos{\alpha}\\B \sin{\alpha} }, \label{eq4-1-2-4}\\
    \tilde{E}_{\theta} &\coloneq \sqrt{\theta^2 + 2\theta\tilde{B}\cos{\tilde{\alpha}} + \tilde{B}^2}, \label{eq4-1-2-5}\\
    \mymat{\cos{\tilde{\varphi}_{\theta}} \\ \sin{\tilde{\varphi}_{\theta}}} &\coloneq \frac{1}{\tilde{E}_{\theta}}\mymat{\theta + \tilde{B}\cos{\tilde{\alpha}}\\\tilde{B} \sin{\tilde{\alpha}}}.\label{eq4-1-2-6}
\end{align}
\end{subequations}
Using these expressions, $h_{\theta}(t)$ can be written as
\begin{align}\label{eqD-1-2}
    h_{\theta}(t) &= iU_{\theta}^{\dagger}(t)\pdv{U_{\theta}(t)}{\theta}\notag \\
    &= \pdv{\tilde{E}_{\theta}}{\theta}t(\tilde{\bm{n}}_{\theta}\cdot \hat{\bm{\sigma}}) + \sin(\tilde{E}_{\theta}t)\cos(\tilde{E}_{\theta}t)\qty(\pdv{\tilde{\bm{n}}_{\theta}}{\theta}\cdot \hat{\bm{\sigma}}) - \sin^2(\tilde{E}_{\theta}t)\qty(\tilde{\bm{n}}_{\theta}\times \pdv{\tilde{\bm{n}}_{\theta}}{\theta})\cdot \hat{\bm{\sigma}},
\end{align}
where $U_{\theta}(t) = e^{-iH_{\theta}^{\rm f}t}$ is the time-evolution operator and $\tilde{\bm{n}}_{\theta} \coloneq \mymat{\sin\tilde{\varphi}_{\theta}\cos{\tilde{\phi}}& \sin{\tilde{\varphi}_{\theta}}\sin{\tilde{\phi}} &\cos{\tilde{\varphi}_{\theta}}}^\top$ is a unit vector.
Substituting $\partial \tilde{E}_{\theta}/\partial \theta = \cos{\tilde{\varphi}_{\theta}}$ and $\partial \tilde{\varphi}_{\theta}/\partial \theta = -\sin{\tilde{\varphi}_{\theta}}/\tilde{E}_{\theta}$ into Eq.~\eqref{eqD-1-2} and evaluating at $\theta = 0$, we obtain
\begin{align}\label{eqD-1-3}
    h_{0}(t) = t\cos{\tilde{\alpha}}\mymat{\sin{\tilde{\alpha}}\cos{\tilde{\phi}}\\ \sin{\tilde{\alpha}}\sin{\tilde{\phi}} \\ \cos{\tilde{\alpha}}}\cdot \hat{\bm{\sigma}} - \sin(\tilde{B}t)\cos(\tilde{B}t)\frac{\sin{\tilde{\alpha}}}{\tilde{B}}\mymat{\cos{\tilde{\alpha}}\cos{\tilde{\phi}}\\\cos{\tilde{\alpha}}\sin{\tilde{\phi}}\\-\sin{\tilde{\alpha}}}\cdot \hat{\bm{\sigma}} + \sin^2(\tilde{B}t)\frac{\sin{\tilde{\alpha}}}{\tilde{B}}\mymat{-\sin{\tilde{\phi}}\\\cos{\tilde{\phi}}\\0}\cdot\hat{\bm{\sigma}}.
\end{align}
Finally, by substituting the eigenvalues and eigenstates of the initial Gibbs state $\rho_{\beta, 0}$ in Eq.~\eqref{eqD-1-1}, $\partial_\theta H_\theta = \hat{\sigma}^z$, and $h_{0}(t)$ in Eq.~\eqref{eqD-1-3} into Eq.~\eqref{eqA-19}, we obtain the QFI at $\theta = 0$ as follows:
\begin{align}\label{eqD-1-4}
    &\mathcal{F}_{\beta, 0}(t) =\frac{\beta^2\cos^2{\alpha}}{\cosh^2{(\beta B)}} + \tanh^2{(\beta B)}\left[\left\{\frac{\sin{2\tilde{B}t}}{\tilde{B}}\sin{\tilde{\alpha}}\qty(\cos{\alpha}\cos{\tilde{\alpha}}\cos{\tilde{\phi}} + \sin{\alpha}\sin{\tilde{\alpha}}) + \frac{1-\cos{2\tilde{B}t}}{\tilde{B}}\cos{\alpha}\sin{\tilde{\alpha}}\sin{\tilde{\phi}} \right.\right. \notag \\
                                                & \hspace{-2mm}\left.\left.+ 2t\cos{\tilde{\alpha}}\qty(\sin{\alpha}\cos{\tilde{\alpha}}-\cos{\alpha}\sin{\tilde{\alpha}}\cos{\tilde{\phi}} )\right\}^2 \hspace{-1mm}+ \left\{\qty(2t-\frac{\sin{2\tilde{B}t}}{\tilde{B}})\sin{\tilde{\alpha}}\cos{\tilde{\alpha}}\sin{\tilde{\phi}} + \frac{1-\cos{2\tilde{B}t}}{\tilde{B}}\sin{\tilde{\alpha}}\cos{\tilde{\phi}} - \frac{\sin{\alpha}}{B}\right\}^2\right] .
\end{align}
This expression is numerically maximised over the control parameters $B, \tilde{B}, \alpha, \tilde{\alpha}$, and $\tilde{\phi}$, to evaluate the following two QFI maxima:
\begin{align}\label{eqD-1-5}
    \max_{\bm{B}, \tilde{\bm{B}}}\mathcal{F}_{\beta, \theta}(t)/\beta^2, \quad \max_{\bm{B}, \tilde{\bm{B}}, \|\tilde{\bm{B}} - 
    \bm{B}\| \leq \beta^{-1}} \mathcal{F}_{\beta, \theta}(t)/\beta^2.
\end{align}
These quantities depend only on the rescaled time $t^{\prime} = t/\beta$, since $\beta^{-2}\mathcal{F}_{\beta, 0}(t)$ can be rewritten as follows by introducing the dimensionless variables $\bm{B}^{\prime} = \beta \bm{B}$ and $\tilde{\bm{B}}^{\prime} = \beta \tilde{\bm{B}}$:
\begin{align}\label{eqD-1-6}
    &\beta^{-2}\mathcal{F}_{\beta, 0}(t) =\frac{\cos^2{\alpha}}{\cosh^2{B^{\prime}}} + \tanh^2{B^{\prime}}\left[\left\{\frac{\sin{2\tilde{B}^{\prime}t^{\prime}}}{\tilde{B}^{\prime}}\sin{\tilde{\alpha}}\qty(\cos{\alpha}\cos{\tilde{\alpha}}\cos{\tilde{\phi}} + \sin{\alpha}\sin{\tilde{\alpha}}) + \frac{1-\cos{2\tilde{B}^{\prime}t^{\prime}}}{\tilde{B}^{\prime}}\cos{\alpha}\sin{\tilde{\alpha}}\sin{\tilde{\phi}} \right.\right. \notag \\
                                                & \hspace{-2mm}\left.\left.+ 2t^{\prime}\cos{\tilde{\alpha}}\qty(\sin{\alpha}\cos{\tilde{\alpha}} \hspace{-0.4mm} - \hspace{-0.4mm} \cos{\alpha}\sin{\tilde{\alpha}}\cos{\tilde{\phi}} )\right\}^2 \hspace{-1mm}+ \left\{\hspace{-1mm}\qty(2t^{\prime} \hspace{-0.4mm} - \hspace{-0.4mm}\frac{\sin{2\tilde{B}^{\prime}t^{\prime}}}{\tilde{B}^{\prime}})\sin{\tilde{\alpha}}\cos{\tilde{\alpha}}\sin{\tilde{\phi}} \hspace{-0.4mm}+\hspace{-0.4mm} \frac{1-\cos{2\tilde{B}^{\prime}t^{\prime}}}{\tilde{B}^{\prime}}\sin{\tilde{\alpha}}\cos{\tilde{\phi}}\hspace{-0.4mm} -\hspace{-0.4mm} \frac{\sin{\alpha}}{B^{\prime}}\right\}^2\right].
\end{align}
Furthermore, the constraint $\|\tilde{\bm{B}} - \bm{B}\| \leq \beta^{-1}$ becomes $\|\tilde{\bm{B}}^{\prime} - \bm{B}^{\prime}\| \leq 1$. Consequently, both QFI maxima are functions solely of the rescaled time $t^{\prime}$.

\subsection{Derivations of the low-temperature limit}\label{sec:AppE-3}
In this subsection, we supplement Sec.~\ref{sec4-3} of the main text.
Assuming that the ground state is unique and the energy gap between the ground state and the first excited state is $E_{\Delta}$ for the initial Hamiltonian $H_{\theta}(0)$, let us derive the supremum of the QFI in the low-temperature limit.
We denote the dimension of the Hilbert space as $d$, the ground state and the first excited state of $H_{\theta}(0)$ as $\ket{0}$ and $\ket{1}$, and the initial Gibbs state as $\rho_{\beta, \theta} = \sum_{j}p_j \ketbra{j}{j}$.
Since we have $p_{0}\geq 1/(1 + (d-1)e^{-\beta E_{\Delta}})$ and $p_{k}/p_{0}\leq e^{-\beta E_{\Delta}}\ (k\geq 1)$, the QFI of the driven state in Eq.~\eqref{eqA-19} can be expanded in the low-temperature regime ($\beta E_{\Delta}\gg 1$) as
\begin{align}\label{eqD-3-1}
    \mathcal{F}_{\beta, \theta}(t) = 4\sum_{k\neq 0}\frac{(p_{0}-p_{k})^2}{p_{0} + p_{k}}\left| i\beta \frac{\mel{0}{\partial_\theta H_\theta}{k}}{\ln(p_0/p_k)} + \mel{0}{h_{\theta}(t)}{k}
 \right|^2 + \mathcal{O}(\beta^2e^{-\beta E_{\Delta}}).
\end{align}
The leading-order term of $\mathcal{F}_{\beta, \theta}(t)$ can be upper-bounded as
\begin{align}\label{eqD-3-2}
    4\sum_{k\neq 0}\frac{(p_{0}-p_{k})^2}{p_{0} + p_{k}}\left| i\beta \frac{\mel{0}{\partial_\theta H_\theta}{k}}{\ln(p_0/p_k)} + \mel{0}{h_{\theta}(t)}{k}
 \right|^2 &\leq 4\sum_{k\neq 0}\qty(\beta \frac{|\mel{0}{\partial_\theta H_\theta}{k}|}{\ln(p_0/p_k)} + |\mel{0}{h_{\theta}(t)}{k}|)^2\notag \\
 &\leq 4\sum_{k\neq 0}\qty(\frac{|\mel{0}{\partial_\theta H_\theta}{k}|}{E_{\Delta}} + |\mel{0}{h_{\theta}(t)}{k}|)^2 \notag \\
 &\leq 4\qty(\frac{1}{E_{\Delta}}\sqrt{\sum_{k\neq 0}|\mel{0}{\partial_\theta H_\theta}{k}|^2} + \sqrt{\sum_{k\neq 0} |\mel{0}{h_{\theta}(t)}{k}|^2})^2 \notag \\
 &= 4\qty(\frac{\sqrt{{\rm Var}_{\ketbra{0}{0}}(\partial_\theta H_\theta)}}{E_{\Delta}} + \sqrt{{\rm Var}_{\ketbra{0}{0}}(h_{\theta}(t))})^2 \notag \\
 &\leq 4\qty(\frac{\|\partial_\theta H_\theta\|}{E_{\Delta}} + \|h_{\theta}(t)\|)^2 \notag \\
 &\leq \qty(\frac{1}{E_{\Delta}} + t)^2\Delta\lambda_{\theta}^2.
\end{align}
The second line follows from $p_{k}/p_{0}\leq e^{-\beta E_{\Delta}}\ (k\geq 1)$.
Next, applying the triangle inequality $|\bm{a} + \bm{b}|^2\leq (|\bm{a}| + |\bm{b}|)^2$ for complex vectors $\bm{a}$ and $\bm{b}$ yields the third line.
In the fourth line, the variance for a Hermitian operator is defined as ${\rm Var}_{\rho}(A)\coloneq {\rm Tr}[\rho A^2] - ({\rm Tr}[\rho A])^2$.
The fifth line then follows from the inequality ${\rm Var}_{\rho}(A)\leq \|A\|^2$. Finally, the conditions on the norms in Eqs.~\eqref{eqB-1-1-1} and \eqref{eqB-1-1-2} are used to derive the last line. We therefore obtain
\begin{align}\label{eqD-3-3}
    \mathcal{F}_{\beta, \theta}(t)\leq \qty(\frac{1}{E_{\Delta}} + t)^2\Delta\lambda_{\theta}^2 + \mathcal{O}(\beta^2 e^{-\beta E_{\Delta}}).
\end{align}
As stated in the main text, the leading-order term of the upper bound can be saturated at $\theta = \theta_0$ by the kick-and-quench scheme described by the following control Hamiltonian:
\begin{align}\label{eqD-3-4}
    H^{\rm C}(\tau) = \left\{ 
    \begin{aligned}
    &E\hat{\Pi}_{\theta_0} - \frac{1}{2}E_{\Delta}\hat{\sigma}_{\theta_0}^{x} - H_{\theta_0}^{\rm P} + H_{\theta_0}(\tau)^{\perp} &(\tau = 0), \\
    & E\hat{\Pi}_{\theta_0} + \frac{\pi}{4t_{1}} \hat{\sigma}_{\theta_0}^{x} - H_{\theta_0}^{\rm P} +  H_{\theta_0}(\tau)^{\perp} &(0 < \tau \leq t_1), \\
    & E\hat{\Pi}_{\theta_0} + b_{z}\hat{\sigma}_{\theta_0}^{z} - H_{\theta_0}^{\rm P} + H_{\theta_0}(\tau)^{\perp} & (t_{1} < \tau \leq t),
    \end{aligned}
\right.
\end{align}
In Eq.~\eqref{eqD-3-4}, $\hat{\Pi}_{\theta_0}, \hat{\sigma}_{\theta_0}^{x}, \hat{\sigma}_{\theta_0}^{y}, \hat{\sigma}_{\theta_0}^{z}$ denote the projection and Pauli operators defined on the two-level subspace of ${\rm span}\{\ket{\lambda_{{\rm M}, \theta_0}}, \ket{\lambda_{{\rm m}, \theta_0}}\}$, while $H_{\theta_0}(\tau)^{\perp}$ represents the projection of $H_{\theta_0}(\tau)$ onto its orthogonal complement ${\rm span}\{\ket{\lambda_{{\rm M}, \theta_0}}, \ket{\lambda_{{\rm m}, \theta_0}}\}^{\perp}$.
This control Hamiltonian is identical to that in Eq.~\eqref{eq2-3-14}, except that $\beta^{-1}\ln[(1+\epsilon)/(1-\epsilon)]$ is replaced by $E_{\Delta}$.
Consequently, the expression of the QFI of the driven state in Eq.~\eqref{eq2-3-13} remains valid.
Since Eq.~\eqref{eq2-3-13} employs the parametrisation $\epsilon = (x-1)/(x + 1)$, the QFI under the kick-and-quench scheme in Eq.~\eqref{eqD-3-4} is obtained by substituting $x = e^{\beta E_{\Delta}}$ into Eq.~\eqref{eq2-3-13}, yielding
\begin{align}\label{eqD-3-5}
    \mathcal{F}_{\beta, \theta_0}(t) &= \tanh^2\qty(\frac{\beta E_{\Delta}}{2})\qty(\frac{1}{E_{\Delta}} + t)^2\Delta \lambda_{\theta}^2 \notag \\
    &= \qty(\frac{1}{E_{\Delta}} + t)^2\Delta \lambda_{\theta}^2 + \mathcal{O}(e^{-\beta E_{\Delta}}),
\end{align}
which saturates the leading-order term of the upper bound.
Therefore, the supremum of the QFI under the constraint of a non-zero energy gap $E_{\Delta}$ is given by the r.h.s. of Eq.~\eqref{eqD-3-3}.

\section{Supplement to Sec.~\ref{sec5}}\label{sec:AppF}

In this section, we derive the probability distributions for the outcomes of the kick-and-quench scheme in Eq.~\eqref{eq2-3-14}.
As in the main text, we assume that $\partial_\theta H_\theta$ is independent of $\theta$, drop the subscript $\theta$ as appropriate, and evaluate $\theta_0$ at the prior mean $\tilde{\vartheta}_p$ in Eq.~\eqref{eq2-3-14}.
The total Hamiltonian reads
\begin{align}\label{eqE-1-1}
     H_{\theta}(\tau) = \left\{ 
    \begin{aligned}
    &E\hat{\Pi} - \frac{1}{2\beta}\ln{x_{\rm M}}\hat{\sigma}^{x} + \frac{1}{2}\Delta\lambda \delta\theta\hat{\sigma}^{z} + H_{\theta}(\tau)^{\perp}  &(\tau = 0), \\
    & E\hat{\Pi} + \frac{\pi}{4t_{1}} \hat{\sigma}^{x} + \frac{1}{2}\Delta\lambda \delta\theta \hat{\sigma}^{z} + H_{\theta}(\tau)^{\perp} &(0 < \tau \leq t_1), \\
    & E\hat{\Pi} + b_{z}\hat{\sigma}^{z} + \frac{1}{2}\Delta\lambda \delta\theta\hat{\sigma}^{z} + H_{\theta}(\tau)^{\perp}  & (t_{1} < \tau \leq t),
    \end{aligned}
\right.
\end{align}
where $\delta \theta \coloneq \theta - \tilde{\vartheta}_p$, $b_{z}$ is an arbitrary real constant, and $x_{\rm M}$ is defined as
\begin{align}\label{eqE-1-2}
    x_{\rm M} \coloneq \underset{x\geq 1}{\rm argmax}\ \frac{x-1}{x+1}\qty(\frac{1}{\ln{x}} + \frac{t}{\beta}).
\end{align}
In Eq.~\eqref{eqE-1-1}, $\hat{\Pi}, \hat{\sigma}^{x}, \hat{\sigma}^{y}$ and $\hat{\sigma}^{z}$ are the projection and Pauli operators acting on the two-level subspace of ${\rm span}\{\ket{\lambda_{\rm M}}, \ket{\lambda_{\rm m}}\}$ defined in Eqs.~\eqref{eq2}, while $H_{\theta}(\tau)^{\perp}$ is the projection of $H_{\theta}(\tau)$ onto its orthogonal complement ${\rm span}\{\ket{\lambda_{\rm M}}, \ket{\lambda_{\rm m}}\}^{\perp}$.
Moreover, $E$ is chosen such that $\beta(\eta_{j}^{\perp} - E) - \ln(x_{\rm M})/2\gg 1$ is satisfied for all eigenvalues $\eta_{j}^{\perp}$ of $H^{\perp}$.
Consequently, the system is effectively confined to the two-level subspace of ${\rm span}\{\ket{\lambda_{\rm M}}, \ket{\lambda_{\rm m}}\}$.

The initial Gibbs state is given by
\begin{subequations}
\begin{align}\label{eqE-1-3}
    \rho_{\beta, \theta} &= \frac{1}{2}\qty[\hat{\Pi} + \tilde{\epsilon}\qty(\sin{\alpha}\hat{\sigma}^{x} + \cos{\alpha}\hat{\sigma}^{z})],\\
    \tilde{\epsilon}&\coloneq \tanh\qty[\frac{1}{2}\sqrt{(\ln{x_{\rm M}})^2 + (\beta\Delta\lambda\delta\theta)^2}],\\
    \mymat{\cos{\alpha}\\\sin{\alpha}} &\coloneq \frac{1}{\sqrt{(\ln{x_{\rm M}})^2 + (\beta\Delta\lambda\delta\theta)^2}}\mymat{-\beta\Delta\lambda\delta\theta \\ \ln{x_{\rm M}}}.
\end{align}
\end{subequations}

Taking the limit $t_1 \to 0$ in Eq.~\eqref{eqE-1-1}, the time-evolution operator simplifies to
\begin{align}\label{eqE-1-4}
    U_{\theta}(t)
    = \exp(-iEt)
    \exp(-ib_z t\hat{\sigma}^z)
    \exp\left(-\frac{i}{2}\Delta\lambda\delta\theta\,t\hat{\sigma}^z\right)
    \exp\left(-i\frac{\pi}{4}\hat{\sigma}^x\right).
\end{align}
Therefore, $h_{\theta}(t)$ defined in Eq.~\eqref{eqA-10} is evaluated as
\begin{align}\label{eqE-1-5}
    h_{\theta}(t) = \frac{1}{2}\Delta\lambda t\hat{\sigma}^{y}.
\end{align}

The measurement consists in projecting onto the SLD evaluated at $\theta = \tilde{\vartheta}_p$.
To determine $L_{\beta, \tilde{\vartheta}_p}(t)$, we first compute the initial Gibbs state $\rho_{\beta, \tilde{\vartheta}_p}$ from Eq.~\eqref{eqE-1-3} alongside its parameter derivative $\left.\partial_\theta\rho_{\beta, \theta}\right|_{\theta = \tilde{\vartheta}_p}$, yielding
\begin{subequations}
\begin{align}\label{eqE-1-6}
    \rho_{\beta, \tilde{\vartheta}_p} &= \frac{1}{2}\qty(\hat{\Pi} + \frac{x_{\rm M}-1}{x_{\rm M}+1}\hat{\sigma}^{x}),\\
    \left.\partial_\theta\rho_{\beta, \theta}\right|_{\theta = \tilde{\vartheta}_p} &= -\frac{1}{2}\beta\Delta\lambda\mathbb{J}_{{\rm L}, \rho_{\beta, \tilde{\vartheta}_p}}(\hat{\sigma}^z) = -\frac{1}{2}\beta\Delta\lambda\frac{1}{\ln{x_{\rm M}}}\qty(\frac{x_{\rm M}-1}{x_{\rm M}+1})\hat{\sigma}^{z}.
\end{align}
\end{subequations}
Substituting these expressions into Eq.~\eqref{eqA-11}, the SLD is expressed as
\begin{align}\label{eqE-1-7}
    L_{\beta, \tilde{\vartheta}_p}(t) = -\sqrt{{\rm sup}\mathcal{F}_{\beta}(t)}U_{\tilde{\vartheta}_p}(t)\hat{\sigma}^{z}U_{\tilde{\vartheta}_p}^{\dagger}(t).
\end{align}

Denoting the eigenstates of the Pauli operator $\hat{\sigma}^{z}$ corresponding to the eigenvalues $+1$ and $-1$ by $\ket{\uparrow}$ and $\ket{\downarrow}$, respectively, we write the measurement basis as $\{U_{\tilde{\vartheta}_p}(t)\ket{\uparrow}, U_{\tilde{\vartheta}_p}(t)\ket{\downarrow}\}$.
The associated probabilities $p(\uparrow|\theta)$ and $p(\downarrow|\theta)$ for each measurement outcome at time $t$ can be derived using Eqs.~\eqref{eqE-1-3} and \eqref{eqE-1-4} as
\begin{align}\label{eqE-1-8}
    p(\uparrow|\theta) &= \bra{\uparrow}U_{\tilde{\vartheta}_p}^{\dagger}(t)U_{\theta}(t)\rho_{\beta, \theta}U_{\theta}^{\dagger}(t)U_{\tilde{\vartheta}_p}(t)\ket{\uparrow}\notag \\
    &= \mel{\uparrow}{\exp\qty(i\frac{\pi}{4}\hat{\sigma}^x)\exp(-\frac{1}{2}i\Delta\lambda\delta\theta t\hat{\sigma}^z)\exp\qty(-i\frac{\pi}{4}\hat{\sigma}^x)\rho_{\beta, \theta}\exp\qty(i\frac{\pi}{4}\hat{\sigma}^x)\exp(\frac{1}{2}i\Delta\lambda\delta\theta t\hat{\sigma}^z)\exp\qty(-i\frac{\pi}{4}\hat{\sigma}^x)}{\uparrow}\notag \\
    &= \frac{1}{2}\qty(1 + \tilde{\epsilon}\cos\qty(\alpha + \Delta\lambda\delta\theta t))
\end{align}
and $p(\downarrow|\theta) = 1 - p(\uparrow|\theta)$.
Notice that $p(\uparrow | \theta)$ depends only on $\beta\Delta\lambda\delta\theta$ and $t/\beta$.
This probability can be used to analyse the required prior knowledge for the unique identification of the parameter, as in the main text.

\end{document}